\documentclass{article}

\usepackage[T1]{fontenc}   %
\usepackage{lmodern}
\usepackage{arxiv}
\usepackage{amsmath,amssymb,amsfonts,amsthm}
\usepackage{graphicx}
\graphicspath{{figures/}}   %
\usepackage{booktabs}
\usepackage{array}
\usepackage{multirow}
\usepackage{placeins}
\usepackage{algorithm}
\usepackage{algpseudocode}
\usepackage[numbers,sort&compress]{natbib}
\usepackage[mathlines]{lineno}
\usepackage{etoolbox}
\usepackage[colorlinks=true,citecolor=blue,linkcolor=blue,urlcolor=blue]{hyperref}
\usepackage{xcolor}
\usepackage{tikz}
\usetikzlibrary{arrows.meta,positioning,calc,fit,backgrounds}

\renewcommand{\shorttitle}{DLRA for the 3D incompressible Navier--Stokes equations}
\makeatletter
\@ifpackagelater{lineno}{2022/07/29}{}{%
  \cspreto{equation}{\linenomath}
  \csappto{endequation}{\endlinenomath}
  \cspreto{equation*}{\linenomath}
  \csappto{endequation*}{\endlinenomath}
}
\makeatother

\newcommand{\R}{\mathbb{R}}
\newcommand{\norm}[1]{\left\|#1\right\|}
\newcommand{\fnorm}[1]{\left\|#1\right\|_F}
\newcommand{\dd}{\mathrm{d}}
\newcommand{\dt}{\Delta t}
\newcommand{\dx}{\Delta x}
\newcommand{\dy}{\Delta y}
\newcommand{\dz}{\Delta z}

\newcommand{\T}{\mathcal{T}}       %
\newcommand{\Tr}{\mathcal{T}_{\mathbf r}}    %
\newcommand{\core}{\mathcal{C}}    %
\newcommand{\kron}{\otimes}        %
\newcommand{\nmode}[1]{\times_{#1}} %

\newcommand{\Lop}{\mathcal{L}}     %
\newcommand{\PO}{\mathcal{P}_{\mathcal{Y}}}            %
\newcommand{\PI}{\mathcal{P}^{\angle}_{\mathcal{Y}}}   %
\newcommand{\Div}{\mathsf{D}}      %
\newcommand{\Grad}{\mathsf{G}}     %
\newcommand{\Pk}{\mathcal{P}}      %

\newcommand{\phifun}{\varphi}

\newcommand{\Mr}{\mathcal{M}_{\mathbf{r}}}
\newcommand{\TYM}{T_{\mathcal{Y}}\Mr}

\newtheorem{theorem}{Theorem}
\newtheorem{lemma}{Lemma}
\newtheorem{proposition}{Proposition}
\newtheorem{assumption}{Assumption}

\begin{document}

\title{Dynamical low-rank approximation for the
3D~incompressible Navier--Stokes equations on staggered grids}

\author{%
    Benjamin Carrel\thanks{Corresponding author.}\\
  Independent researcher\\
  \texttt{benjamin.carrel@outlook.com}\\
  \href{https://orcid.org/0000-0003-3549-2845}{ORCID: 0000-0003-3549-2845}
  \And
  Jan Kren\\
  Laboratory for Simulation and Modelling\\
  Paul Scherrer Institute\\
  5232 Villigen PSI, Switzerland\\
  \texttt{jan.kren@psi.ch}\\
  \href{https://orcid.org/0000-0001-8857-6167}{ORCID: 0000-0001-8857-6167}
}
\date{}

\maketitle

\begin{abstract}
  Simulating three-dimensional incompressible flow on a grid of $N^3$ cells
  takes $\mathcal{O}(N^3)$ memory and at least as many operations per time
  step.  We keep the velocity components and the pressure of a
  staggered-grid (MAC) solver in low-rank Tucker form, with $r$
  one-dimensional basis functions per direction and a small core.  Dynamical
  low-rank approximation (DLRA) evolves these functions with the flow, and no
  time step forms a full-grid array.  Diffusion is integrated exactly, and
  the pressure correction acts on the low-rank factors.  Only the convection
  must be sampled: the interpolatory variant evaluates it at $r^3$ points and
  on $r$ grid lines per direction, whereas the orthogonal variant, our
  accuracy reference, needs it on the whole grid.  For the momentum step we
  prove stiffness-independent error bounds, and bound the divergence left by
  the pressure correction.  We compare both
  variants with a full-order model (FOM) of the same discretization.  At
  fixed rank, the time and memory of a step grow about linearly with $N$ up
  to $4096^3$ cells.  For the lid-driven cubic cavity at $\mathrm{Re}=1000$,
  the time-mean velocity at rank $24$ is within $0.07\%$ of the full-order
  model on a $256^3$ grid, at $1/28$ of its cost.  On one core of a
  workstation, rank $24$ runs the same flow on $1024^3$ cells in $54$ minutes
  per unit of simulated time, against an estimated $10$ days for the
  full-order model.  A single step at rank $16$ fits on
  $1.4\times10^{17}$ cells, in $30$\,GiB against $4$\,EiB for the full-order
  fields.
\end{abstract}


\section{Introduction}\label{sec:intro}

This paper is about solving the three-dimensional incompressible
Navier--Stokes equations
\[
  \frac{\partial \mathbf{u}}{\partial t}
  + (\mathbf{u}\cdot\nabla)\mathbf{u}
  = \nu\,\Delta\mathbf{u} - \nabla p,
  \qquad
  \nabla\cdot\mathbf{u} = 0,
\]
for the velocity~$\mathbf{u}=(u,v,w)$ and the pressure~$p$ of a fluid with
kinematic viscosity~$\nu$.  Each velocity component and the pressure is
kept in the Tucker format~\cite{DeLathauwerDeMoorVandewalle2000},
\[
  u(x,y,z,t)\;\approx\sum_{a_1,a_2,a_3=1}^{r}
  \core_{a_1a_2a_3}(t)\,U_{1,a_1}(x,t)\,U_{2,a_2}(y,t)\,U_{3,a_3}(z,t),
\]
a short sum of products of one-dimensional functions that evolve with the
flow, with $r$ basis functions per direction and a core of $r^3$
coefficients.  On a uniform grid with $N$ cells per direction, a flow
solver stores each field as $N^3$ values, and each time step costs
$\mathcal{O}(N^3)$ operations or more.  The Tucker format stores about
$3Nr+r^3$ numbers instead, and both costs fall when the flow is well
represented by a small number~$r$ of functions per direction.

Reduced-order models in fluid dynamics usually compress differently,
with a basis built from snapshots.  Proper orthogonal decomposition (POD)
and POD-DEIM extract a few global modes, each a field on the whole grid,
from pre-computed solutions and project the governing equations onto this
fixed basis~\cite{ChaturantabutSorensen2010,DrmacGugercin2016}, whose
accuracy outside the training regime is not guaranteed.
\emph{Dynamical low-rank approximation} (DLRA), introduced by Koch and
Lubich~\cite{KochLubich2007} for matrix differential equations, instead
evolves the basis together with the solution and needs no training: here
the $U_{k,a}$ and the core evolve with the flow.  In
mathematical terms, it is the Dirac--Frenkel time-dependent variational
principle, familiar from quantum dynamics, applied on a manifold of
low-rank matrices or tensors.

DLRA integrators that are robust to small singular
values~\cite{KieriLubichWalach2016} include the projector-splitting
scheme~\cite{LubichOseledets2014}, the basis-update \& Galerkin
integrators~\cite{CerutiLubich2022,CerutiKuschLubich2022}, projected
Runge--Kutta methods~\cite{KieriVandereycken2019} and randomized
integrators~\cite{Carrel2026,LamCerutiKressner2025}.  DLRA has been applied to kinetic and
high-dimensional problems~\cite{EinkemmerLubich2018,EinkemmerJoseph2021,
BoelensVenturiTartakovsky2020,PengMcClarrenFrank2020,KuschStammer2023,
DektorVenturi2020,BoelensVenturiTartakovsky2018}, to uncertainty
quantification in incompressible flow~\cite{MusharbashNobile2018} and to
reduced-order models of turbulent reacting flows~\cite{AitzhanEtAl2025};
tensor methods for PDEs are developed
in~\cite{Hackbusch2012,Khoromskij2018,BachmayrSchneiderUschmajew2016}.
In the Tucker format it goes back to Koch and
Lubich~\cite{KochLubich2010} and Lubich, Vandereycken and
Walach~\cite{LubichVandereyckenWalach2018}.  For the Navier--Stokes
equations, three obstacles stand between its saving in storage and a
saving in computing time.

\begin{figure}[!htbp]
\centering
\includegraphics[width=0.8\textwidth]{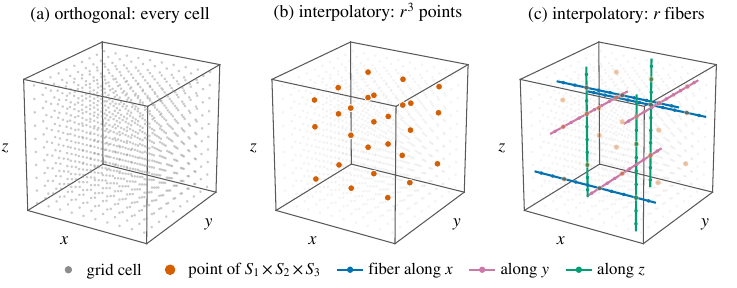}
\caption{What the two tangent projections need from the convection, on a
grid of $N^3$ cells (here $N=10$, $r=3$, illustrative indices).
(a)~The orthogonal projection~\eqref{eq:PO} needs it in every cell.
(b,~c)~The interpolatory projection~\eqref{eq:PI} needs it only at the
$r^3$ points of the selected indices and on $r$ fibers along each
direction: $\mathcal{O}(r^3+Nr)$ values instead of $N^3$.  Each fiber along
direction~$k$ runs through a pair of selected indices of the two other
directions (Section~\ref{sec:interp}).}
\label{fig:fibers}
\end{figure}

The first is the convection.  The standard DLRA projects the right-hand
side orthogonally onto the tangent space of the manifold of low-rank
tensors, which needs the nonlinear term
at every grid point and costs as much as the
full-order solver.  The discrete empirical interpolation method
(DEIM)~\cite{ChaturantabutSorensen2010,DrmacGugercin2016} replaces this
projection by an interpolatory one that samples only selected values
(Figure~\ref{fig:fibers}).
Carrel, Kressner, Lam and Vandereycken established the theory of this
interpolatory DLRA for matrices and gave its Tucker
version~\cite{CarrelKressnerLamVandereycken2025}.  Babaee and co-workers
developed interpolatory projections for evolving low-rank
bases~\cite{DonelloEtAl2023}, a DEIM Tucker cross algorithm that samples
\emph{fibers}, whole grid lines selected by DEIM
(DEIM-FS)~\cite{GhahremaniBabaee2024}, and cross interpolation of the
time-discrete right-hand side without tangent
projections~\cite{GhahremaniBabaee2024cross}.  Related are collocation on
low-rank manifolds~\cite{Dektor2025} and interpolatory DLRA for the
Boltzmann--BGK equation~\cite{DektorEinkemmer2026} and for quantized
tensor trains~\cite{YeYang2026}.  We use the projection
of~\cite{CarrelKressnerLamVandereycken2025}, with fibers as in DEIM-FS.

The second obstacle is the stiffness of the diffusion.  An explicit step is
limited by the parabolic condition $\dt\lesssim\dx^2/\nu$, and an implicit
step needs a linear solve.  Exponential
integrators~\cite{HochbruckOstermann2010} treat the diffusion exactly: on a
tensor-product grid the exponential of the discrete Laplacian is a product
of one-dimensional exponentials, which keeps a low-rank field at its rank.
The same structure underlies the $\mu$-mode
integrator~\cite{CaliariEtAl2022} and the evaluation of
$\varphi$-functions by direction splitting~\cite{CaliariCassini2024} or by
quadrature~\cite{CrociMunozMatute2023}.  Projected exponential
Runge--Kutta (PERK) methods~\cite{CarrelVandereycken2024} combine this exact
treatment with DLRA, with stiffness-independent error bounds.  The
alternative is implicit stepping, as in the rank-adaptive
implicit--explicit Tucker integrator of Nakao, Ceruti and Einkemmer for
convection--diffusion problems~\cite{NakaoCerutiEinkemmer2026}.

The third obstacle is the pressure.  The divergence constraint couples
pressure and velocity through a Poisson equation, and the staggered (MAC)
discretization~\cite{HarlowWelch1965}, which avoids the checkerboard modes
of collocated differences, puts the velocity components on three different
grids.  It also suits a low-rank solver: the divergence of the gradient is
the seven-point Laplacian, a Kronecker sum of one-dimensional operators
that fast cosine transforms diagonalize, and the gradient maps each cosine
mode onto one sine mode, so the pressure correction can act on the factors.

Low-rank solvers for deterministic incompressible flow exist so far in
tensor-network formats: with matrix-product
states~\cite{GourianovEtAl2022,KiffnerJaksch2023,PeddintiEtAl2024}
and tensor trains~\cite{vanHulstEtAl2026}, for three-dimensional periodic
turbulence~\cite{PisoniEtAl2026}, and with a tensor-train WENO scheme for
compressible flows~\cite{DanisEtAl2025}.  Cosine and sine transforms in
the tensor-train format were recently built for the same kind of
spectral pressure projection as ours~\cite{HauckEtAl2026}.
Babaee~\cite{Babaee2026} reviews such methods for fluids.

\subsection*{Motivation and contributions}

Dynamical low-rank methods in the Tucker format exist for other equations,
and low-rank flow solvers in tensor-network formats; the closest works are
a tensor-train solver for periodic turbulence~\cite{PisoniEtAl2026} and a
Tucker integrator for convection--diffusion without a pressure
constraint~\cite{NakaoCerutiEinkemmer2026}.  The question of this paper is
whether the three obstacles can be removed together, so that the Tucker
format saves computing time as well as storage, and at what price in
accuracy.  It presents, to our knowledge, the first dynamical low-rank
solver for the three-dimensional incompressible Navier--Stokes equations in
the Tucker format, shows what can be proved about it, and measures when it
is cheaper than a full-order solver.  No time step forms a full-grid array,
and a run from rest needs none at its start.  At fixed rank a step costs $\mathcal{O}(N\log N)$ operations
and memory, against $\mathcal{O}(N^3\log N)$ operations and
$\mathcal{O}(N^3)$ memory for the full-order model (FOM);
Table~\ref{tab:terms} lists the treatment of each term.
Besides the combination, we contribute four points:
\begin{itemize}
  \item \emph{Two tangent projections, one role each.}  The orthogonal
    DLRA needs the convection on the whole grid and serves as the
    reference for what a rank can represent.  The interpolatory DLRA
    of~\cite{CarrelKressnerLamVandereycken2025} samples it at $r^3$ points
    and on $r$ grid lines per direction (Figure~\ref{fig:fibers}), at a
    cost of $\mathcal{O}(r^4+Nr^2)$.  Its error bound is that of the
    orthogonal DLRA, with the part of the convection that the rank cannot
    represent amplified by a monitored factor.
  \item \emph{Stiffness-independent error bounds.}  The error bounds of the
    PERK methods depend on the logarithmic norm of the diffusion, not on
    its norm.  We extend them from matrices to Tucker tensors, to the
    interpolatory projection and to exactly applied sources
    (Theorem~\ref{thm:perk}).
  \item \emph{A compressed pressure correction with a divergence bound.}
    The Poisson equation is solved on the Tucker factors by an exponential
    sum.  One correction reduces the divergence to the level of its
    truncation, and a second guards the steps where the predictor leaves a
    large divergence (Lemma~\ref{lem:correction}).
  \item \emph{One compression step for all sums of Tucker tensors.}
    A randomized truncation compresses a sum of tens to hundreds of Tucker
    tensors from its factored terms, checks its result a~posteriori and,
    where the check fails, improves it by a power step at the same width.
    It builds on Khatri--Rao range finders for Tucker
    tensors~\cite{MinsterSaibabaKilmer2020,SunGuoLuoTroppUdell2020}, on the
    randomized rounding of tensor-train
    sums~\cite{AlDaasEtAl2023,PhamMoonKim2026} and on the factor sketches
    of~\cite{SmithEtAl2026}.
\end{itemize}
The experiments verify the solver against a FOM with the same
discretization, a manufactured solution and spectral reference data.  They
measure the cost of a step up to $4096^3$ cells and, for the lid-driven
cavity at $\mathrm{Re}=1000$, compare accuracy and cost with the FOM up to
$256^3$, continue on $512^3$ and $1024^3$, beyond the reach of a serial FOM,
where the step has to shrink with the square of the grid spacing for the
accuracy of the interpolated convection, not for stability, and measure
what the interpolation costs in accuracy and which ranks the flow needs.

\begin{table}[!htbp]
\centering
\caption{Treatment of each term in the full-order model (FOM) and in the
DLRA, for $N$ cells and rank~$r$ per direction.  The last column gives the
approximation the DLRA introduces in addition to rank truncation.}
\label{tab:terms}
\small
\setlength{\tabcolsep}{4pt}
\newcolumntype{L}[1]{>{\raggedright\arraybackslash}p{#1}}
\begin{tabular}{L{0.15\textwidth} L{0.19\textwidth} L{0.40\textwidth} L{0.19\textwidth}}
\toprule
term & FOM & DLRA & added approximation \\
\midrule
storage & $4N^3$ values & Tucker factors and cores, about $4(3Nr+r^3)$ values & --- \\
\addlinespace[2pt]
diffusion $\nu\Delta\mathbf{u}$ & 7-point stencil, exact exponential (FFT) & same operator, with $e^{h\Lop}$ as three 1D exponentials on the factors, $\phifun_j$ by quadrature (Section~\ref{sec:quadrature}) & quadrature, below $10^{-5}$ of the $\phifun$-term \\
\addlinespace[2pt]
convection $(\mathbf{u}\cdot\nabla)\mathbf{u}$ & central advective stencil at all $N^3$ points & same stencil at $r^3$ points and $r$ fibers per direction, interpolatory projection of rank $\le2r$ (Sections~\ref{sec:interp}, \ref{sec:fibers}) & interpolation \\
\addlinespace[2pt]
boundary forcing & source term & exact rank-$1$ source in every stage (eq.~\eqref{eq:semidiscrete-fom}) & none \\
\addlinespace[2pt]
pressure forcing $-\nabla p^n$ & source term & exact rank-$r$ source in every stage (Section~\ref{sec:piso}) & none \\
\addlinespace[2pt]
pressure Poisson & cosine-transform solve & exponential sum of 1D exponentials on the factors (Section~\ref{sec:poisson}) & sum fit, $10^{-2}$ relative \\
\addlinespace[2pt]
velocity correction & MAC gradient & gradient fused with the correction before truncation (Section~\ref{sec:poisson}) & --- \\
\addlinespace[2pt]
sums of tensors & --- & randomized truncation of the whole sum (Section~\ref{sec:rounding}) & sampled, residual monitored \\
\bottomrule
\end{tabular}
\end{table}

\section{Discretization and dynamical low-rank approximation}\label{sec:structures}

This section sets up the two low-rank models: the staggered discretization
as a system of tensor differential equations
(Section~\ref{sec:tucker-cfd}), the Tucker manifold and its orthogonal
tangent projection (Section~\ref{sec:tangent}), the interpolatory
projection (Section~\ref{sec:interp}), and the orthogonal and the
interpolatory DLRA with their error bounds (Section~\ref{sec:dlr-tucker}).

\subsection{Full-order model}\label{sec:tucker-cfd}

We consider the incompressible Navier--Stokes equations on a cuboid
domain $\Omega\subset\R^3$,
\begin{equation}\label{eq:ns}
  \frac{\partial \mathbf{u}}{\partial t}
  + (\mathbf{u}\cdot\nabla)\mathbf{u}
  = \nu\,\Delta\mathbf{u} - \nabla p,
  \qquad
  \nabla\cdot\mathbf{u} = 0,
\end{equation}
with velocity $\mathbf{u} = (u,v,w)$, pressure~$p$ and kinematic
viscosity~$\nu>0$.  They are discretized on a tensor-product grid of
$N_1\times N_2\times N_3$ cells with the staggered (MAC) arrangement: $u$,
$v$ and $w$ are stored at the midpoints of the $x$-, $y$- and $z$-faces,
and the pressure at the cell centres.  For no-slip walls ($\mathbf{u} \cdot n = 0$) the three
velocity components therefore live on three differently shaped lattices,
of sizes $(N_1{-}1)\times N_2\times N_3$, $N_1\times (N_2{-}1)\times N_3$
and $N_1\times N_2\times (N_3{-}1)$. The method uses only the structure
of the semi-discrete system below; the stencils used in the experiments
are given in Section~\ref{sec:protocol}.

After discretization in space, each velocity component $c\in\{u,v,w\}$ is a
third-order tensor~$\mathcal{Y}_c$ on its own lattice, and the pressure is a
tensor~$p$ on the cells.  With
$\mathbf{Y}=(\mathcal{Y}_u,\mathcal{Y}_v,\mathcal{Y}_w)$, the semi-discrete
equations read
\begin{equation}\label{eq:semidiscrete-fom}
  \dot{\mathbf{Y}} = \Lop\mathbf{Y} + \mathcal{G}(\mathbf{Y}) + \mathbf{b}(t) - \Grad p,
  \qquad
  \Div\mathbf{Y} = 0,
\end{equation}
where the linear operator~$\Lop$ is the discrete diffusion, the quadratic
map~$\mathcal{G}$ minus the discrete convection, $\mathbf{b}$ a given source, and
$\Div$ and $\Grad$ the discrete divergence and gradient. The source, which we call the boundary
forcing, carries the velocity of the walls and, in the verification, a body
force.  We
write $\Lop_c$, $\mathcal{G}_c$ and $\mathbf{b}_c$ for the component~$c$;
the diffusion acts on each component separately,
$(\Lop\mathbf{Y})_c=\Lop_c\mathcal{Y}_c$.  The constraint is enforced by a
pressure correction (Section~\ref{sec:piso}).

Since the diffusion acts on each direction separately, the operator $\Lop_c$ is a Kronecker
sum of operators:
\begin{equation}\label{eq:kron-sum}
  \Lop_c
  = \nu\bigl(
      D_1 \kron I \kron I
    + I \kron D_2 \kron I
    + I \kron I \kron D_3
    \bigr),
\end{equation}
where $D_k$ is the tridiagonal second-difference matrix along
direction~$k$, with the boundary conditions built in (it depends on~$c$,
which we do not write).  Equivalently,
$\Lop\mathcal{Y}=\nu\sum_k\mathcal{Y}\nmode{k}D_k$, where the
\emph{mode-$k$ product} $\mathcal{Y}\nmode{k}M$ applies the matrix~$M$ to
the $k$th index of~$\mathcal{Y}$.  Hence, for a time step~$h$,
\begin{equation}\label{eq:exp-factor}
  e^{h\Lop}
  = e^{h\nu D_1} \kron e^{h\nu D_2} \kron e^{h\nu D_3}.
\end{equation}

\subsection{Tucker manifold and orthogonal tangent projection}\label{sec:tangent}

We approximate each component, a tensor in $\R^{n_1\times n_2\times n_3}$
with $n_k=N_k$ or $N_k-1$, in \emph{Tucker format},
\begin{equation}\label{eq:tucker}
  \mathcal{Y}
  = \core \nmode{1} U_1 \nmode{2} U_2 \nmode{3} U_3,
  \qquad
  \mathcal{Y}[i_1,i_2,i_3]
  = \sum_{a_1,a_2,a_3}
    \core[a_1,a_2,a_3]\,
    U_1[i_1,a_1]\,U_2[i_2,a_2]\,U_3[i_3,a_3],
\end{equation}
with a core $\core\in\R^{r_1\times r_2\times r_3}$ and factors
$U_k\in\R^{n_k\times r_k}$ with orthonormal columns.  The columns of $U_k$
are one-dimensional basis functions along direction~$k$: rank~$r$ means
$r$ basis functions per direction and an $r\times r\times r$ core, not $r$
global modes as in a POD expansion.  The storage is
$\sum_kn_kr_k+r_1r_2r_3\approx3Nr+r^3$ against $N^3$; a scalar rank~$r$
means $r_k=\min(r,n_k)$ for each mode and component.  A mode-$k$ product acts on the factor alone,
$U_k\mapsto MU_k$, so by~\eqref{eq:exp-factor}
\begin{equation}\label{eq:exp-tucker}
  e^{h\Lop}\,\mathcal{Y}
  = \core \nmode{1}\bigl(e^{h\nu D_1}U_1\bigr)
          \nmode{2}\bigl(e^{h\nu D_2}U_2\bigr)
          \nmode{3}\bigl(e^{h\nu D_3}U_3\bigr)
\end{equation}
has the rank of~$\mathcal{Y}$; a thin QR factorization of each new factor,
absorbed into the core, restores orthonormality.

The tensors of multilinear rank $\mathbf{r}=(r_1,r_2,r_3)$ form a smooth
embedded submanifold $\Mr\subset\R^{n_1\times n_2\times n_3}$, whose
tangent space at $\mathcal{Y}$ is~\cite{KochLubich2010}
\begin{equation}\label{eq:tangent}
  \TYM=\Bigl\{\dot\core\nmode{1}U_1\nmode{2}U_2\nmode{3}U_3
  +\sum_{k=1}^3\core\nmode{k}\dot U_k\nmode{\ell}U_\ell\nmode{m}U_m
  \;:\;\dot\core\in\R^{r_1\times r_2\times r_3},\
  \dot U_k\in\R^{n_k\times r_k},\ U_k^\top\dot U_k=0\Bigr\},
\end{equation}
with $\{k,\ell,m\}=\{1,2,3\}$, of dimension $r_1r_2r_3+\sum_k(n_k-r_k)r_k$.
Each term of a tangent vector thus varies the core or one of the three
bases, not two at once.
The orthogonal projection onto~$\TYM$
is~\cite{KochLubich2010}, \cite[eq.~(32)]{CarrelKressnerLamVandereycken2025}
\begin{equation}\label{eq:PO}
  \PO[\mathcal{Z}]
  = \mathcal{Z}\nmode{1}U_1U_1^\top\nmode{2}U_2U_2^\top\nmode{3}U_3U_3^\top
  + \sum_{k=1}^3\mathrm{ten}_k\bigl((I-U_kU_k^\top)\,\mathcal{Z}_{(k)}\,V_kV_k^\top\bigr),
\end{equation}
where the mode-$k$ unfolding $\mathcal{Z}_{(k)}\in\R^{n_k\times n_\ell n_m}$
is the matrix whose columns are the lines of~$\mathcal{Z}$ along direction~$k$,
$\mathrm{ten}_k$ its inverse, and $V_k=(U_m\kron U_\ell)\,Q_k$, $\ell<m$,
with $Q_k\in\R^{r_\ell r_m\times r_k}$ an orthonormal basis of the row
space of the core unfolding~$C_{(k)}\in\R^{r_k\times r_\ell r_m}$. 

In~\eqref{eq:PO}, $\mathcal{Z}$ enters through the contractions
$U_k^\top\mathcal{Z}_{(k)}$ and $\mathcal{Z}_{(k)}V_k$ with dense bases, so
every entry of~$\mathcal{Z}$ is needed.  For the convection,
$\mathcal{Z}=\mathcal{G}_c(\mathbf{Y})$, this means evaluating and storing
it on the whole grid at every step: $\mathcal{O}(N^3)$ operations and
memory, as for the FOM.  The interpolatory projection of the next
subsection has the same form, but replaces these contractions by the
selection of a few rows and columns: it needs the convection only at a few
points and grid lines.

\subsection{Interpolatory tangent projection}\label{sec:interp}

Following~\cite{CarrelKressnerLamVandereycken2025}, the interpolatory projection
replaces each orthogonal projector in~\eqref{eq:PO} by an interpolatory one.
For each mode let $S_k\in\R^{n_k\times r_k}$ select $r_k$ indices (columns
of the identity), let $S_{V_k}\in\R^{n_\ell n_m\times r_k}$ select $r_k$
columns of the mode-$k$ unfolding, and let
\begin{equation}\label{eq:Pk}
  \Pk_k=U_k(S_k^\top U_k)^{-1}S_k^\top,
  \qquad
  \Pk_{V_k}=S_{V_k}(V_k^\top S_{V_k})^{-1}V_k^\top .
\end{equation}
The interpolatory projection is~\cite[eqs.~(33)--(34)]{CarrelKressnerLamVandereycken2025}
\begin{equation}\label{eq:PI}
  \PI[\mathcal{Z}]
  = \mathcal{Z}\nmode{1}\Pk_1\nmode{2}\Pk_2\nmode{3}\Pk_3
  + \sum_{k=1}^3\mathrm{ten}_k\bigl((I-\Pk_k)\,\mathcal{Z}_{(k)}\,\Pk_{V_k}\bigr).
\end{equation}
The selections are computed from the factors
of~$\mathcal{Y}$~\cite[Algorithm~2]{CarrelKressnerLamVandereycken2025}:
\begin{itemize}
  \item $S_k$: QDEIM~\cite{DrmacGugercin2016}, i.e.\ the first $r_k$
    pivots of a column-pivoted QR factorization of~$U_k^\top$;
  \item $S_{V_k}$, first stage: the candidates are restricted to the
    $r_\ell r_m$ index pairs of $S_m\kron S_\ell$, where $V_k$ takes the
    values $\hat V_k=(S_m^\top U_m\kron S_\ell^\top U_\ell)\,Q_k$;
  \item $S_{V_k}$, second stage: QDEIM applied to an orthonormal
    basis~$\hat Q_k$ of $\mathrm{range}(\hat V_k)$ picks $r_k$ of these
    pairs.
\end{itemize}
QDEIM applied to $V_k$ itself would form all its $n_\ell n_m$ rows, at a
cost of order $N^2r^2$ per mode.  The first stage avoids this and keeps the
cost of $S_{V_k}$ independent of the grid.
The selections are recomputed whenever the factors change.

\begin{lemma}[\cite{CarrelKressnerLamVandereycken2025}, Lemmas~15--17]\label{lem:PI}
Let $\mathcal{Y}\in\Mr$ and let $S_k^\top U_k$ and $V_k^\top S_{V_k}$ be
invertible.  Then
\begin{enumerate}
  \item $\PI$ is a projector onto $\TYM$: $\PI\PI=\PI$,
    $\PO\PI=\PI$ and $\PI\PO=\PO$;
  \item for every $\mathcal{Z}$,
    $\fnorm{\mathcal{Z}-\PI[\mathcal{Z}]}\le\kappa_{\mathcal{Y}}\,
    \fnorm{\mathcal{Z}-\PO[\mathcal{Z}]}$ with
    \begin{equation}\label{eq:kappa}
      \kappa_{\mathcal{Y}}
      =\sum_{k=1}^3\norm{(S_k^\top U_k)^{-1}}_2\norm{(V_k^\top S_{V_k})^{-1}}_2
      +\prod_{k=1}^3\norm{(S_k^\top U_k)^{-1}}_2;
    \end{equation}
  \item with the two-stage selection,
    $\norm{(V_k^\top S_{V_k})^{-1}}_2\le\norm{(S_\ell^\top U_\ell)^{-1}}_2
    \norm{(S_m^\top U_m)^{-1}}_2\norm{(S_{\hat Q_k}^\top\hat Q_k)^{-1}}_2$,
    where $S_{\hat Q_k}$ is the second-stage selection.
\end{enumerate}
\end{lemma}

Lemma~\ref{lem:PI} is what allows the interpolatory projection to replace
the orthogonal one.  Item~1 says that $\PI[\mathcal{Z}]$ is a tangent
vector, so that a DLRA driven by~$\PI$ stays on~$\Mr$, and that $\PI$ is
exact when $\mathcal{Z}$ is itself a tangent vector.  Item~2 says that its
error is at most $\kappa_{\mathcal{Y}}$ times the smallest error any tangent
vector can achieve, that of~$\PO$.  If the rank represents the convection
well, so does~$\PI$, up to the factor~$\kappa_{\mathcal{Y}}$, which depends
only on the selected indices and is computed during the run
(Appendix~\ref{app:checks}).  This factor carries through the rest of the
analysis: it enters the error bounds of the interpolatory DLRA
(Proposition~\ref{prop:continuous}) and of its time integration
(Theorem~\ref{thm:perk}), and Section~\ref{sec:cavity} compares it with
the amplification observed in the cavity.

The gain is in cost.  Unlike~\eqref{eq:PO}, \eqref{eq:PI} needs only a few
entries of~$\mathcal{Z}$: the $r_1r_2r_3$ \emph{points}
$\mathcal{Z}\nmode{1}S_1^\top\nmode{2}S_2^\top\nmode{3}S_3^\top$ for the
core block and, for block~$k$, the $r_k$ mode-$k$ \emph{fibers}
$\mathcal{Z}_{(k)}S_{V_k}$, whole grid lines along direction~$k$
(Figure~\ref{fig:fibers}).  These
are $\mathcal{O}(r^3+\sum_kn_kr_k)$ entries
\cite[Sec.~5.1]{CarrelKressnerLamVandereycken2025}, against $n_1n_2n_3$
for~\eqref{eq:PO}.  The result is a Tucker tensor of multilinear rank at
most~$2\mathbf{r}$.  Section~\ref{sec:fibers} evaluates the convection at
these entries and assembles the result.

\subsection{Orthogonal and interpolatory DLRA}\label{sec:dlr-tucker}

Consider a tensor ODE
\[
  \dot{\mathcal{A}}=F(t,\mathcal{A})
  =\Lop\mathcal{A}+\mathcal{G}(\mathcal{A})+\mathbf{s}(t)
\]
with a given source~$\mathbf{s}$.  For the momentum equation
of~\eqref{eq:semidiscrete-fom} with the pressure held fixed,
$\mathbf{s}=\mathbf{b}-\Grad p$ (Section~\ref{sec:piso}).  The
\emph{orthogonal DLRA} seeks $\mathcal{Y}(t)\in\Mr$ with
$\dot{\mathcal{Y}}=\PO[F(t,\mathcal{Y})]$.  This is the Dirac--Frenkel
time-dependent variational principle: at each time, $\dot{\mathcal{Y}}$ is
the tangent vector closest to the vector field.  The \emph{interpolatory
DLRA} uses~$\PI$ only where it is needed, on the convection:
\begin{equation}\label{eq:interp-dlra}
  \dot{\mathcal{Y}}=\Lop\mathcal{Y}+\PO[\mathbf{s}(t)]+\PI[\mathcal{G}(\mathcal{Y})].
\end{equation}
The diffusion needs no projection: $e^{t\Lop}$ maps $\Mr$ into itself
by~\eqref{eq:exp-tucker}, so $\Lop\mathcal{Y}\in\TYM$.  The source is
given as a Tucker tensor of low rank ($\mathbf{b}$, and $\Grad p$ for a
pressure~$p$ in Tucker format), so $\PO[\mathbf{s}]$ can be computed from its
factors, without a full-grid array; $\PI$ would save nothing there and
would amplify its normal component by up to~$\kappa_{\mathcal{Y}}$
(Lemma~\ref{lem:PI}).  The convection, in contrast, is evaluated entry by
entry from its stencil, and must be sampled.

The selections are piecewise constant in~$\mathcal{Y}$, so the right-hand
side of~\eqref{eq:interp-dlra} is discontinuous where a selection changes.
Its solutions are understood in the sense of Filippov: where a selection
changes, the solution moves with a convex combination of the right-hand
sides of the neighbouring selections.  This makes~\eqref{eq:interp-dlra} a
well-posed differential inclusion~\cite[Sec.~3]{CarrelKressnerLamVandereycken2025}.

\begin{assumption}\label{ass:field}
In a neighbourhood of the exact solution $\mathcal{A}(t)$, $0\le t\le T$:
\begin{enumerate}
  \item[(i)] \emph{Regularity.} $F$ is bounded and one-sided Lipschitz
    in~$\mathcal{A}$ with constant~$\ell_F$, $\mathcal{G}$ is
    sufficiently smooth and Lipschitz with constant~$L_{\mathcal{G}}$, and
    $\mathbf{s}$ is smooth.
  \item[(ii)] \emph{Diffusion.} $\Lop$ is linear with logarithmic
    norm~$\ell_\Lop$, and for every $\mathcal{Y}\in\Mr$ and $t\ge0$,
    \[
      \Lop\mathcal{Y}\in\TYM,
      \qquad
      e^{t\Lop}\mathcal{Y}\in\Mr.
    \]
  \item[(iii)] \emph{Small normal components.} For every
    $\mathcal{Y}\in\Mr$,
    \[
      \fnorm{F(t,\mathcal{Y})-\PO[F(t,\mathcal{Y})]}\le\varepsilon_{\mathbf r},
      \qquad
      \fnorm{\mathcal{G}(\mathcal{Y})-\PO[\mathcal{G}(\mathcal{Y})]}\le\varepsilon_{\mathcal{G}}.
    \]
\end{enumerate}
\end{assumption}
For the diffusion~\eqref{eq:kron-sum}, item~(ii) holds with
$\ell_\Lop\le0$ by~\eqref{eq:exp-tucker}.  The selections need no
assumption.  Let $\kappa$ be the supremum of~$\kappa_{\mathcal{Y}}$ over
$\mathcal{Y}\in\Mr$ in this neighbourhood.  It is finite: QDEIM bounds
each $\norm{(S_k^\top U_k)^{-1}}_2$ by a constant that depends only on
$n_k$ and~$r_k$~\cite[Theorem~2.1]{DrmacGugercin2016}, and item~3 of
Lemma~\ref{lem:PI} then bounds $\norm{(V_k^\top S_{V_k})^{-1}}_2$.

\begin{proposition}[Accuracy of the continuous models]\label{prop:continuous}
Under Assumption~\ref{ass:field}, the orthogonal DLRA satisfies
\begin{equation}\label{eq:dlra-error}
  \fnorm{\mathcal{A}(t)-\mathcal{Y}(t)}
  \le e^{t\ell_F}\fnorm{\mathcal{A}(0)-\mathcal{Y}(0)}
  +\varepsilon_{\mathbf r}\int_0^te^{(t-s)\ell_F}\,\dd s,
\end{equation}
and every Filippov solution of the interpolatory DLRA satisfies the same
bound with $\varepsilon_{\mathbf r}$ replaced by
$\varepsilon_{\mathbf r}+(1+\kappa)\,\varepsilon_{\mathcal{G}}$.
\end{proposition}

For the orthogonal DLRA this is the classical
estimate~\cite{KieriVandereycken2019}.  For the interpolatory DLRA, the
proof of~\cite[Theorem~10]{CarrelKressnerLamVandereycken2025} for matrices
carries over to Tucker tensors.  Its only new ingredient is the defect
of~\eqref{eq:interp-dlra},
\[
  (I-\PO)[\mathbf{s}]+(I-\PI)[\mathcal{G}]
  =(I-\PO)[F]-(I-\PO)[\mathcal{G}]+(I-\PI)[\mathcal{G}],
\]
whose norm is at most $\varepsilon_{\mathbf r}+(1+\kappa)\,\varepsilon_{\mathcal{G}}$
by item~2 of Lemma~\ref{lem:PI}.

Three remarks on Proposition~\ref{prop:continuous}:
\begin{itemize}
  \item \emph{Low-rank error only.}  $\mathcal{A}$ is the FOM solution, so
    the bound does not contain the discretization error of the FOM.
  \item \emph{Lower bound.}  Since $\mathcal{Y}(t)\in\Mr$, no method of
    rank~$\mathbf r$ is more accurate than the best approximation:
    \[
      \inf_{\mathcal{Z}\in\Mr}\fnorm{\mathcal{A}(t)-\mathcal{Z}}
      \le\fnorm{\mathcal{A}(t)-\mathcal{Y}(t)}.
    \]
    The sequentially truncated HOSVD of~$\mathcal{A}(t)$, the
    \emph{truncated FOM}, is within a factor~$\sqrt3$ of this
    infimum~\cite{VannieuwenhovenVandebrilMeerbergen2012}.
  \item \emph{Price of interpolation.}  The two bounds differ only by
    $(1+\kappa)\,\varepsilon_{\mathcal{G}}$: the interpolatory DLRA is as
    accurate as the orthogonal DLRA when the rank represents the
    convection well.
\end{itemize}
Section~\ref{sec:cavity} measures these errors in a lid-driven cavity.  At
$\mathrm{Re}=1000$ the orthogonal DLRA stays within a factor~$4$ of the
truncated FOM, the interpolatory DLRA within a further factor~$8$, and the
observed amplification of the normal component is at most $4\%$
of~$\kappa$.

\section{Time integration and pressure correction}\label{sec:integrator}

  We now discuss the time integration of the models of Section~\ref{sec:dlr-tucker}.  
  A time step of the solver splits~\eqref{eq:semidiscrete-fom}
  into two parts: a predictor advances the momentum equations for the current
  pressure with a projected exponential Runge--Kutta method
  (Section~\ref{sec:perk}), and a pressure correction restores the constraint
  $\Div\mathbf{Y}=0$, up to the truncation, and updates the pressure
  (Section~\ref{sec:piso}).  Section~\ref{sec:step} assembles the step, and
  Section~\ref{sec:adaptive} discusses rank-adaptivity based on a tolerance.

\subsection{Projected exponential Runge--Kutta methods}\label{sec:perk}

We discretize~\eqref{eq:interp-dlra} in time with the projected exponential
Runge--Kutta (PERK) methods of~\cite{CarrelVandereycken2024}, the
exponential counterparts of the projected Runge--Kutta methods
of~\cite{KieriVandereycken2019}.  They use the $\varphi$-functions
\begin{equation}\label{eq:phi}
  \phifun_0(z) = e^z,\quad
  \phifun_1(z) = \frac{e^z - 1}{z},\quad
  \phifun_2(z) = \frac{e^z - 1 - z}{z^2}.
\end{equation}
Let $\mathcal{G}_i$ be the interpolated convection at the $i$th stage
value.  The methods of orders~$1$ and~$2$ read:
\begin{itemize}
  \item \textbf{PERK1} (projected exponential Euler, order 1):
  \begin{equation}\label{eq:perk1}
    \mathcal{Y}_{n+1}
    = \Tr\!\Big(
        e^{h\Lop}\,\mathcal{Y}_n
      + h\,\phifun_1(h\Lop)\,\bigl(\mathcal{G}_1 + \mathbf{s}(t_n)\bigr)
      \Big),
    \qquad \mathcal{G}_1=\mathcal{P}^{\angle}_{\mathcal{Y}_n}[\mathcal{G}(\mathcal{Y}_n)];
  \end{equation}
  \item \textbf{PERK2} (two stages, $c_2=\tfrac12$, order 2):
  \begin{equation}\label{eq:perk2}
    \begin{aligned}
      \mathcal{Y}_{n+\frac12}
      &= \Tr\!\Big(
          e^{\frac{h}{2}\Lop}\,\mathcal{Y}_n
        + \tfrac{h}{2}\,\phifun_1\!\bigl(\tfrac{h}{2}\Lop\bigr)\,
          \bigl(\mathcal{G}_1+\mathbf{s}(t_n)\bigr)
        \Big),
      \qquad
      \mathcal{G}_2
      = \mathcal{P}^{\angle}_{\mathcal{Y}_{n+\frac12}}
         [\mathcal{G}(\mathcal{Y}_{n+\frac12})], \\
      \mathcal{Y}_{n+1}
      &= \Tr\!\Big(
          e^{h\Lop}\,\mathcal{Y}_n
        + h\,\phifun_1(h\Lop)\,\bigl(\mathcal{G}_1+\mathbf{s}(t_n)\bigr)
        + 2h\,\phifun_2(h\Lop)\,\bigl(\mathcal{G}_2 - \mathcal{G}_1
          +\mathbf{s}(t_n+\tfrac{h}{2})-\mathbf{s}(t_n)\bigr)
        \Big).
    \end{aligned}
  \end{equation}
\end{itemize}
Here $\Tr$ is the truncation to multilinear rank~$\mathbf{r}$
(Section~\ref{sec:rounding}).
The diffusion is integrated exactly: $e^{h\Lop}$ acts on the factors
by~\eqref{eq:exp-tucker} and preserves the rank, and the action of
$\phifun_1(h\Lop)$ and $\phifun_2(h\Lop)$ is computed by quadrature
(Section~\ref{sec:quadrature}). The source, a Tucker tensor of low rank,
is applied unprojected, and the truncation returns every stage to~$\Mr$. To discretize~\eqref{eq:interp-dlra} exactly, the source can be projected
as well, at the same cost, and Theorem~\ref{thm:perk} below then holds with a larger constant~$C_2$.
We now state the assumptions on the scheme and the error bound of the PERK methods for Tucker tensors.

Let $\widetilde{\mathcal{P}}_{\mathcal{Y}}$ be the projection of the
convection onto~$\TYM$: $\PI$ as in~\eqref{eq:perk1}--\eqref{eq:perk2},
or $\PO$ for the orthogonal DLRA.  Its defect over the stage values is
\[
  \eta=\max\fnorm{\widetilde{\mathcal{P}}_{\mathcal{Y}}[\mathcal{G}(\mathcal{Y})]-\mathcal{G}(\mathcal{Y})}.
\]
For~$\PO$ we have $\eta\le\varepsilon_{\mathcal{G}}$, and for~$\PI$ we have
$\eta\le\kappa\,\varepsilon_{\mathcal{G}}$ by Lemma~\ref{lem:PI}.

\begin{assumption}\label{ass:scheme}
For every $n$ with $(n+1)h\le T$:
\begin{enumerate}
  \item[(i)] the iterate $\mathcal{Y}_n$ and, for PERK2, the stage value
    $\mathcal{Y}_{n+\frac12}$ have multilinear rank exactly~$\mathbf r$
    and lie in the neighbourhood of Assumption~\ref{ass:field};
  \item[(ii)] the orthogonal DLRA $\dot{\mathcal{Y}}=\PO[F(t,\mathcal{Y})]$
    with $\mathcal{Y}(t_n)=\mathcal{Y}_n$ has a solution in~$\Mr$ on
    $[t_n,t_{n+1}]$, in the same neighbourhood.
\end{enumerate}
\end{assumption}
Item~(i) makes the projections and Assumption~\ref{ass:field} applicable
at the stage values.  Item~(ii) gives the flow with which the proof
compares each step; it fails only if this flow leaves the neighbourhood or
a singular value of one of its core unfoldings reaches zero within the
step.  The iteration then remains defined but the theorem gives no bound;
a vanishing singular value means that the rank exceeds what the flow
actually needs. A practical solution is the rank-adaptive variant presented below in Section~\ref{sec:adaptive}.

\begin{theorem}[PERK for Tucker tensors]\label{thm:perk}
Let Assumptions~\ref{ass:field} and~\ref{ass:scheme} hold, and let
$\mathcal{Y}_n$ be the PERK$p$ iterates, $p\in\{1,2\}$, from
$\mathcal{Y}_0\in\Mr$, with $\Tr$ the sequentially truncated HOSVD.  Then,
for $h\le h_0$ and $nh\le T$,
\begin{equation}\label{eq:perk-error}
  \fnorm{\mathcal{Y}_n-\mathcal{A}(t_n)}
  \le e^{t_nL^*}\fnorm{\mathcal{Y}_0-\mathcal{A}(0)}
     + C_1\,h^p\sum_{j=1}^{p}\max_{0\le t\le t_n}\fnorm{f^{(j)}(t)}
     + C_2\,(\varepsilon_{\mathbf r}+\eta),
\end{equation}
with $f(t)=\mathcal{G}(\mathcal{A}(t))+\mathbf{s}(t)$,
$L^*=\ell_F+(1+\sqrt3)\,\beta_p(h\ell_\Lop)\,L_{\mathcal{G}}+\mathcal{O}(h)$,
$\beta_1=2\phifun_1$ and $\beta_2=2\phifun_1+4\phifun_2$; $L^*$ is bounded
uniformly in $h\le h_0$, and $\beta_p\le2p$ for $\ell_\Lop\le0$.  The constants
$C_1$, $C_2$ depend only on $\ell_F$, $\ell_\Lop$, $L_{\mathcal{G}}$,
$h_0$, $T$ and~$c_2$: not on $n$, $\varepsilon_{\mathbf r}$, $\eta$, the
norm of~$\Lop$, or the singular values of the core unfoldings, which enter
only through Assumption~\ref{ass:scheme}(ii).
\end{theorem}

For matrices, with the SVD truncation, the orthogonal projection and no source, bounds of this form are~\cite[Theorems~10 and~11]{CarrelVandereycken2024}. Appendix~\ref{app:proof} contains the proof. The bound depends on
the logarithmic norm of~$\Lop$, not on its norm: it is uniform in the
stiffness of the diffusion, but not in the grid, since $L_{\mathcal{G}}$
grows like $1/\dx$ for the discrete convection.  It covers the predictor
for a fixed pressure; the pressure correction follows in
Section~\ref{sec:piso}.

\subsection{Pressure correction}\label{sec:piso}

The predictor does not enforce $\Div\mathbf{Y}=0$.  We use the
\emph{incremental} projection method of van~Kan~\cite{vanKan1986}, a
pressure-correction scheme in the line of
Chorin~\cite{Chorin1968,GuermondMinevShen2006}: the predictor carries the
gradient of the pressure~$p^n$ as a forcing, and a correction adds an
increment~$\delta p$ and removes its gradient from the velocity.  The
pressure~$p^n$ makes the velocity of the step ending at~$t_n$ solenoidal,
so it approximates $p(t_n-h/2)$, not $p(t_n)$; as the forcing of the next
step it lags by~$\mathcal{O}(h)$, and $\delta p$ makes up the difference.

In Tucker form, the MAC divergence $\Div$ and gradient $\Grad$
of~\eqref{eq:semidiscrete-fom} read
\[
  \Div\mathbf{Y}=\sum_{d=1}^3\mathcal{Y}_d\nmode{d}D_d^{f\to c},
  \qquad
  (\Grad p)_d=p\nmode{d}D_d^{c\to f},
  \qquad
  D_d^{c\to f}=-\bigl(D_d^{f\to c}\bigr)^\top,
\]
where $D_d^{f\to c}$ is the one-dimensional first difference along
direction~$d$ (not the second difference $D_k$ of~\eqref{eq:kron-sum}).  On
a uniform grid with no-flux walls, $\Grad=-\Div^\top$ by summation by parts,
and the discrete pressure Laplacian $\Div\Grad=-\Div\Div^\top$ is
diagonalized by the type-II cosine transform in each direction.  We write
$\lambda_j\ge0$ for the eigenvalues of $\Div\Div^\top$; $\lambda=0$ only for
the constant mode.

For a predicted velocity $\mathbf{Y}^*$, the exact correction is the
$\ell^2$-orthogonal projection onto the discretely divergence-free fields,
\[
  \mathbf{Y}^*\mapsto\Pi\mathbf{Y}^*,
  \qquad
  \Pi=I-\Div^\top\bigl(\Div\Div^\top\bigr)^{+}\Div .
\]
Since $\norm{\Pi}_2=1$, it never amplifies the error of the predictor.
We replace the pseudo-inverse $(\Div\Div^\top)^{+}$ by an exponential sum
$\Theta$ with the same eigenvectors (Section~\ref{sec:poisson}).  Its
eigenvalues and their largest relative error are
\[
  \theta(\lambda_j)=\sum_{i=1}^Lw_ie^{-t_i\lambda_j}\approx\frac1{\lambda_j},
  \qquad
  \delta=\max_{\lambda_j>0}\bigl|1-\lambda_j\theta(\lambda_j)\bigr| .
\]
One correction followed by truncation to rank~$\mathbf{r}$ is
\begin{equation}\label{eq:correction}
  \mathbf{Y}\;\mapsto\;\Tr\bigl(\mathbf{Y}-h\,\Grad\,\delta p\bigr),
  \qquad
  p\;\mapsto\;\Tr\bigl(p+\Tr(\delta p)\bigr),
  \qquad
  \delta p=-h^{-1}\Theta\,\Div\mathbf{Y},
\end{equation}
so that $\mathbf{Y}-h\Grad\delta p=\mathbf{Y}-\Div^\top \Theta \Div\mathbf{Y}$.
Section~\ref{sec:poisson} computes this from the factors.

\begin{lemma}[Two corrections]\label{lem:correction}
Let $\mathbf{Y}^{(1)}$ and $\mathbf{Y}^{(2)}$ be obtained from
$\mathbf{Y}^{(0)}=\mathbf{Y}^*$ by two velocity corrections~\eqref{eq:correction},
and let $e_j$ be the Frobenius norm of the truncation error of the
$j$th one.  Then
\begin{equation}\label{eq:div-bound}
  \norm{\Div\mathbf{Y}^{(2)}}_2
  \le \delta^2\norm{\Div\mathbf{Y}^*}_2
  + \delta\,\norm{\Div}_2\,e_1 + \norm{\Div}_2\,e_2,
  \qquad
  \norm{\Div}_2\le2\bigl(\dx^{-2}+\dy^{-2}+\dz^{-2}\bigr)^{1/2}.
\end{equation}
\end{lemma}

\begin{proof}
We identify face and cell fields with vectors and write $\|\cdot\|_2$ for
the Euclidean norm, which is the Frobenius norm of the tensors.

\emph{Spectral form.}  $\Div\Div^\top$ is symmetric positive semidefinite
with orthonormal eigenvectors~$v_j$, the cosine modes, and eigenvalues
$\lambda_j\ge0$; $\lambda_j=0$ only for the constant vector~$v_0$.  The
exponential sum has the same eigenvectors,
$\Theta=\sum_j\theta(\lambda_j)v_jv_j^\top$.

\emph{No constant mode.}  For every face field~$\mathbf{X}$,
$\mathbf{1}^\top\Div\mathbf{X}=(\Div^\top\mathbf{1})^\top\mathbf{X}
=-(\Grad\mathbf{1})^\top\mathbf{X}=0$, since the gradient of a constant
vanishes.  Hence $\Div\mathbf{X}$ lies in
$R=\operatorname{span}\{v_j:\lambda_j>0\}$.

\emph{One correction without truncation.}  By~\eqref{eq:correction} the
corrected field is $\mathbf{Y}-\Div^\top\Theta\Div\mathbf{Y}$, and
\[
  \Div\bigl(\mathbf{Y}-\Div^\top\Theta\Div\mathbf{Y}\bigr)=M\,\Div\mathbf{Y},
  \qquad
  M=I-\Div\Div^\top\Theta=\sum_j\bigl(1-\lambda_j\theta(\lambda_j)\bigr)v_jv_j^\top .
\]
On~$R$ every coefficient has modulus at most~$\delta$, so
$\|M\,\Div\mathbf{Y}\|_2\le\delta\|\Div\mathbf{Y}\|_2$.

\emph{Truncation.}  Let
$\mathbf{E}_j=\mathbf{Y}^{(j)}-(\mathbf{Y}^{(j-1)}-\Div^\top\Theta\Div\mathbf{Y}^{(j-1)})$,
so that $\|\mathbf{E}_j\|_2=e_j$.  Then
$\Div\mathbf{Y}^{(j)}=M\,\Div\mathbf{Y}^{(j-1)}+\Div\mathbf{E}_j$, and
\[
  \|\Div\mathbf{Y}^{(j)}\|_2\le\delta\,\|\Div\mathbf{Y}^{(j-1)}\|_2+\|\Div\|_2\,e_j,
  \qquad j=1,2.
\]
Inserting the case $j=1$ into the case $j=2$ gives~\eqref{eq:div-bound}.

\emph{Norm of~$\Div$.}  $\|\Div\|_2^2$ is the largest eigenvalue of the
Kronecker sum
\[
  \Div\Div^\top
  = D_1^{f\to c}(D_1^{f\to c})^\top\kron I\kron I
  + I\kron D_2^{f\to c}(D_2^{f\to c})^\top\kron I
  + I\kron I\kron D_3^{f\to c}(D_3^{f\to c})^\top,
\]
whose one-dimensional terms have the eigenvalues
$4\Delta x_d^{-2}\sin^2(\pi m/(2N_d))\le4\Delta x_d^{-2}$.
\end{proof}

With $\delta\le10^{-2}$, each pass reduces the divergence it receives by a
factor~$\delta$ and adds that of its own truncation.  After two passes the
divergence of the predictor is reduced by~$\delta^2$, and the remainder is
dominated by that of the last truncation, $\norm{\Div}_2e_2$, which a third pass
could only reproduce.  The second pass matters when the predictor leaves a
divergence more than about $1/\delta$ times that of the truncation, as in the
first steps from rest; we apply it at every step.

During the predictor the pressure $p^n$ is fixed, and the right-hand side of
component~$c$ is
\begin{equation}\label{eq:hybrid-rhs}
  F_c(\mathbf{Y};p^n)=\mathcal{P}^{\angle}_{\mathcal{Y}_c}[\mathcal{G}_c(\mathbf{Y})]
       +\mathbf{b}_c-(\Grad p^n)_c,
  \qquad c\in\{u,v,w\},
\end{equation}
so the source of Theorem~\ref{thm:perk} is
$\mathbf{s}_c=\mathbf{b}_c-(\Grad p^n)_c$.  Like the boundary forcing, the
pressure forcing is a Tucker tensor, of the rank of~$p^n$, and is applied
unprojected (Section~\ref{sec:perk}).

Neither stage of the predictor is corrected.  Since the pressure forcing lags
by~$\mathcal{O}(h)$, the half-step velocity has a divergence
of~$\mathcal{O}(h^2)$ beyond that left by the last truncation; it reaches the
end of the step only through the second-stage convection, which carries a
factor~$h$, and so contributes~$\mathcal{O}(h^3)$ per step.
\subsection{One time step}\label{sec:step}

A complete step consists of the predictor and two pressure corrections,
\begin{equation}\label{eq:step-map}
  (\mathbf{Y}^{n+1},p^{n+1})=\mathcal{K}\circ\mathcal{K}\bigl(\Phi_h(\mathbf{Y}^n;p^n),\,p^n\bigr),
\end{equation}
where $\Phi_h$ is the PERK2 step~\eqref{eq:perk2} applied to the three
components with the right-hand sides~\eqref{eq:hybrid-rhs}, all first-stage
right-hand sides evaluated at~$\mathbf{Y}^n$ and all second-stage ones
at~$\mathbf{Y}^{n+\frac12}$, and $\mathcal{K}$ is one
correction~\eqref{eq:correction}.
Algorithm~\ref{alg:dlra-piso} lists it.

Relative to the FOM, a step makes two approximations: the interpolation of
the convection and the truncations that end every stage and every correction.
The other operations are exact up to two tolerances: the quadrature of the
$\varphi$-functions, below $10^{-5}$ of the $\varphi$-term, and the
exponential sum, $\delta\le10^{-2}$, which enters as~$\delta^2$ after the
two corrections.  Theorem~\ref{thm:perk} bounds the error of the predictor
and Lemma~\ref{lem:correction} the divergence after the corrections.

\begin{algorithm}[ht]
\caption{One DLRA time step at working rank $\mathbf{r}$.}
\label{alg:dlra-piso}
\begin{algorithmic}[1]
\Require Tucker velocity $\mathbf{Y}^n=(\mathcal{Y}_u,\mathcal{Y}_v,\mathcal{Y}_w)$ and pressure $p^n$, step $h$
\For{stage $i=1,2$} \Comment{all $c\in\{u,v,w\}$ together, eq.~\eqref{eq:perk2}}
  \State select $S_k$, $S_{V_k}$ for each $\mathcal{Y}_c$ at the stage value \Comment{QDEIM, Algorithm~2 of~\cite{CarrelKressnerLamVandereycken2025}}
  \State evaluate $\mathcal{G}_c$ at $r_1r_2r_3$ points and $r_k$ fibers per mode; assemble $\mathcal{P}^{\angle}_{\mathcal{Y}_c}[\mathcal{G}_c]$ \Comment{Section~\ref{sec:fibers}}
  \State add the source $\mathbf{s}_c$; form the $\varphi$-sum by quadrature and truncate to rank $\mathbf{r}$ \Comment{Sections~\ref{sec:quadrature}, \ref{sec:rounding}}
\EndFor
\State $\mathbf{Y}\gets\mathbf{Y}^*$, the predicted velocity from stage~$2$, and $p\gets p^n$
\For{correction $j = 1, 2$}
  \State $\delta p \gets -h^{-1}\Theta\,\Div\mathbf{Y}$
  \State $\mathcal{Y}_c \gets \Tr\bigl(\mathcal{Y}_c - h\,(\Grad\delta p)_c\bigr)$, $c\in\{u,v,w\}$
  \State $p \gets \Tr\bigl(p + \Tr(\delta p)\bigr)$
       \Comment{eq.~\eqref{eq:correction}; on the factors: Section~\ref{sec:poisson}}
\EndFor
\State \Return $\mathbf{Y}^{n+1} \gets \mathbf{Y}$, $p^{n+1}\gets p$
\end{algorithmic}
\end{algorithm}

\subsection{Rank-adaptive variant}\label{sec:adaptive}

The rank can also be chosen by a tolerance~$\tau$.  The rank-adaptive
variant uses the same step, with the two truncations of the predictor
replaced by a truncation~$\T_\tau$ that selects the ranks; the corrections
keep these ranks for the velocity and apply~$\T_\tau$ to the pressure.  In
each mode~$k$, $\T_\tau$ keeps the smallest rank~$r_k$ with
\begin{equation}\label{eq:energy-criterion}
  \sum_{i>r_k}\sigma_i^2\Big/\sum_i\sigma_i^2<\tau^2,
  \qquad r_{\min}\le r_k\le r_{\max},
\end{equation}
where $\sigma_1\ge\sigma_2\ge\cdots$ are the singular values of the mode-$k$
unfolding of the core: the criterion
of~\cite{DeLathauwerDeMoorVandewalle2000}, also used by the rank-adaptive
integrators of~\cite{CerutiKuschLubich2022,KuschStammer2023}.  The
sequentially truncated HOSVD then has a relative error of at most
$\sqrt3\,\tau$.  The selections, the interpolatory projection and the
truncations act at the current ranks, which may differ per direction and per
component. As for every rank-adaptive method, the tolerance controls the truncation error of each step, not the error of the solution, which also depends on the time and space discretizations.

\section{Realization without full-grid arrays}\label{sec:realization}

\begin{figure}[htbp]
\centering
\begin{tikzpicture}[
  font=\footnotesize,
  >={Latex[length=1.8mm]},
  box/.style={draw=black!70, rounded corners=2pt, align=center,
              minimum height=1.55cm, text width=2.5cm, inner sep=2pt},
  exact/.style={box, fill=green!9},
  interp/.style={box, fill=orange!14},
  round/.style={box, fill=blue!9},
  state/.style={draw=black!70, rounded corners=2pt, align=center,
                fill=gray!10, minimum height=0.9cm, inner sep=3pt},
  cost/.style={font=\scriptsize, text=black!60},
  flow/.style={->, semithick},
  loop/.style={->, semithick, gray!60!black},
  note/.style={font=\scriptsize, text=black!65, align=center},
  phase/.style={font=\small\bfseries, anchor=south west, inner sep=0pt},
  key/.style={draw=black!70, rounded corners=2pt, minimum width=0.5cm,
              minimum height=0.32cm}]
  \node[state] (Yn) {$\mathbf{Y}^n,\ p^n$};
  \node[interp, right=0.45cm of Yn] (sel)
    {select indices\\$S_k$, $S_{V_k}$\\(QDEIM)\\[1pt]{\scriptsize\color{black!60}$\mathcal{O}(Nr^2+r^4)$}};
  \node[interp, right=0.35cm of sel] (conv)
    {convection at\\$r^3$ points and\\$r$ fibers per mode\\[1pt]{\scriptsize\color{black!60}$\mathcal{O}(Nr^2+r^4)$}};
  \node[interp, right=0.35cm of conv] (proj)
    {interpolatory\\projection $\mathcal{P}^\angle_{\mathcal{Y}}$,\\rank $\le2\mathbf{r}$};
  \node[exact, right=0.35cm of proj] (phi)
    {$e^{h\mathcal{L}}$ on factors,\\$\varphi_j$ by quadrature,\\add source $\mathbf{s}$};
  \node[round, below=0.7cm of phi] (r1)
    {truncate to rank $\mathbf{r}$\\[1pt]{\scriptsize\color{black!60}$\mathcal{O}(q(Nr(r+\rho)+r(r+\rho)^3))$}};
  \draw[flow] (Yn) -- (sel);
  \draw[flow] (sel) -- (conv);
  \draw[flow] (conv) -- (proj);
  \draw[flow] (proj) -- (phi);
  \draw[flow] (phi) -- (r1);
  \draw[loop] (r1.west) -| node[note, pos=0.3, below] {second stage, at $\mathbf{Y}^{n+\frac12}$} (sel.south);
  \node[state, below=1.6cm of r1] (Ys) {$\mathbf{Y}^{*}$};
  \node[exact, left=0.45cm of Ys] (div)
    {divergence $\Div\mathbf{Y}$:\\three Tucker terms};
  \node[exact, left=0.35cm of div] (pois)
    {Poisson solve:\\$3L$ terms $e^{-t_i\lambda}$\\on cosine factors};
  \node[round, left=0.35cm of pois] (corr)
    {fused gradient\\correction,\\truncate to rank $\mathbf{r}$\\[1pt]{\scriptsize\color{black!60}$\mathcal{O}(L(Nr(r+\rho)+r(r+\rho)^3))$}};
  \node[state, left=0.45cm of corr] (Y1) {$\mathbf{Y}^{n+1},\ p^{n+1}$};
  \draw[flow] (r1) -- node[note, right=2pt] {after stage 2} (Ys);
  \draw[flow] (Ys) -- (div);
  \draw[flow] (div) -- (pois);
  \draw[flow] (pois) -- (corr);
  \draw[flow] (corr) -- (Y1);
  \draw[loop] (corr.south) -- ++(0,-0.45) -| node[note, pos=0.25, below] {second correction} (div.south);
  \begin{scope}[on background layer]
    \node[draw=black!25, dashed, rounded corners=4pt, inner sep=7pt,
          fit=(sel)(conv)(proj)(phi)(r1)] (P) {};
    \node[draw=black!25, dashed, rounded corners=4pt, inner sep=7pt,
          fit=(div)(pois)(corr)] (C) {};
  \end{scope}
  \node[phase] at ($(P.north west)+(0,0.12)$) {Predictor: PERK2, all components};
  \node[phase] at ($(C.north west)+(0,0.12)$) {Correction: incremental projection, two passes};
  \node[key, fill=orange!14, below=1.25cm of C.south west, anchor=north west] (k1) {};
  \node[right=2pt of k1, font=\scriptsize] (t1) {interpolation};
  \node[key, fill=green!9, right=0.5cm of t1] (k2) {};
  \node[right=2pt of k2, font=\scriptsize] (t2) {exact (up to quadrature and sum errors)};
  \node[key, fill=blue!9, right=0.5cm of t2] (k3) {};
  \node[right=2pt of k3, font=\scriptsize] {truncation};
\end{tikzpicture}
\caption{One time step of the DLRA solver.  Top: the predictor, whose index
selection, convection samples and interpolatory projection are recomputed
at both stages.  Bottom: the pressure correction, applied twice.  Orange:
the interpolation.  Green: operations exact up to the quadrature
($10^{-5}$) and exponential-sum ($10^{-2}$) errors.  Blue: truncations.
Grey: cost per component and stage ($N$ cells and rank $r$ per direction,
oversampling $\rho$, $q$ quadrature nodes, $L$ exponential-sum terms).
Every field stays in Tucker form.}
\label{fig:step-overview}
\end{figure}
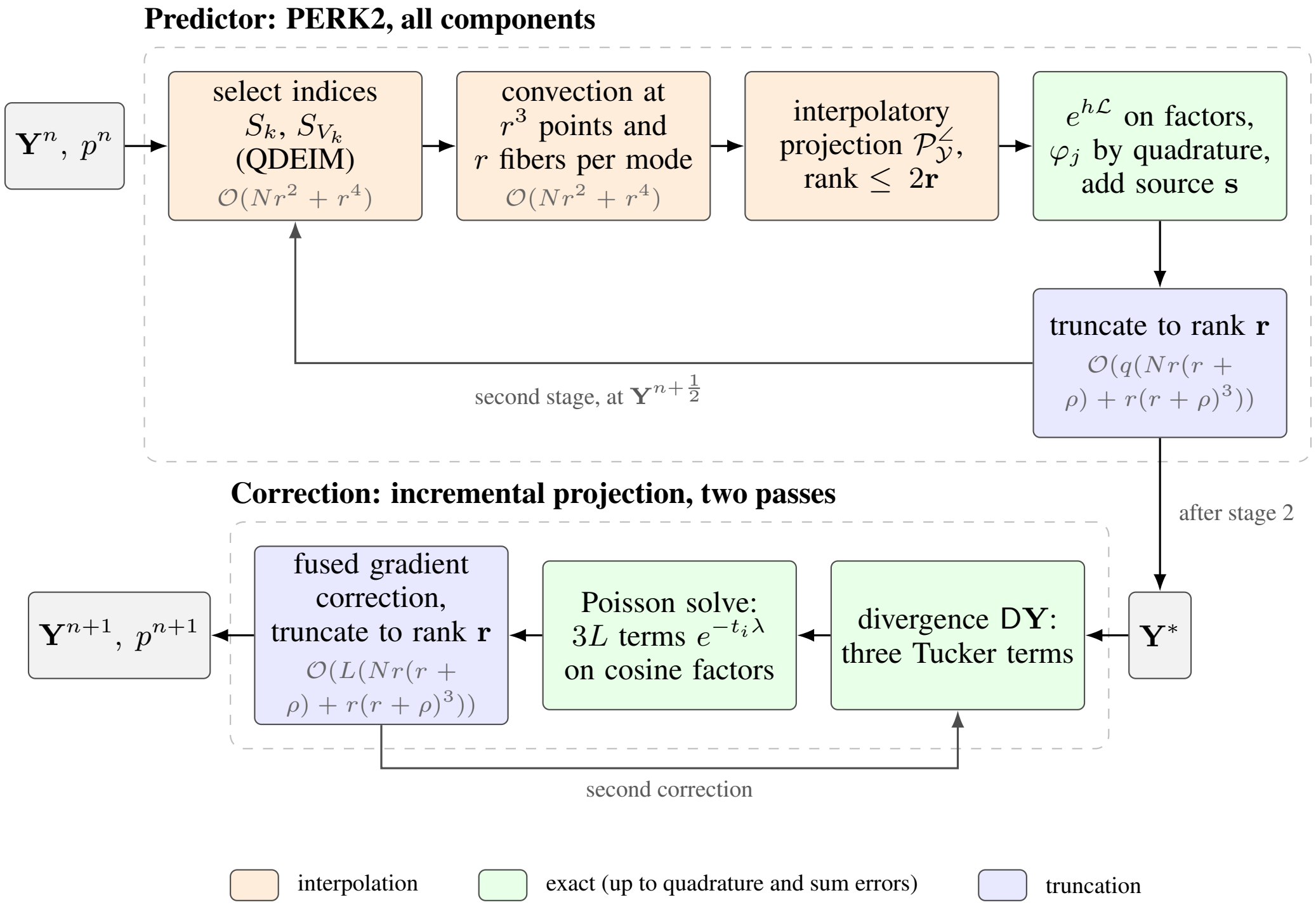

We now describe how Algorithm~\ref{alg:dlra-piso} is carried out on the
Tucker factors.  No array of size~$N^3$ is formed, and at fixed rank a step
costs $\mathcal{O}(N\log N)$ operations and memory.  Four operations need
care: the convection is sampled at points and fibers
(Section~\ref{sec:fibers}), the sums of Tucker tensors that a step produces
are truncated as a whole (Section~\ref{sec:rounding}), the
$\phifun$-functions are applied by quadrature
(Section~\ref{sec:quadrature}), and the pressure correction acts on the
factors (Section~\ref{sec:poisson}).  Figure~\ref{fig:step-overview} shows
the step with the operation and cost of each part.

The exponential $e^{h\Lop}$, the quadrature and the pressure correction all
rest on fast transforms.  On a uniform grid, each $D_k$
of~\eqref{eq:kron-sum} is diagonalized by an orthonormal sine or cosine
transform, with the eigenvalues $-(4/\Delta x_k^2)\sin^2(\pi m/(2N_k))$,
where $\Delta x_k$ is the spacing along~$k$:
\begin{itemize}
  \item the type-I sine transform for the velocity normal to the walls
    ($N_k-1$ faces, $m=1,\dots,N_k-1$);
  \item the type-II sine transform for the tangential velocity ($N_k$
    cells, antisymmetric ghost cells at the walls, $m=1,\dots,N_k$);
  \item the type-II cosine transform for the pressure ($N_k$ cells,
    Neumann conditions, $m=0,\dots,N_k-1$).
\end{itemize}
Every function of a one-dimensional operator that the solver applies to a
factor is therefore two fast transforms and a diagonal scaling, at cost
$\mathcal{O}(N_kr_k\log N_k)$.  This covers $e^{h\nu D_k}$, the
exponentials at the quadrature nodes (Section~\ref{sec:quadrature}) and the
terms of the Poisson solve (Section~\ref{sec:poisson}).  No $N_k\times N_k$
matrix is formed: only the three bands of $D_k$ are stored.

\subsection{Convection at points and fibers}\label{sec:fibers}

The interpolatory projection~\eqref{eq:PI} needs the convection
$\mathcal{G}_c$ of each component only at the $r_1r_2r_3$ points and on
the $r_k$ fibers along each direction~$k$ (Figure~\ref{fig:fibers}).  The
convective stencil at a grid point reaches one neighbour in each direction,
of the component itself and of the two advecting components.  As in the
DEIM Tucker cross algorithm~\cite{GhahremaniBabaee2024}, we therefore
evaluate the velocity from its Tucker factors only where the stencil
reaches:
\begin{itemize}
  \item \emph{Points.}  The selected indices of each direction, each with
    its two neighbours, give a block of at most $(3r)^3$ values per
    component.  Contracting the core with the corresponding rows of the
    factors costs $\mathcal{O}(r^4)$.
  \item \emph{Fibers.}  A fiber along direction~$k$ at the index pair
    $(i_\ell,i_m)$ needs the $3\times3$ neighbouring fibers at
    $i_\ell+\{-1,0,1\}$ and $i_m+\{-1,0,1\}$ of each component.
    Contracting the core with three rows of $U_\ell$ and of $U_m$ costs
    $\mathcal{O}(r^3)$, and multiplying the result by $U_k$ costs
    $\mathcal{O}(N_kr)$.
\end{itemize}
The samples use the stencils of the FOM, wall cells included, so they are
exact entries of $\mathcal{G}_c(\mathbf{Y})$.
Per component and stage, the convection thus costs
$\mathcal{O}(Nr^2+r^4)$, against $\mathcal{O}(N^3)$ on the full grid.

From these samples, \eqref{eq:PI} is assembled as a Tucker tensor of
multilinear rank at most~$2\mathbf{r}$, without forming~$\mathcal{Z}$.
Each of its four terms is a Tucker tensor that shares factors
with~$\mathcal{Y}$:
\begin{itemize}
  \item The first term has the factors~$U_k$ of~$\mathcal{Y}$ and the core
    \[
      \mathcal{Z}|_S\nmode{1}(S_1^\top U_1)^{-1}\nmode{2}(S_2^\top U_2)^{-1}
      \nmode{3}(S_3^\top U_3)^{-1},
      \qquad
      \mathcal{Z}|_S=\mathcal{Z}\nmode{1}S_1^\top\nmode{2}S_2^\top\nmode{3}S_3^\top,
    \]
    where $\mathcal{Z}|_S$ holds the values at the points.
  \item The $k$th term of the sum is $\mathrm{ten}_k(W_kV_k^\top)$ with
    \[
      W_k=(I-\Pk_k)\,\mathcal{Z}_{(k)}S_{V_k}\,(V_k^\top S_{V_k})^{-1}
      \in\R^{n_k\times r_k},
    \]
    where $\mathcal{Z}_{(k)}S_{V_k}$ holds the values on the $r_k$ fibers.
    Since $V_k=(U_m\kron U_\ell)\,Q_k$, this term equals
    $\mathrm{ten}_k(Q_k^\top)\nmode{k}W_k\nmode{\ell}U_\ell\nmode{m}U_m$:
    it keeps the factors $U_\ell$ and~$U_m$ of~$\mathcal{Y}$, and its new
    factor along~$k$ is an orthonormal basis~$\widetilde U_k$ of the range
    of~$W_k$.
\end{itemize}
Along each direction~$k$, the sum therefore has the factor
$[U_k\mid\widetilde U_k]$ of at most $2r_k$ columns, and its core has four
non-zero blocks.  Unlike for~$\PO$, $\widetilde U_k$ is in general not
orthogonal to~$U_k$, so $[U_k\mid\widetilde U_k]$ is re-orthonormalized by
a reduced QR factorization whose triangular factor goes into the core.  The result
is not truncated here, only with the rest of the stage
(Section~\ref{sec:quadrature}).

\subsection{Randomized truncation of sums of Tucker tensors}\label{sec:rounding}

Three operations of a step produce a sum of many Tucker tensors that must
be truncated back to rank~$\mathbf{r}$: the quadrature of the
$\phifun$-functions, the exponential-sum Poisson solve and the velocity
correction (Sections~\ref{sec:quadrature} and~\ref{sec:poisson}).  In all
three, the terms come in groups that share a core and differ only by
diagonal scalings of the factors,
\begin{equation}\label{eq:tucker-sum}
  \mathcal{X} = \sum_{g}\sum_{j\in g} \alpha_j\,
      \core_g \nmode{1} A_{1,j} \nmode{2} A_{2,j} \nmode{3} A_{3,j},
  \qquad A_{k,j}\in\R^{n_k\times r_{g,k}},
\end{equation}
with tens to a few hundred terms.  Concatenating the factors of the terms
gives a Tucker tensor whose rank is the sum of their ranks, too large for
an HOSVD, and truncating after each addition costs a QR factorization and
core SVDs per term and adds one truncation error per term.  We truncate~\eqref{eq:tucker-sum} as a whole instead,
with a randomized range finder, and visit the terms twice:
\begin{enumerate}
  \item \emph{Range finder, per mode.}  Let $\Gamma_1$, $\Gamma_2$,
    $\Gamma_3$ be Gaussian test matrices with $n_1$, $n_2$, $n_3$ rows and
    $\max_k r_k+\rho$ columns, with an oversampling~$\rho$.  The mode-$k$
    unfolding is sketched with the Khatri--Rao product~$\odot$, the
    column-wise Kronecker product, of the first $r_k+\rho$ columns of
    $\Gamma_m$ and~$\Gamma_\ell$:
    \[
      Y_k=\mathcal{X}_{(k)}\bigl(\Gamma_m\odot\Gamma_\ell\bigr)
      =\sum_j\alpha_j\,A_{k,j}\,\core_{g,(k)}
      \bigl((A_{m,j}^\top\Gamma_m)\odot(A_{\ell,j}^\top\Gamma_\ell)\bigr),
      \qquad \{k,\ell,m\}=\{1,2,3\},\ \ell<m,
    \]
    and $\widehat U_k=\mathrm{orth}(Y_k)$ has $r_k+\rho$ columns.  No unfolding of~$\mathcal{X}$ is
    formed.  Each product $A_{\ell,j}^\top\Gamma_\ell$ serves the sketches
    of both other modes, and within a group the shared core is applied to
    all terms in one matrix product.
  \item \emph{Projection} onto the computed bases:
    \[
      \mathcal{B}=\sum_j \alpha_j\,\core_g
      \nmode{1}(\widehat U_1^\top A_{1,j})
      \nmode{2}(\widehat U_2^\top A_{2,j})
      \nmode{3}(\widehat U_3^\top A_{3,j}).
    \]
  \item \emph{Truncation} of
    $\mathcal{B}\nmode{1}\widehat U_1\nmode{2}\widehat U_2\nmode{3}\widehat U_3$
    to rank~$\mathbf{r}$ by the sequentially truncated
    HOSVD~\cite{VannieuwenhovenVandebrilMeerbergen2012} of its small
    core~$\mathcal{B}$.
\end{enumerate}
At rank~$r$ per direction, the sketch and the projection cost
$\mathcal{O}(Nr(r+\rho)+r(r+\rho)^3)$ per term, linear in~$N$.  These
truncations dominate the cost of a step (Section~\ref{sec:scaling}).

A fixed oversampling can fail when the singular values decay slowly, as
for the random start field of the runs from rest.  Every randomized
truncation except that of the pressure increment
(Section~\ref{sec:poisson}) therefore checks its result: the bases should
miss no more of~$\mathcal{X}$ than the truncation to rank~$\mathbf{r}$
discards anyway.  In mode~$k$, the truncation discards
$\mu_k=\bigl(\sum_{i>r_k}\sigma_i(\mathcal{B}_{(k)})^2\bigr)^{1/2}$.
Following the a~posteriori approach of~\cite[Sec.~4.3]{HalkoMartinsson2011},
eight extra Khatri--Rao probe columns~$\omega_i$, built like the test
matrices, estimate the part the bases miss,
$\fnorm{(I-\widehat U_k\widehat U_k^\top)\mathcal{X}_{(k)}}$, by the root
mean square of $\norm{(I-\widehat U_k\widehat U_k^\top)\mathcal{X}_{(k)}\omega_i}_2$.
If this estimate exceeds $\gamma\mu_k$ in some mode, every basis takes a
power step at the same width,
\[
  \widehat U_k\leftarrow\mathrm{orth}\bigl(
    \widetilde{\mathcal{X}}_{k,(k)}\mathcal{B}_{(k)}^\top\bigr),
  \qquad
  \widetilde{\mathcal{X}}_k=\mathcal{X}\nmode{\ell}\widehat U_\ell^\top
    \nmode{m}\widehat U_m^\top,
\]
and $\mathcal{X}$ is projected again; at most two steps are taken.  Since
$\mathcal{B}_{(k)}^\top=\widetilde{\mathcal{X}}_{k,(k)}^\top\widehat U_k$,
this is one power iteration for the unfolding of~$\widetilde{\mathcal{X}}_k$,
the sum projected onto the other two bases; one for $\mathcal{X}_{(k)}$
itself would multiply every pair of terms.  Through the products
$\widehat U_k^\top A_{k,j}$ of the projection, it costs about one more sketch
and projection, and the width, hence the memory, does not grow.

If the bases miss at most $\gamma\mu_k$ in each mode, the truncation is
quasi-optimal.  Let
$P$ be the orthogonal projection onto
$\mathrm{span}(\widehat U_1)\kron\mathrm{span}(\widehat U_2)\kron\mathrm{span}(\widehat U_3)$,
and $\widehat{\mathcal{X}}$ the result.  Since $\widehat{\mathcal{X}}$ lies
in the range of~$P$, the error bound of the sequentially truncated HOSVD
gives
\[
  \fnorm{\mathcal{X}-\widehat{\mathcal{X}}}^2
  =\fnorm{(I-P)\mathcal{X}}^2+\fnorm{P\mathcal{X}-\widehat{\mathcal{X}}}^2
  \le\sum_{k=1}^3\fnorm{(I-\widehat U_k\widehat U_k^\top)\mathcal{X}_{(k)}}^2
   +\sum_{k=1}^3\mu_k^2
  \le(1+\gamma^2)\sum_{k=1}^3\mu_k^2 .
\]
Each $\mu_k$ is at most the tail of $\mathcal{X}_{(k)}$ beyond~$r_k$, and
hence at most the error of the best approximation of rank~$\mathbf{r}$.
The randomized truncation is thus quasi-optimal with the constant
$\sqrt{3(1+\gamma^2)}$ in place of~$\sqrt3$, and Theorem~\ref{thm:perk}
holds with this constant.  The check does not guarantee this premise.
The squared estimate is unbiased, since $\mathbb{E}[\omega\omega^\top]=I$
also for Khatri--Rao products of independent Gaussian vectors, but with
eight probes it can fall below the true value.  The theorem is therefore
stated for the deterministic HOSVD.  We use $\gamma=1$, and
the oversampling $\rho=10$ for the $\phifun$-sums and $\rho=20$ for the
corrections (Appendix~\ref{app:checks}).

\subsection{Action of \texorpdfstring{$\phifun$}{phi}-functions by quadrature}\label{sec:quadrature}

Besides $e^{h\Lop}$, the PERK methods apply $\phifun_1(h\Lop)$ and
$\phifun_2(h\Lop)$ to Tucker tensors.  Unlike the exponential, these
functions do not split into one-dimensional factors.  A stage needs them
only in sums such as
\[
  e^{h\Lop}\mathcal{Y}_n+h\,\phifun_1(h\Lop)\,\mathcal{G}_1
  =\sum_j\alpha_j\,\phifun_{p_j}(h\Lop)\,\mathcal{Z}_j,
  \qquad p_j\in\{0,1,2\},
\]
with $\phifun_0=\exp$.  We write each $\phifun_p$, $p\ge1$, as an integral
of exponentials,
\begin{equation}\label{eq:phi-integral}
  \phifun_p(z) = \int_0^1 e^{\xi z}\,\frac{(1-\xi)^{p-1}}{(p-1)!}\,\dd\xi,
\end{equation}
and apply Gauss--Legendre quadrature in~$\xi$, as Croci and
Mu\~noz-Matute~\cite{CrociMunozMatute2023} do for full arrays.  Each node
contributes an exponential $e^{\xi h\Lop}$, which splits
by~\eqref{eq:exp-factor}: in the eigenbasis of each $D_k$ it scales the
rows of the factor.  Over all tensors~$\mathcal{Z}_j$ and nodes, the stage
is thus a sum~\eqref{eq:tucker-sum}, with one group per tensor.  It is
truncated to rank~$\mathbf{r}$ as a whole, in the eigenbases, and its
factors are transformed back by one inverse transform per direction.

The number of nodes is set by the stiffest mode.  Let $Z$ be the largest
modulus of an eigenvalue of $h\Lop$; on a uniform cubic grid
$Z\le12\nu h/\dx^2$, which we write $|h\Lop|$.  The eigenvalues of $h\Lop$
lie in $[-Z,0]$, and for $p\le2$ the $2q$-th derivative of the integrand
of~\eqref{eq:phi-integral} is at most $Z^{2q}(1+2q/Z)$ there.  The
$q$-node Gauss--Legendre rule thus has an error of at most
\[
  E_q(Z)=\frac{(q!)^4}{(2q+1)\,\bigl((2q)!\bigr)^3}\,
  Z^{2q}\Bigl(1+\frac{2q}{Z}\Bigr)
\]
for every eigenvalue, hence in the operator norm.  We take the smallest
$q\ge3$ with $E_q(Z)\le10^{-5}$; up to $Z\approx23$ this needs at most
twelve nodes.  In the cavity runs, the step rule of
Section~\ref{sec:protocol} gives $|h\Lop|\le2.4$, hence $q\le4$.

For larger~$Z$, as in the stiff steps of Section~\ref{sec:mms}, a single
rule would need many more nodes: near $\xi=0$ the factor $e^{-\xi Z}$ of
the stiffest mode varies on the scale~$1/Z$.  We then split $[0,1]$ into
panels that shrink geometrically towards $\xi=0$,
\[
  [0,2^{-M-1}]\quad\text{and}\quad[2^{-m-1},2^{-m}],\ m=0,\dots,M,
  \qquad M=\lceil\log_2Z\rceil+1,
\]
and use three nodes on each, $3(M+2)$ in all.  The smallest panel is
shorter than $1/(4Z)$, so every scale of $e^{-\xi Z}$ is resolved.

The quadrature error enters only through the $\phifun$-terms, since the
exponential $e^{h\Lop}\mathcal{Y}_n$ is applied exactly.  These terms are a
fraction $h\fnorm{\mathcal{G}}/\fnorm{\mathcal{Y}}$ of the stage, so the
quadrature error stays far below the truncation error
(Appendix~\ref{app:checks}).

Per tensor~$\mathcal{Z}_j$, the transforms cost $\mathcal{O}(Nr\log N)$,
the node scalings $\mathcal{O}(qNr)$ and the truncation
$\mathcal{O}(q(Nr(r+\rho)+r(r+\rho)^3))$.  Extended block Krylov spaces per
direction~\cite[Sec.~4.2]{CarrelVandereycken2024}, \cite{NiesenWright2012}
could also apply the $\phifun$-functions; we prefer the quadrature for its
a priori error bound and its cost fixed by~$q$.

\subsection{Poisson solve and fused velocity correction}\label{sec:poisson}

\begin{figure}[htbp]
\centering
\begin{tikzpicture}[
  font=\footnotesize,
  >={Latex[length=1.8mm]},
  flow/.style={->, semithick},
  opl/.style={font=\scriptsize, align=center, text width=1.85cm, above=3pt,
              inner sep=1pt},
  capt/.style={font=\scriptsize, align=center, text width=2.6cm, below,
               inner sep=1pt},
  cntl/.style={font=\scriptsize, text=black!60, align=center, below,
               inner sep=1pt},
  kept/.style={draw=black!60, fill=gray!10},
  chg/.style={draw=black!80, fill=green!45!black!35},
  pics/tterm/.style n args={4}{code={
    \node[draw=black!60, fill=gray!10, minimum size=6.5mm, inner sep=0pt]
      at (0,0) {\scriptsize #4};
    \draw[#1] (0.45,-0.7) rectangle (0.63,0.7);
    \draw[#2] (0.70,-0.7) rectangle (0.88,0.7);
    \draw[#3] (0.95,-0.7) rectangle (1.13,0.7);
    \node[font=\tiny] at (0.54,-0.84) {1};
    \node[font=\tiny] at (0.79,-0.84) {2};
    \node[font=\tiny] at (1.04,-0.84) {3};
  }}]
  \pic at (0,0)    {tterm={kept}{kept}{kept}{$\core$}};
  \pic at (3.4,0)  {tterm={chg}{kept}{kept}{$\core$}};
  \pic at (6.8,0)  {tterm={chg}{chg}{chg}{$\core$}};
  \pic at (10.2,0) {tterm={chg}{chg}{chg}{$w_i\core$}};
  \pic at (13.6,0) {tterm={kept}{chg}{kept}{$w_i\core$}};
  \draw[flow] (1.28,0)  -- node[opl] {difference $D_1^{f\to c}$ of factor~$1$} (2.98,0);
  \draw[flow] (4.68,0)  -- node[opl] {cosine transform of each factor} (6.38,0);
  \draw[flow] (8.08,0)  -- node[opl] {rows of factor~$k$ times $e^{-t_i\lambda^{(k)}}$, core times~$w_i$} (9.78,0);
  \draw[flow] (11.48,0) -- node[opl] {gradient along direction~$2$: rows of factor~$2$ scaled} (13.18,0);
  \node[capt] at (0.41,-1.0)  {(a) component $\mathcal{Y}_1$, factor~$1$ on the faces};
  \node[capt] at (3.81,-1.0)  {(b) its divergence term, on the cells};
  \node[capt] at (7.21,-1.0)  {(c) the same, in the cosine bases};
  \node[capt] at (10.61,-1.0) {(d) term~$i$ of the solve};
  \node[capt] at (14.01,-1.0) {(e) term~$i$ of the correction of~$\mathcal{Y}_2$};
  \node[cntl] at (3.81,-1.65)  {$3$ terms};
  \node[cntl] at (7.21,-1.65)  {$3$ terms};
  \node[cntl] at (10.61,-1.65) {$3L$ terms};
  \node[cntl] at (14.01,-1.65) {$3L$ per component};
  \node[draw=black!70, rounded corners=2pt, fill=blue!9, align=center,
        text width=14.2cm, inner sep=4pt] (trunc) at (7.21,-2.9)
    {(f) Each velocity component $\mathcal{Y}_d$ with its $3L$ gradient
     terms: a sum of $3L+1$ Tucker tensors, truncated to the rank
     of~$\mathcal{Y}_d$.  The $3L$ terms of $\delta p$: truncated to
     rank~$\mathbf{r}$.  All four truncations share one sketch
     (Section~\ref{sec:rounding}); then one inverse transform per factor.};
  \draw[flow] (14.01,-2.05) -- (trunc.north -| 14.01,0);
\end{tikzpicture}
\caption{One pressure correction on one Tucker term, drawn as its core and
its three factors; green: the factors changed by the preceding operation.
(a,\,b)~The divergence takes the first difference of one factor, from the
faces to the cells.  (c,\,d)~In the cosine bases, a term of the exponential
sum scales the rows of all three factors and the core.  (e)~The gradient
scales the rows of one factor again, now in the sine basis of the faces.
(f)~The sums are truncated with one shared sketch.}
\label{fig:correction}
\end{figure}
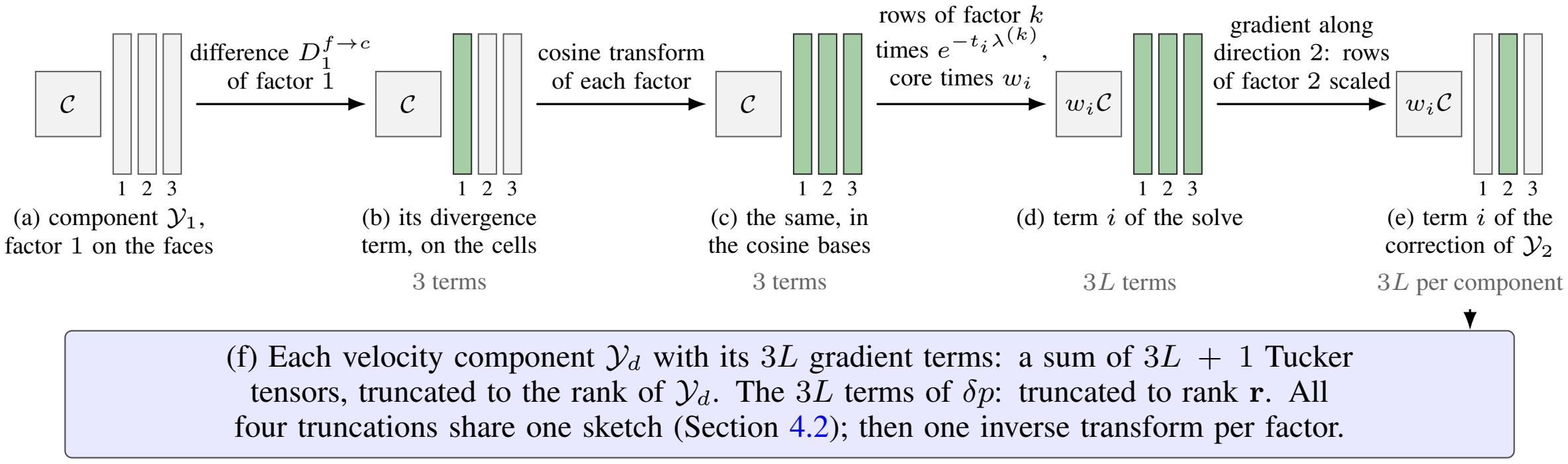

A pressure correction takes the divergence of the predicted velocity,
solves a Poisson equation for the pressure increment and subtracts the
gradient of the increment.  On the full grid, with fast cosine transforms,
this costs $\mathcal{O}(N^3\log N)$.  On the Tucker factors, each operation
either changes the factor of one direction or scales the rows of the
factors in their cosine bases, so no array of size~$N^3$ is formed.
Figure~\ref{fig:correction} follows one Tucker term through a correction.

The divergence needs no truncation (Figure~\ref{fig:correction}a,\,b).  Its
$d$th term, $\mathcal{Y}_d\nmode{d}D_d^{f\to c}$ (Section~\ref{sec:piso}),
differs from $\mathcal{Y}_d$ only in its factor along~$d$: it has the same
rank, on the cell lattice.  Adding the three terms would give up to three
times the rank and require a truncation.  We keep them apart, as three
right-hand sides for the Poisson solve.

The Poisson solve uses an exponential sum, because an exponential acts on
each factor separately and a division does not
(Figure~\ref{fig:correction}c,\,d).  A fast solver divides each cosine mode
by its eigenvalue $\lambda=\lambda^{(1)}+\lambda^{(2)}+\lambda^{(3)}$ of
$\Div\Div^\top$, a sum of one eigenvalue per direction.  Each term of the
exponential sum of
Section~\ref{sec:piso}~\cite{Grasedyck2004,HackbuschKhoromskijTyrtyshnikov2008,GavrilyukHackbuschKhoromskij2005}
splits over the directions:
\[
  \frac1\lambda\approx\theta(\lambda)=\sum_{i=1}^Lw_i\,e^{-t_i\lambda}
  =\sum_{i=1}^Lw_i\,e^{-t_i\lambda^{(1)}}\,e^{-t_i\lambda^{(2)}}\,e^{-t_i\lambda^{(3)}} .
\]
In the cosine bases, term~$i$ multiplies the core of a right-hand side
by~$w_i$ and the rows of its factor along~$k$ by $e^{-t_i\lambda^{(k)}}$, so
the three right-hand sides give $\delta p$ as a sum~\eqref{eq:tucker-sum}
of $3L$ Tucker tensors.

We fit the positive $t_i$ and $w_i$ by Levenberg--Marquardt, starting from
a sinc quadrature, to the relative error $1-\lambda\theta(\lambda)$ in
least squares on a logarithmic grid of $[\lambda_{\min},\lambda_{\max}]$,
the range of the positive eigenvalues.  The constant mode, $\lambda=0$,
needs no special treatment: the divergence has no component on it (proof of
Lemma~\ref{lem:correction}).  We take the smallest~$L$ for which the fit
reaches $\delta\le10^{-2}$: $L=7$ at $N=32$, $9$ at $N=128$, $12$--$13$ at
$N=512$--$1024$ and $15$ at $N=4096$.  It grows like $\log N$, as for the
best exponential sums of $1/x$ on $[1,R]$, whose error decays like
$\exp(-\pi^2L/\log 8R)$~\cite{BraessHackbusch2005}; here
$R=\lambda_{\max}/\lambda_{\min}$ grows like~$N^2$.  A smaller~$\delta$
would not help: by Lemma~\ref{lem:correction}, a correction leaves the
divergence $\delta\norm{\Div\mathbf{Y}}_2$ from the solve and
$\norm{\Div}_2e_j$ from the truncation, and in our runs the second
dominates (Appendix~\ref{app:checks}).

The gradient is fused with the correction: it is taken of every term
of~$\delta p$, before any truncation (Figure~\ref{fig:correction}e).  A
truncation of $\delta p$ would keep the pressure modes with the most
energy, whereas the correction needs those with the largest gradients
(Appendix~\ref{app:checks}).  The gradient of a term costs one row
scaling: along~$d$, the MAC gradient maps the cosine mode~$m$ of the cells
onto the sine (DST-I) mode~$m$ of the faces, times
$-(2/\Delta x_d)\sin(\pi m/(2N_d))$, $m=1,\dots,N_d-1$.  The corrected
component $\mathcal{Y}_d-h\,\delta p\nmode{d}D_d^{c\to f}$ is thus a
sum~\eqref{eq:tucker-sum} of $3L+1$ Tucker tensors, which we truncate to
the rank of~$\mathcal{Y}_d$ before transforming its factors back.

The four truncations of a correction, of the three velocity components and
of~$\delta p$ for the pressure update~\eqref{eq:correction}, share one
sketch (Figure~\ref{fig:correction}f).  All four contain the same $3L$
terms and differ only in where the gradient acts.  We therefore draw the
test matrices of Section~\ref{sec:rounding} once, on the cell and face
lattices, and form their products with the factors, the part of the cost
that grows with~$N$, once per direction instead of once per sum.  Each
truncation remains a Gaussian range finder, so sharing correlates the four
errors but does not change their accuracy (Appendix~\ref{app:checks}).  A
velocity sum that fails its check takes the power steps of
Section~\ref{sec:rounding} on its own.

The truncations of the pressure need not be as accurate as those of the
velocity.  We truncate $\delta p$ to rank~$\mathbf{r}$ without the check of
Section~\ref{sec:rounding}, and $p+\delta p$, of rank at
most~$2\mathbf{r}$, back to~$\mathbf{r}$ by the deterministic HOSVD.  Their
errors reach the velocity only weakly, because the pressure enters the next
predictor only through its gradient, in the source
of~\eqref{eq:hybrid-rhs}.  To leading order in~$h$, an error in~$p$
therefore changes the predicted velocity by a $\phifun$-function of~$h\Lop$
applied to a gradient.  If the $\phifun$-functions commuted with the
gradient, this change would itself be a gradient, which the next correction
removes up to the factor~$\delta$; only their commutator, which arises at
the walls, remains.

At fixed rank, a step costs $\mathcal{O}(N\log N)$ operations and memory
(Table~\ref{tab:cost}).  Only the transforms and the products with the
factors grow with~$N$, and the logarithm comes from the transforms and
from~$L$; the memory is dominated by the scaled copies of the factors in
the sums of a correction, $\mathcal{O}(LNr)$.  The set-up forms no array of
size~$N^3$ either: the eigenvalues of the~$D_k$ are known in closed form,
and a run from rest starts from a random perturbation in Tucker form.

\begin{table}[htbp]
\centering
\caption{Cost of the operations of one step at fixed rank: per component
and stage in the predictor, per correction in the pressure correction
($N$ cells and rank $r$ per direction, oversampling~$\rho$, $q$
quadrature nodes, $L=\mathcal{O}(\log N)$ exponential-sum terms).}
\label{tab:cost}
\small
\begin{tabular}{@{}>{\raggedright\arraybackslash}p{0.24\textwidth} l l l@{}}
\toprule
operation & Section & operations & memory \\
\midrule
index selection (QDEIM) & \ref{sec:interp}
  & $\mathcal{O}(Nr^2+r^4)$ & $\mathcal{O}(Nr+r^3)$ \\
convection at points and fibers, assembly of~$\PI$ & \ref{sec:fibers}
  & $\mathcal{O}(Nr^2+r^4)$ & $\mathcal{O}(Nr+r^3)$ \\
$\phifun$-sum by quadrature and its truncation
  & \ref{sec:rounding}, \ref{sec:quadrature}
  & $\mathcal{O}(Nr\log N+q(Nr(r+\rho)+r(r+\rho)^3))$
  & $\mathcal{O}(qNr+N(r+\rho)+(r+\rho)^3)$ \\
divergence, Poisson solve, fused correction and their truncations
  & \ref{sec:poisson}
  & $\mathcal{O}(Nr\log N+L(Nr(r+\rho)+r(r+\rho)^3))$
  & $\mathcal{O}(LNr+N(r+\rho)+(r+\rho)^3)$ \\
\bottomrule
\end{tabular}
\end{table}

\clearpage
\section{Numerical experiments}\label{sec:experiments}

The experiments test the scaling of Section~\ref{sec:realization}: at
fixed rank, a step of the DLRA costs $\mathcal{O}(N\log N)$ operations and
memory, against $\mathcal{O}(N^3\log N)$ operations and
$\mathcal{O}(N^3)$ memory for the FOM.  After the setup (Section~\ref{sec:protocol}) and the
verification of the solver (Section~\ref{sec:mms}), we measure the cost of
a step (Section~\ref{sec:scaling}), compare accuracy and cost with the FOM
for the cavity at $\mathrm{Re}=1000$ up to $256^3$
(Section~\ref{sec:higher-re}) and beyond it on $512^3$ and $1024^3$
(Section~\ref{sec:beyond}), compare the interpolatory with the orthogonal
DLRA (Section~\ref{sec:cavity}), and determine the ranks the flow needs
(Section~\ref{sec:ranks}).

\FloatBarrier
\subsection{Setup}\label{sec:protocol}

\begin{figure}[!htbp]
\centering
\includegraphics[width=0.8\textwidth]{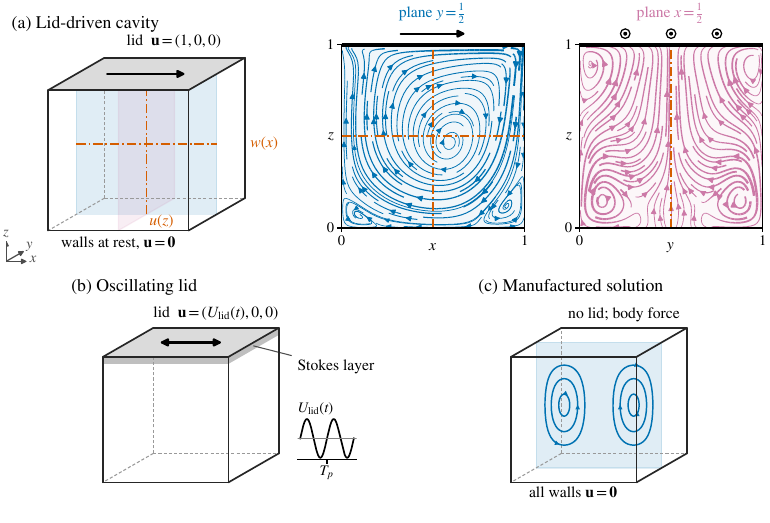}
\caption{The test problems.  (a)~Lid-driven cavity, the main problem
(Sections~\ref{sec:scaling} to~\ref{sec:ranks}): the lid $z=1$ moves in
$+x$, all other walls are at rest.  Streamlines of the steady FOM flow at
$\mathrm{Re}=1000$ ($N=128$) in the mid-planes $y=\tfrac12$ (the primary
vortex and the corner eddies) and $x=\tfrac12$ (the secondary flow in the
spanwise direction, the lid moving out of the page).  Dash-dotted: the
centrelines of the profiles of Figure~\ref{fig:centerline-ak}.
(b)~Oscillating lid, $U_{\rm lid}(t)=\sin(2\pi t/T_p)$, with its Stokes
layer, used for the temporal order (Section~\ref{sec:mms}).  (c)~Manufactured solution in the no-slip cube,
driven by a body force and used for the verification
(Section~\ref{sec:mms}): streamlines of the exact velocity in the plane
$y=\tfrac12$ at $t=0$.}
\label{fig:problems}
\end{figure}

Figure~\ref{fig:problems} shows the three problems:
\begin{itemize}
  \item \emph{Lid-driven cavity}~\cite{ShankarDeshpande2000,AlbensoederKuhlmann2005},
    the main problem: the unit cube $[0,1]^3$, whose top wall ($z=1$), the
    lid, moves in the $+x$ direction at the constant speed $U_{\rm lid}$,
    while the other walls are at rest.  The lid velocity is unsmoothed, so
    the rank requirements include the effect of the lid-edge
    singularities.
  \item \emph{Oscillating lid}: the same cavity, driven periodically with
    $U_{\rm lid}(t)=\sin(2\pi t/T_p)$, for the temporal order of the
    complete solver.
  \item \emph{Manufactured solution}~\cite{Roache2002}: a smooth velocity
    and pressure field, chosen in the same cube with no-slip walls,
    together with the body force that makes it an exact solution of the
    Navier--Stokes equations.  Its errors are known exactly, and it is used
    only for the verification.
\end{itemize}
Lengths are in units of the cavity side and velocities in units of
$U_{\rm lid}$, so that $\mathrm{Re}=1/\nu$.  The main recirculation of the
cavity is a vortex tube along the spanwise direction~$y$, nearly
two-dimensional away from the end walls $y=0$ and~$1$; the weak spanwise
velocity~$v$, largest near these walls and the lower corners, carries the
three-dimensional part of the flow and sets the rank at $\mathrm{Re}=1000$.

The fluid at rest has rank zero, so a run from rest starts from a random
Tucker field of amplitude $5\times10^{-9}U_{\rm lid}$ (orthonormal random
factors, uniform core).  It reaches the steady flow at $\mathrm{Re}=1000$
by $t=50$, which at $N=256$ would take the FOM more than a day of one core
and the DLRA at rank~$24$ about $1.3$\,h.  Most runs therefore start from a
\emph{prepared state}, as in grid sequencing: the steady FOM field on
$N=64$ and $96$, and on each finer grid that of the next coarser grid,
transferred by spectral interpolation and a divergence-free projection,
from which the FOM settles again within $20$ time units.  The DLRA
truncates the same state to its rank, so both integrate the same flow;
from rest it reaches the same accuracy on every grid up to $N=256$
(Section~\ref{sec:higher-re}).

Unless stated otherwise the step is
$\dt=\min(0.2\,\dx^2/\nu,\,0.3\,\dx/U_{\rm lid})$, a parabolic and a
convective bound with CFL number $0.3$.  The exponential integrator does
not need the parabolic bound for stability (Section~\ref{sec:mms}), but it
keeps $|h\Lop|\le2.4$ and the quadrature of Section~\ref{sec:quadrature} at
four nodes or fewer.  The convective bound sets the step at
$\mathrm{Re}=1000$ up to $N=256$, the parabolic bound at $\mathrm{Re}=100$
from $N=128$ on (Section~\ref{sec:scaling}); on $512^3$ and $1024^3$ the
step shrinks with $\dx^2$, for the accuracy of the interpolation
(Section~\ref{sec:beyond}).

We compare three solvers:
\begin{itemize}
  \item \emph{Interpolatory DLRA}, the complete scheme of
    Section~\ref{sec:step}: PERK2, the convection sampled at points and
    fibers and projected by~\eqref{eq:PI}, and two pressure corrections per
    step.  Unless we say otherwise, ``DLRA'' means this scheme.
  \item \emph{Orthogonal DLRA}, the same scheme with the convection
    evaluated on the whole grid and projected by~\eqref{eq:PO}.  It costs
    $\mathcal{O}(N^3)$ per step and serves only as a reference for the
    accuracy.
  \item \emph{FOM}, the same grid, stencils, time integrator, stages and
    pressure splitting at full rank, with the diffusion and Poisson
    operators applied by fast transforms~\cite{FrigoJohnson2005}
    (Section~\ref{sec:realization}), at $\mathcal{O}(N^3\log N)$ per step.
\end{itemize}
The difference between the DLRA and the FOM is therefore the error of the
low-rank algorithm alone.  The discretization itself is tested by the
manufactured solution and the spectral data of Albensoeder and
Kuhlmann~\cite{AlbensoederKuhlmann2005}.

The three solvers share the stencils on the staggered grid of
Section~\ref{sec:tucker-cfd}: the second-order seven-point stencil for the
diffusion, and for the convection the advective form
$(\mathbf{u}\cdot\nabla)u_C=\sum_D\bar u_D\,\partial_D u_C$ with central
differences, without upwinding and first-order one-sided across the walls
in the first and last cell.  This does not lower the order, since the
velocity that multiplies a one-sided derivative is the wall-normal
component, which vanishes at the wall with its normal derivative
(Section~\ref{sec:mms}), and it keeps the wall velocity out of the
convection: the lid enters only through the diffusion, as the source
$\mathbf{b}_u$ of~\eqref{eq:semidiscrete-fom}.  The advective form is not
discretely conservative~\cite{MorinishiEtAl1998}, but the FOM shares it,
and it has no term in $\nabla\cdot\mathbf{u}$, so the divergence left by
the truncations is not a source of momentum.  At $\mathrm{Re}=1000$ the
cell Reynolds number $U_{\rm lid}\dx/\nu$ lies well above~$2$;
Appendix~\ref{app:checks} shows that the scheme remains stable.

Unless stated otherwise, the \emph{error} is the relative $L^2$ difference
of the face values against the FOM on the same grid at the same time, per
velocity component or for the whole velocity.  The \emph{centreline error}
is the relative $L^2$ difference at the sample stations of the reference
data, and the \emph{divergence} is the volume-weighted $L^2$ norm or the
maximum over the cells, in units of $U_{\rm lid}$ over the cavity side.

Every run, of the DLRA and of the FOM alike, uses one core of an AMD
Ryzen~9 9950X under Linux (WSL2, kernel~6.18), with GCC~13.3,
OpenBLAS~0.3.30 with one thread and FFTW~3.3.10.  A timed run starts only
when no other solver runs and the load average is below one;
Section~\ref{sec:scaling} defines the measures of cost.

\FloatBarrier
\subsection{Verification}\label{sec:mms}

The manufactured solution tests diffusion, convection, pressure and wall
closure together:
\begin{equation}\label{eq:mms}
\begin{aligned}
  \mathbf u &= g(t)\,\nabla\times\boldsymbol\chi,
  \qquad
  \boldsymbol\chi = \bigl(A_1\,a(x)b(y)a(z),\;A_2\,b(x)a(y)a(z),\;
                          A_3\,a(x)a(y)b(z)\bigr),\\
  p &= \tfrac14\,g(t)\cos(\pi x)\cos(\pi y)\cos(\pi z),
\end{aligned}
\end{equation}
with $a(s)=\sin^2(\pi s)$, $b(s)=\sin^2(\pi s)\sin(2\pi s)$, $g(t)=\cos t$
and $(A_1,A_2,A_3)=(0.1,-0.075,0.0625)$.  The velocity is solenoidal
and vanishes on the walls with nonzero shear.  Each component has
multilinear rank $(2,2,2)$, but the body force has the ranks $(9,8,7)$,
$(8,9,7)$ and $(8,8,5)$, so a rank that represents the solution need not
represent its evolution.  We take $\mathrm{Re}=100$ and $T=0.5$; the
forcing enters at the stage times as an exact Tucker source.

\begin{figure}[!htbp]
\centering
\includegraphics[width=0.8\textwidth]{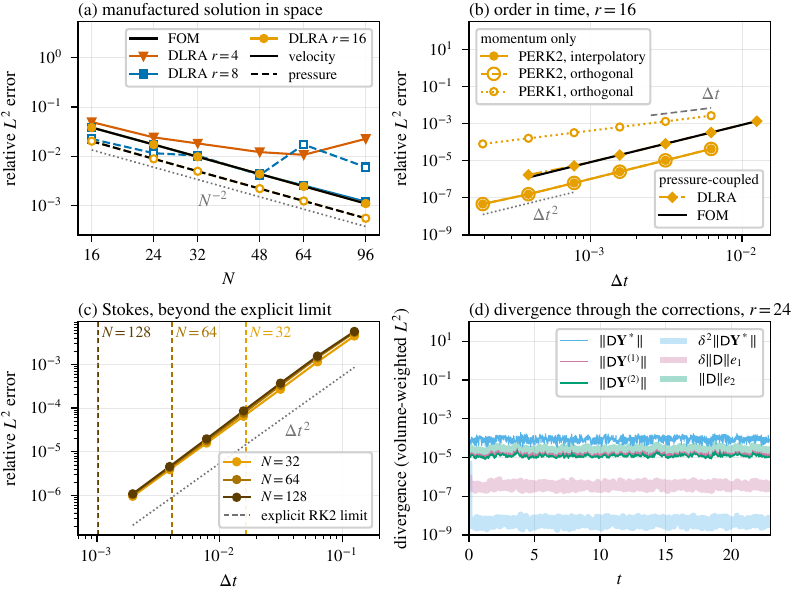}
\caption{Verification of the solver (Section~\ref{sec:mms}).
(a)~Manufactured solution at $\mathrm{Re}=100$: relative $L^2$ errors of the
velocity (solid) and of the pressure (dashed, open markers) against the
exact solution.  Dotted: second order.  (b)~Temporal convergence at $r=16$:
PERK1 and PERK2 for the momentum equations alone, without pressure
coupling, on the cavity ($\mathrm{Re}=100$, $N=32$, errors in $u$), and the
complete solver with pressure coupling on the oscillating lid ($N=24$,
whole velocity), each against the same solver at a fine step.  Grey guides: orders one and two.  (c)~Manufactured
solution without convection, the Stokes problem, at $r=16$ on three grids,
errors against the same solver at a $64$ times smaller step.  Dashed
vertical lines: the stability limit of explicit second-order Runge--Kutta
methods.  (d)~Cavity at $\mathrm{Re}=1000$, $N=64$, $r=24$: divergence after
the predictor, $\mathbf{Y}^*$, and after the two corrections,
$\mathbf{Y}^{(1)}$ and $\mathbf{Y}^{(2)}$ (lines), and the three terms of the
bound~\eqref{eq:div-bound} (bands).}
\label{fig:verification}
\end{figure}

\emph{Order in space} (Figure~\ref{fig:verification}a).  At
$\dt=T/1024$ the velocity error of the FOM falls at second order, from
$3.8\%$ at $N=16$ to $0.11\%$ at $N=96$, unchanged when the steps are
doubled, and its pressure error, against $p(t_n-\dt/2)$, falls alongside.
Rank~$16$ stays within $0.33\%$ of the FOM on every grid and rank~$8$
through $N=48$, but up to $9.5\%$ above it on the two finest grids;
rank~$4$ stalls at $1.1$--$2.3\%$, as the ranks $5$ to $9$ of the forcing
suggest.

\emph{Order in time} (Figure~\ref{fig:verification}b).  On the momentum
equations of the cavity alone ($\mathrm{Re}=100$, $N=32$, rank~$16$,
$T=0.05$, against PERK2 with the orthogonal projection at rank~$31$ and
$\dt=T/2048$), PERK2 converges at order $2.03$ with either projection and
PERK1 at order $1.01$; the interpolatory and orthogonal errors agree to
$0.21\%$, so interpolation does not reduce the order, as
Theorem~\ref{thm:perk} states.  With pressure coupling, on the oscillating
lid ($N=24$, $U_{\rm lid}=\sin(2\pi t)$, $T=1$), the FOM converges at order
$2.01$--$2.02$ and the rank-$16$ DLRA follows it down to its difference
from the FOM, about $3\times10^{-6}$.  On the manufactured solution the
rank-$16$ DLRA converges at second order for the Stokes problem, where it
equals the FOM to four digits, but with convection it differs from its own
fine-step solution by $10$ to $100$ times the temporal error of the FOM,
a difference that falls at local orders of only $0.61$--$1.24$, whereas
the orthogonal DLRA converges at second order ($1.90$--$1.99$) with errors
$4$ to $34$ times smaller.  The interpolation thus makes the low-rank error
depend on the step.  Theorem~\ref{thm:perk} contains it only in the
defect~$\eta$, a maximum over the stage values; on fine grids it sets the
step (Section~\ref{sec:beyond}).

\emph{Large steps} (Figure~\ref{fig:verification}c).  The Stokes problem
isolates the time integration, since rank~$16$ represents its solution and
forcing exactly.  Against the same solver at a $64$ times smaller step, on
three grids, the largest step is $7.7$ times the limit $\dx^2/(6\nu)$ of
explicit second-order Runge--Kutta methods at $N=32$ and $123$ times at
$N=128$.  The error of the rank-$16$ DLRA coincides with that of the FOM,
decreases at second order on both sides of the limit and hardly depends
on the grid, although $\norm{\Lop}_2$ grows $16$-fold from $N=32$ to
$128$, as Theorem~\ref{thm:perk}, whose bound depends on the logarithmic
norm of~$\Lop$, predicts.

\emph{Divergence} (Figure~\ref{fig:verification}d).  Along the cavity run
at $\mathrm{Re}=1000$, $N=64$, $r=24$ ($\dt=4.7\times10^{-3}$,
$\delta=7.5\times10^{-3}$, $\norm{\Div}_2\le2\sqrt3\,N$), the divergence
after each correction equals that of its own truncation error, as
Lemma~\ref{lem:correction} predicts.  The predictor leaves a
volume-weighted divergence of $9.1\times10^{-5}$ (median over the steps),
the two corrections $1.4\times10^{-5}$ and $1.2\times10^{-5}$; the
truncation term $\norm{\Div}_2e_2$ makes up $92$--$99\%$ of the
bound~\eqref{eq:div-bound}, and the divergence stays below half of it.  The
second pass lowers the divergence by only $15$--$17\%$ in the developed
flow, but at the first step from $2.4\times10^{-4}$ to $3.7\times10^{-5}$.

\FloatBarrier
\subsection{Cost of a step: grid size and rank}\label{sec:scaling}

All costs are measured on the one core of Section~\ref{sec:protocol}.  The
\emph{time of a step} of the DLRA is the mean over steps $100$ to $199$ of
a $200$-step run from rest, as the median of three repeated runs (a single
run at $N\ge2048$ and at rank~$48$); the first steps cost more and are
left out (below).  For the orthogonal DLRA, whose steps take up to $18$\,s, it is
the median over steps $3$ to $10$ of a $10$-step run, and for the FOM it
comes from the runs at $\mathrm{Re}=1000$ of Section~\ref{sec:higher-re}
(median of five), since its cost of a step does not depend on the flow.
Repeated runs differ by at most $6\%$, except for one slower run at
rank~$32$ ($33\%$).  The \emph{memory} of the DLRA is the largest resident
memory over the same steps of a separate, untimed run in which freed
memory returns to the system at once; for the orthogonal DLRA and the FOM
it is the peak of the timed runs, which for the FOM includes its start
field (about $9\%$ at $N=256$).  The \emph{cost per unit simulated time},
used from Section~\ref{sec:higher-re} on, is the time of $24$ steps from
the prepared states, converted to one unit of time, as the median of five
repeated runs (beyond $N=256$: $25$ steps after $5$ untimed ones, median
of three).  Cost ratios compare the DLRA and the FOM with the same
discretization and the same time step, except beyond $N=256$, where the
DLRA takes a smaller step than the FOM estimate assumes.  The FOM shares
the integrator of the DLRA so that their difference is the low-rank error;
it is a matched reference, not a solver tuned for speed.

\begin{figure}[!b]
\centering
\includegraphics[width=0.8\textwidth]{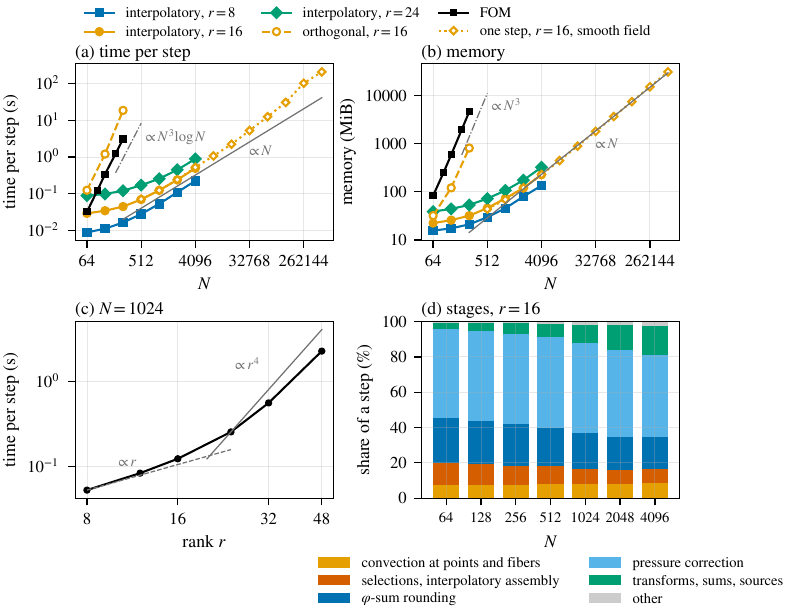}
\caption{Cost of a step on one core, as defined at the
start of Section~\ref{sec:scaling}: the DLRA for the cavity at
$\mathrm{Re}=100$ from rest and the FOM at $\mathrm{Re}=1000$.
(a)~Time per step against $N$ for the interpolatory DLRA at ranks $8$, $16$
and $24$, the orthogonal DLRA at rank $16$ and the FOM, with guides
proportional to $N$ (solid) and $N^3\log N$ (dash-dotted).
(b)~Memory, with guides proportional to $N$ and $N^3$.  Open diamonds in
(a,~b): single steps at rank $16$ from a smooth synthetic field.
(c)~Time per step against the rank at $N=1024$, with guides proportional to
$r$ (dashed) and $r^4$.  (d)~Share of the stages of a step at rank $16$;
the share of the pressure correction is that of its truncations.}
\label{fig:cavity-scaling}
\end{figure}

\emph{Grid size.}  At fixed rank the time and the memory of a step grow
about linearly with the number of cells per direction
(Figure~\ref{fig:cavity-scaling}a,~b, for the cavity at $\mathrm{Re}=100$
from rest).  Between $N=2048$ and $4096$ the time per step doubles at every
rank (factors $1.98$--$2.06$), and at $N=4096$ a step at rank~$24$ takes
$0.88$\,s and uses $324$\,MiB, against $2$\,TiB for the four fields of the
FOM alone.  This is the scaling of the operation counts of
Section~\ref{sec:realization}: the grid enters only through the convection
on fibers, the transforms and the sketches, not through the core
projections of the truncations.  The factor $\log N$ of the transforms does
not show, since they take only $3$--$16\%$ of a step (below).  The FOM
takes $3.1$\,s per step and $4.5$\,GiB at $N=256$, its time growing
as $N^{3.2}$ between $N=128$ and $256$, close to its operation count
$N^3\log N$.  The orthogonal DLRA at rank~$16$,
whose convection is formed on the whole grid, is $6$ times slower
there.  The interpolatory DLRA at rank~$16$ is as fast as the FOM
at $N=64$ and $69$ times faster at $N=256$, with $32$\,MiB of memory.

A complexity check extends the series far beyond the flow runs (open
diamonds in Figure~\ref{fig:cavity-scaling}a,~b): single steps at
rank~$16$ from a smooth synthetic field, timed after an untimed first
step, without a failed check, with the memory at its peak in use.  At
$N=524288$, a grid of $1.4\times10^{17}$ cells whose four FOM fields
would take $4$\,EiB, a step takes $208$\,s and $30$\,GiB.  From $N=4096$
on the memory doubles with~$N$.  The time grows by $1.7$--$2.2$ per
doubling up to $N=16384$ and by $2.0$--$3.3$ beyond, where the operating
system spends up to half of the run providing fresh memory pages.

The first steps of a run from rest cost more, because the residual check
(Section~\ref{sec:rounding}) fails more often and unevenly in~$N$: at
rank~$24$, $8$--$32\%$ of the $\phifun$-sum truncations of the first $60$
steps take power steps on $N\ge512$, and $2$--$4\%$ of the first $200$ on
$N\le256$.  In the measured steps the check fails in no truncation at ranks
$8$ and $16$ and in at most $15\%$ of the $\phifun$-sum truncations at
rank~$24$.

\emph{Rank.}  A step costs $\mathcal{O}(Nr^2+r^4)$, and at high rank the
$r^4$ term dominates even at $N=1024$, where a step takes
$53$\,ms at rank~$8$ and $2.3$\,s at rank~$48$
(Figure~\ref{fig:cavity-scaling}c).  Each truncation costs
$\mathcal{O}(Nr(r+\rho)+r(r+\rho)^3)$ with a fixed oversampling~$\rho$: up
to rank~$16$ the oversampling dominates $r+\rho$ and the cost grows almost
linearly in~$r$, and from rank~$24$ on the core projections make it
approach~$r^4$.  At ranks $32$ and $48$ the residual check also fails in
half and in all of the $\phifun$-sum truncations, whose
power steps add to this growth.  This is not an effect of the start from
rest: in the developed flow at $\mathrm{Re}=1000$ and $N=256$ it fails in
none of them at rank~$24$ and in $3\%$ and $77\%$ at ranks $32$ and
$48$.

\emph{Share of the operations.}  The truncations dominate a step at
rank~$16$ (Figure~\ref{fig:cavity-scaling}d): those of the two corrections
take $47$--$51\%$ of its time on every grid and those of the
$\phifun$-sums $18$--$25\%$.  The convection at the selected points and
fibers takes $7$--$9\%$, and the selection with the interpolatory assembly
$7$--$13\%$.  The transforms, sums and sources grow from $3\%$ at $N=64$ to
$16\%$ at $N=4096$, since their cost grows with~$N$ while that of the core
projections does not.

\subsection{Accuracy and cost at \texorpdfstring{$\mathrm{Re}=1000$ up to $256^3$}{Re = 1000 up to 256\textasciicircum 3}}\label{sec:higher-re}

\begin{figure}[!htb]
\centering
\includegraphics[width=\textwidth]{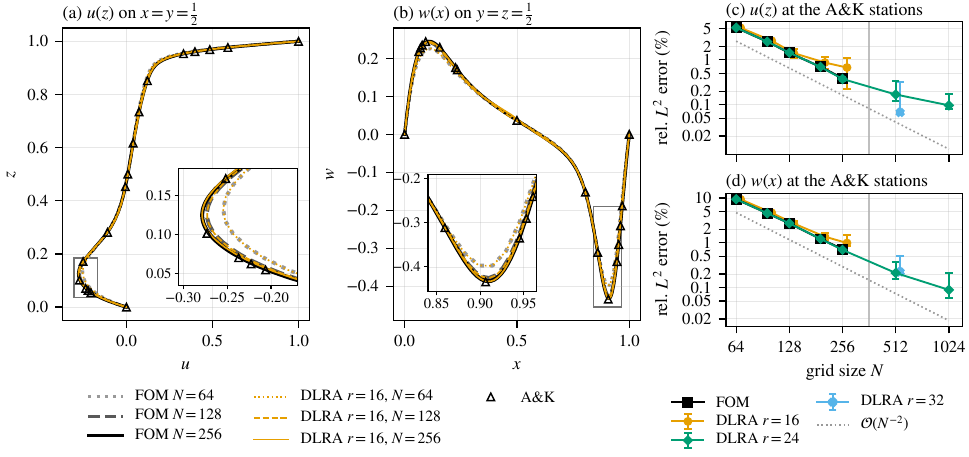}\par\medskip
\includegraphics[width=\textwidth]{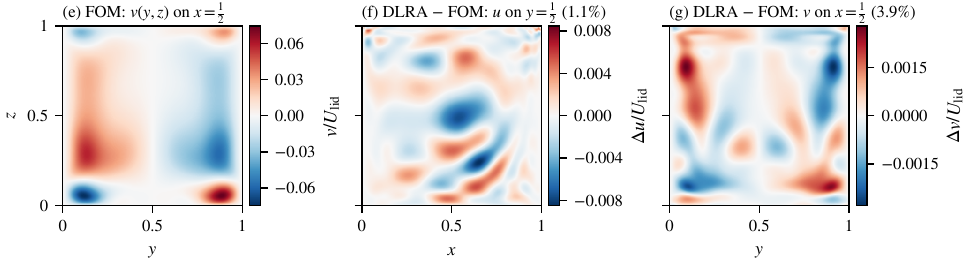}
\caption{Accuracy at $\mathrm{Re}=1000$.  (a--d)~Centreline profiles
compared with the steady 3D spectral solution of Albensoeder and
Kuhlmann~\cite{AlbensoederKuhlmann2005} (A\&K, open triangles, Tables~5--6
of that reference).  (a)~$u(z)$ along
$x=y=\tfrac12$ and (b)~$w(x)$ along $y=z=\tfrac12$: FOM at $N=64$ (dotted),
$128$ (dashed) and $256$ (solid), from grey to black, and the DLRA at rank
$16$ (orange, in the line style of its grid), its time mean over the
sampled states.  Insets magnify the
near-wall extrema.  (c)~$u(z)$ and (d)~$w(x)$: relative $L^2$ errors at the
A\&K stations against $N$ for the FOM and the DLRA at ranks $16$ and $24$,
markers at the time mean and bars over the sampled states
(Table~\ref{tab:re1000}), the rank-$16$ markers shifted to the right.  Dotted: second
order.  Right of the vertical line, beyond the FOM
(Section~\ref{sec:beyond}): rank $24$ at $N=512$ and $1024$ and rank $32$
at $N=512$ (blue, shifted), at the step with $|h\Lop|=0.92$.  (e--g)~Where
rank $16$ errs at $N=192$: (e)~the FOM field $v(y,z)$ on $x=\tfrac12$, and
the signed difference DLRA $-$ FOM (f)~of $u(x,z)$ on $y=\tfrac12$ and
(g)~of $v(y,z)$ on $x=\tfrac12$, normalized by $U_{\rm lid}$, for the DLRA state at $t=20$ and
the same-grid FOM at the same time, both from the same transferred coarse
FOM field.  Each difference has its own scale, and its title gives the
relative $L^2$ difference of that component over the whole volume.}
\label{fig:centerline-ak}
\end{figure}

\begin{figure}[!htb]
\centering
\includegraphics[width=\textwidth]{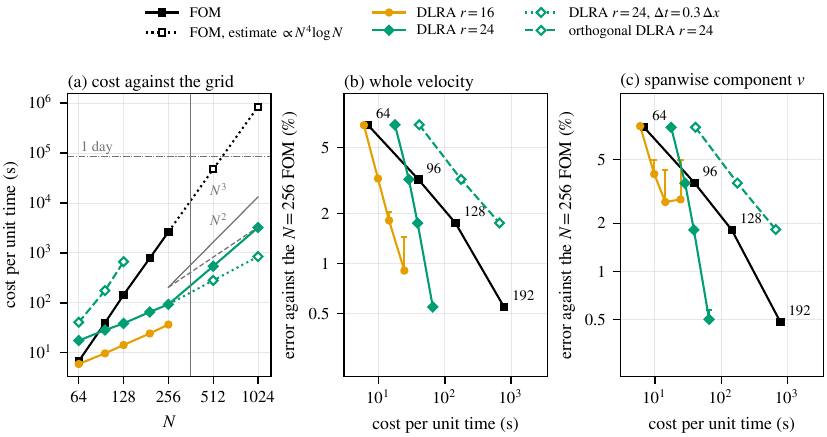}
\caption{Cost and whole-field work--precision at $\mathrm{Re}=1000$, with
costs per unit simulated time on one core from the prepared states
(Table~\ref{tab:re1000}).  (a)~Cost against $N$: the FOM and, right of the
vertical line, its estimate proportional to $N^4\log N$ (dotted, open
squares), the DLRA at ranks $16$ and $24$, rank $24$ beyond the FOM with the
step of Section~\ref{sec:beyond} (solid) and with the convective step
(dotted, open diamonds), and the orthogonal DLRA at rank $24$ (dashed, open
diamonds).  Grey guides proportional to $N^2$ and $N^3$, dash-dotted: one
day.  (b,~c)~Error of the whole velocity and of its spanwise component $v$
against the time mean of the FOM at $N=256$, against the cost, for $N=64$,
$96$, $128$ and $192$ from left to right ($N=256$: Table~\ref{tab:re1000}).
Markers at the error of the DLRA's time mean, bars over its sampled states.}
\label{fig:work-precision-field}
\end{figure}

At $\mathrm{Re}=1000$, rank~$24$ reproduces the FOM on every grid up to
$256^3$, where it costs $28$ times less, and rank~$16$ is cheaper still but
does not resolve the secondary flow (Table~\ref{tab:re1000},
Figures~\ref{fig:centerline-ak} and~\ref{fig:work-precision-field}).

The runs start from the prepared states of Section~\ref{sec:protocol}.
The costs are rates per unit simulated time, taken over the same steps
from the same state for both solvers, so they exclude the preparation,
which is the same for both.  The accuracy is that of the state to which a
run settles, the steady flow at this Reynolds number, below the first
instability of the cube near
$\mathrm{Re}\approx1.9\times10^3$~\cite{FeldmanGelfgat2010,KuhlmannAlbensoeder2014}.
Each run is sampled every $0.25$ time unit over seven units ($29$ states)
and compared with the FOM run through the same window from the same
prepared state, which itself changes by at most $0.03\%$ over the window.
A run is reported by the error of its time mean and the rms fluctuation
about that mean, since the DLRA keeps fluctuating (Section~\ref{sec:cavity}).
The accuracy does not depend on the start: runs from rest, sampled over
$t=50$--$57$, are as close to the FOM on every grid, with time means within
$0.022$--$0.062\%$ of it at rank~$24$ (prepared states:
$0.013$--$0.066\%$) and $0.23$--$0.79\%$ at rank~$16$ ($0.26$--$0.82\%$).

\emph{Discretization.}  The centreline profiles of the FOM converge to the
three-dimensional spectral solution of Albensoeder and
Kuhlmann~\cite{AlbensoederKuhlmann2005} (A\&K, with
$z=\tfrac12-x_{\rm AK}$, $x=y_{\rm AK}+\tfrac12$,
$u=v_{\rm AK}/\mathrm{Re}$ and $w=-u_{\rm AK}/\mathrm{Re}$) at observed
orders $1.8$--$2.0$, to $0.39\%$ in $u(z)$ and $0.72\%$ in $w(x)$ at
$N=256$, consistent with the reduced regularity at the lid edges
(Figure~\ref{fig:centerline-ak}a--d).  The whole-field errors of
Table~\ref{tab:re1000} are taken against the time mean of the FOM at
$N=256$, transferred to the coarser grids by fourth-order interpolation;
the FOM at $N=192$ differs from it by $0.55\%$.

\emph{Rank 24.}  The reference centrelines omit the spanwise
velocity~$v$, whose relative low-rank error is the largest, so
Table~\ref{tab:re1000} also compares the whole field.  Rank~$24$ tracks the
FOM on every grid: its time mean differs from the same-grid FOM by at most
$0.026\%$ up to $N=128$, $0.035\%$ at $N=192$ and $0.066\%$ at $N=256$,
with rms fluctuations of at most $0.018\%$, $0.046\%$ and $0.11\%$, and its
centreline errors against A\&K bracket those of the FOM
(Figure~\ref{fig:centerline-ak}c,~d).  At $N=256$ it still changes by
$0.11$--$0.23\%$ per unit time.  Its divergence, that of the last
truncation (Lemma~\ref{lem:correction}), stays at least two orders of
magnitude below the local velocity gradient: at $N=256$ it is
$1.6$--$5.4\times10^{-4}U_{\rm lid}$ in $L^2$ over the sampled states,
against a gradient of order $U_{\rm lid}$ over the cavity side, and at most
$0.03$--$0.25\,U_{\rm lid}$ in cells at a lid edge next to an end wall, where
the velocity changes by $U_{\rm lid}$ within one cell, a gradient of
$256\,U_{\rm lid}$.

\emph{Rank 16} follows the refinement on the centrelines through $N=128$
(Figure~\ref{fig:centerline-ak}c,~d) but not in the whole field, most
noticeably in~$v$ (Table~\ref{tab:re1000}).  At $N=256$ its time mean
differs from the same-grid FOM by $0.82\%$ ($2.8\%$ in~$v$), its single
states by up to $1.5\%$ ($8.2\%$ in~$v$), and it changes by
$1.2$--$1.6\%$ per unit time.  At $N=192$ it errs
in~$v$ along the end walls, mostly in their upper half, and near the lower
corners, where $v$ peaks, and in~$u$ in a band through the lower core of
the primary vortex (Figure~\ref{fig:centerline-ak}e--g: one state of a
fluctuating trajectory whose whole-field difference from the same-grid FOM
varies between $0.80\%$ and $1.32\%$).  Rank~$16$ lies below the ranks this
flow needs (Section~\ref{sec:ranks}).

\emph{Cost} (Table~\ref{tab:re1000},
Figure~\ref{fig:work-precision-field}a).  On the coarsest grid the FOM
costs about as much per unit simulated time as rank~$16$ and $2.6$ times
less than rank~$24$.  From $N=64$ to $256$ its cost grows by a factor of
$380$ and that of rank~$24$ by $5.3$: both take $4$ times as many steps,
and a step costs about $100$ times more for the FOM and only $1.3$ times
more for rank~$24$ (Section~\ref{sec:scaling}).  Rank~$24$ thus breaks even
between $N=64$ and $96$ and is $28$ times cheaper than the FOM at $N=256$,
at the accuracy of the FOM on the same grid.  Rank~$16$ is $71$ times
cheaper there, but its whole-field error stays well above that of the FOM.
From the prepared states a step of the DLRA costs $2$--$9\%$ less than in
the runs from rest of Figure~\ref{fig:cavity-scaling}a.

\emph{Orthogonal DLRA.}  On the grids $N=64$ to $128$ the orthogonal DLRA
at rank~$24$ is $3$ to $5$ times closer to the same-grid FOM than the time
mean of the interpolatory one.  Against the $N=256$ FOM both carry only the
discretization error of their grid
(Figure~\ref{fig:work-precision-field}b), but the orthogonal DLRA costs
$4.4$--$6.0$ times as much as the FOM.  The saving thus comes from the
interpolation.

\begin{table}[!htb]
\centering
\caption{Accuracy and cost at $\mathrm{Re}=1000$.  $u(z)$, $w(x)$: relative
$L^2$ centreline errors (\%) of the FOM against A\&K at their sample
stations.  ``all'', $v$: relative $L^2$ errors (\%) of the whole velocity
and of its spanwise component against the time mean of the FOM at $N=256$,
transferred to the coarser grids by fourth-order interpolation
($^\ast$: on the same grid).  For the DLRA, the error of its time mean over
seven units of time ($29$ states), and in brackets the rms fluctuation
about that mean.  Cost: seconds per unit simulated time on one core, from
the prepared states.}
\label{tab:re1000}
\footnotesize
\setlength{\tabcolsep}{3.6pt}
\begin{tabular}{r rrrrr rrr rrr}
\toprule
 & \multicolumn{5}{c}{FOM} & \multicolumn{3}{c}{DLRA $r=16$} & \multicolumn{3}{c}{DLRA $r=24$} \\
\cmidrule(lr){2-6}\cmidrule(lr){7-9}\cmidrule(lr){10-12}
$N$ & $u(z)$ & $w(x)$ & all & $v$ & cost & all & $v$ & cost & all & $v$ & cost \\
\midrule
64 & 5.22 & 9.39 & 6.89 & 7.94 & 6.83 & 6.86 (0.25) & 8.07 (1.25) & 5.99 & 6.89 (0.0057) & 7.93 (0.034) & 17.6 \\
96 & 2.54 & 4.58 & 3.23 & 3.57 & 39.7 & 3.26 (0.47) & 4.06 (2.12) & 9.77 & 3.23 (0.010) & 3.55 (0.046) & 28.6 \\
128 & 1.43 & 2.71 & 1.76 & 1.82 & 145 & 1.82 (0.63) & 2.71 (2.72) & 14.4 & 1.76 (0.018) & 1.82 (0.088) & 38.7 \\
192 & 0.70 & 1.22 & 0.55 & 0.48 & 784 & 0.91 (0.69) & 2.82 (2.98) & 24.4 & 0.55 (0.046) & 0.50 (0.20) & 65.8 \\
\midrule
256 & 0.39 & 0.72 & --- & --- & 2625 & 0.82 (1.09)$^\ast$ & 2.81 (4.86)$^\ast$ & 36.8 & 0.066 (0.11)$^\ast$ & 0.31 (0.46)$^\ast$ & 93.3 \\
\bottomrule
\end{tabular}
\end{table}

\subsection{Grids beyond the reach of the FOM: \texorpdfstring{$512^3$ and $1024^3$}{512\textasciicircum 3 and 1024\textasciicircum 3}}\label{sec:beyond}

Without full-grid arrays the DLRA also runs on grids where the FOM is out
of reach on this machine, and at rank~$24$ it continues the convergence of
the FOM, provided the step keeps $|h\Lop|$ at its value on $256^3$
(Table~\ref{tab:beyond}).  Extrapolated from its cost at $N=256$ as
$N^4\log N$ ($N^3\log N$ per step, the growth measured up to $N=256$, and
$N$ steps per unit time at the convective step, which the FOM keeps on
every grid because it integrates the diffusion exactly), the FOM would
need about $0.55$ days of one core per unit simulated time at $N=512$ and
$9.7$ days at $N=1024$, where its memory, about $290$\,GiB at its footprint
per cell at $N=256$, would exceed the $110$\,GiB of this machine.  These
are the limits of one core and one workstation.  Each DLRA run starts from
the steady FOM at $N=256$, truncated to the working rank, with its factors
interpolated spectrally to the finer grid and three pressure-correction
passes that remove the divergence of the interpolated field.  It runs to
$t=17$ and is sampled every $0.25$ over $t=10$--$17$, as at $N=256$.

\emph{The step.}  At a fixed CFL number, $|h\Lop|=12\nu\dt/\dx^2$, the
step times the largest eigenvalue of the diffusion, doubles with each
refinement, from $0.92$ at $N=256$.  Every run stays bounded, but the
accuracy depends on the step.  At the convective step
$\dt=0.3\dx/U_{\rm lid}$ the whole field of ranks $24$ and $32$ fluctuates
by $0.8$--$1.5\%$ rms and changes by $0.75$--$2.2\%$ per unit time, against
$0.11\%$ and $0.11$--$0.23\%$ at rank~$24$ on $256^3$, and the time mean of
rank~$24$ differs from that at $|h\Lop|=0.92$ by $0.33\%$ on $512^3$ and
$0.51\%$ on $1024^3$, five to eight times its error on $256^3$.  Keeping
$|h\Lop|$ at $0.92$ brings the fluctuation back to $0.24\%$ and $0.16\%$;
half the convective step on $1024^3$, $|h\Lop|=1.84$, does not ($0.67\%$,
and a time mean $0.41\%$ away).  The step that keeps the accuracy of
$256^3$ thus shrinks with~$\dx^2$.  The limit is the low-rank error of the
interpolation, which depends on the step (Section~\ref{sec:mms}), not
stability or the quadrature, whose node count adapts.  Raising the rank
instead is more expensive: rank~$48$ at the convective step still
fluctuates by $0.40\%$ and costs $4.8$ times as much as rank~$24$ at half
the step.  The remaining runs therefore keep $|h\Lop|$ at its value
at $N=256$, with $\dt=\min(0.0768\,\dx^2/\nu,\,0.3\dx/U_{\rm lid})$, half
the convective step at $N=512$ and a quarter at $N=1024$.

\emph{Rank 24} at this step continues past the finest FOM.  The centreline
errors of its time mean at $N=1024$ are a quarter ($u$) and an eighth
($w$) of the FOM's at $N=256$ and about half of those at $N=512$
(Figure~\ref{fig:centerline-ak}c,~d), and its kinetic energy lies within
$0.07\%$ of the values to which the FOM energies at $N=128$, $192$ and
$256$ extrapolate.  At $N=1024$ it fluctuates about as much as at $N=256$
($0.16\%$ rms), and its divergence is as small against the local velocity
gradient: $1.6$--$4.8\times10^{-4}U_{\rm lid}$ in $L^2$ and at most
$0.73\,U_{\rm lid}$ in a cell at a lid corner, where the gradient is
$1024\,U_{\rm lid}$.  A unit of simulated time takes $3216$\,s there, $261$
times less than the FOM estimate ($87$ times at $N=512$), with $0.19$\,GiB
resident ($0.84$\,GiB at the peak, while the start reads the field at
$N=256$).  At fixed $|h\Lop|$ the number of steps per unit time grows
as~$N^2$, so this cost grows as $N^3\log N$ rather than $N^2\log N$
(Figure~\ref{fig:work-precision-field}a).  At the convective step it would
be $2$ and $4$ times smaller (Table~\ref{tab:beyond}), at the lower
accuracy above.

\emph{Rank 32} at $N=512$, at the same step, fluctuates more than
rank~$24$ about nearly the same state (Table~\ref{tab:beyond}): their time
means agree to $0.19\%$ in the whole field, whereas single states differ by
$0.41$--$0.67\%$, and the rms fluctuation is $0.44\%$ at rank~$32$ against
$0.24\%$ at rank~$24$.  The $8$ added modes have singular values an
order of magnitude above those of the same modes of the FOM, so they carry
the fluctuation rather than the flow.  This is within what
Proposition~\ref{prop:continuous} admits: for the orthogonal DLRA the bound
falls with~$\varepsilon_{\mathbf r}$ as the rank grows, but for the
interpolatory DLRA it also contains the interpolation term
$(1+\kappa)\,\varepsilon_{\mathcal{G}}$, so a larger rank pays off only
while~$\varepsilon_{\mathbf r}$ dominates.  Where it does depends on the
grid and the step: at $N=64$ and $96$, rank~$32$ is more accurate than
rank~$24$ by more than an order of magnitude (Table~\ref{tab:price}), and
at the convective step at $N=512$, rank~$48$ fluctuates half as much as
ranks $24$ and $32$.

\begin{table}[htbp]
\centering
\caption{Runs at $\mathrm{Re}=1000$ beyond the FOM, each from the steady FOM at
$N=256$, with the FOM and rank $24$ at $N=256$ for comparison.
$|h\Lop|=12\nu\dt/\dx^2$: $0.92$ is the convective step at $N=256$ and, on the
finer grids, the step that keeps this value.  The largest value on each grid
is the convective step.  $u(z)$, $w(x)$: relative $L^2$ centreline errors
(\%) of the time mean against A\&K.  rms: fluctuation of the whole velocity
about its time mean (\%).  Change: relative change of the whole velocity
over one unit of time (\%), range over the states sampled every $0.25$ over
$t=10$--$17$.  Cost: seconds per unit simulated time on one core.}
\label{tab:beyond}
\small
\begin{tabular}{r l r r r r r r}
\toprule
$N$ & solver & $|h\Lop|$ & $u(z)$ & $w(x)$ & rms & change & cost \\
\midrule
256 & FOM & 0.92 & 0.39 & 0.72 & --- & --- & 2625 \\
 & $r=24$ & 0.92 & 0.37 & 0.70 & 0.11 & 0.11--0.23 & 93.3 \\
\midrule
512 & $r=24$ & 1.84 & 0.22 & 0.27 & 0.80 & 0.75--1.35 & 281 \\
 & $r=32$ & 1.84 & 0.27 & 0.30 & 0.91 & 1.06--1.38 & 618 \\
 & $r=48$ & 1.84 & 0.17 & 0.30 & 0.40 & 0.50--0.62 & 2616 \\
 & $r=24$ & 0.92 & 0.17 & 0.21 & 0.24 & 0.23--0.46 & 542 \\
 & $r=32$ & 0.92 & 0.07 & 0.22 & 0.44 & 0.53--0.68 & 1208 \\
\midrule
1024 & $r=24$ & 3.69 & 0.15 & 0.29 & 1.10 & 1.19--1.92 & 845 \\
 & $r=32$ & 3.69 & 0.18 & 0.69 & 1.46 & 1.80--2.23 & 1808 \\
 & $r=24$ & 1.84 & 0.15 & 0.14 & 0.67 & 0.66--1.16 & 1656 \\
 & $r=24$ & 0.92 & 0.10 & 0.09 & 0.16 & 0.13--0.31 & 3216 \\
\bottomrule
\end{tabular}
\end{table}

\FloatBarrier
\subsection{Accuracy of the interpolatory against the orthogonal DLRA}\label{sec:cavity}

\begin{figure}[!htbp]
\centering
\includegraphics[width=\textwidth]{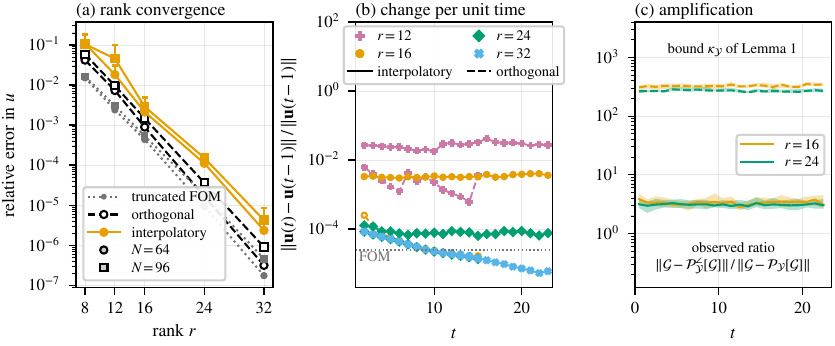}
\caption{Interpolatory against orthogonal DLRA at $\mathrm{Re}=1000$, the
runs of Table~\ref{tab:price}.  (a)~Rank convergence at $N=64$ (circles)
and $96$ (squares): errors in $u$ of the interpolatory DLRA (solid, its
time mean over $t=15$--$22$, bars over the single states), the orthogonal
DLRA (dashed, open markers) and the truncated FOM (dotted, at $t=15$),
each from the rank-$r$ truncation of a steady FOM state, against the FOM
at the same time.
(b,~c)~$N=64$, colours by rank.  (b)~Relative change of the whole velocity
over one unit of time, interpolatory (solid) and orthogonal DLRA (dashed,
open markers).  The orthogonal curves at ranks $16$, $24$ and $32$
coincide.
The dotted line is the mean drift of the FOM between the start and $T=15$.
(c)~Along the interpolatory runs at ranks $16$ and $24$, every tenth step,
both stages and all components: the bound $\kappa_{\mathcal{Y}}$ of
Lemma~\ref{lem:PI} (dashed) and the observed ratio
$\fnorm{\mathcal{G}-\PI[\mathcal{G}]}/\fnorm{\mathcal{G}-\PO[\mathcal{G}]}$
(solid): median over each unit of time and band between the quartiles.}
\label{fig:price}
\end{figure}

At the same rank the interpolatory DLRA is less accurate than the
orthogonal one by a factor of $2$ to $8$, far below the bound~$\kappa$
(Table~\ref{tab:price}, Figure~\ref{fig:price}).  We compare the three
errors of Proposition~\ref{prop:continuous} and its remarks: that of the
\emph{truncated FOM}, the lower bound of Section~\ref{sec:dlr-tucker},
which measures how well the state can be represented at rank~$\mathbf r$;
that of the \emph{orthogonal DLRA}, governed by $\varepsilon_{\mathbf r}$,
which measures how well the evolution of the flow can be represented; and
that of the \emph{interpolatory DLRA}, bounded by the orthogonal DLRA plus
the normal component of the convection, amplified by at most $1+\kappa$.

Every rank starts from the rank-$r$ truncation of a nearly steady FOM
state at $N=64$ and $96$ and is compared with the FOM integrated from the
same state, at $t=15$ and, for the time mean of the interpolatory DLRA,
over $t=15$--$22$.  The three errors are clearly separated
(Figure~\ref{fig:price}a).  The orthogonal DLRA stays within a factor
$1.8$--$3.6$ of the truncated FOM at every rank and on both grids, so the
evolution of this flow is about as well represented at a given rank as its
state.  The interpolatory DLRA lies a further factor $1.8$--$7.5$ above:
at $N=64$ its $u$-error falls from $2.1\times10^{-3}$ at rank~$16$ to
$2.3\times10^{-6}$ at rank~$32$, and the weak spanwise component~$v$ has
the largest relative error.  At ranks $8$ to $16$ it does not settle, and
its single states lie further from the FOM than its time mean (bars in
Figure~\ref{fig:price}a).

\begin{table}[!htbp]
\centering
\caption{Orthogonal against interpolatory DLRA at $\mathrm{Re}=1000$: relative $L^2$
errors per velocity component against the FOM integrated from the same
steady state, for the orthogonal DLRA at $t=15$ and for the time mean of
the interpolatory DLRA over $t=15$--$22$ ($29$ states), both started from
the rank-$r$ truncation of that state.  The column ``ratio $u$'' is the
quotient of
their $u$-errors and $\max\kappa_{\mathcal{Y}}$ the largest value of~\eqref{eq:kappa}
over the interpolatory run, both stages and all components.  The notation
$a_{k}$ stands for $a\times10^{k}$.}
\label{tab:price}
\small
\begin{tabular}{r r r r r r r r r r}
\toprule
 & & \multicolumn{3}{c}{orthogonal DLRA} & \multicolumn{3}{c}{interpolatory DLRA} & & \\
\cmidrule(lr){3-5}\cmidrule(lr){6-8}
$N$ & $r$ & $u$ & $v$ & $w$ & $u$ & $v$ & $w$ & ratio $u$ & $\max\kappa_{\mathcal{Y}}$ \\
\midrule
64 & 8 & $4.2_{-2}$ & $2.1_{-1}$ & $4.6_{-2}$ & $1.1_{-1}$ & $3.6_{-1}$ & $1.1_{-1}$ & 2.6 & 775 \\
 & 12 & $7.3_{-3}$ & $4.2_{-2}$ & $1.0_{-2}$ & $1.8_{-2}$ & $8.3_{-2}$ & $2.3_{-2}$ & 2.5 & 556 \\
 & 16 & $8.9_{-4}$ & $5.1_{-3}$ & $1.2_{-3}$ & $2.1_{-3}$ & $1.0_{-2}$ & $2.9_{-3}$ & 2.4 & 573 \\
 & 24 & $1.7_{-5}$ & $1.3_{-4}$ & $3.0_{-5}$ & $1.1_{-4}$ & $5.5_{-4}$ & $1.4_{-4}$ & 6.7 & 486 \\
 & 32 & $3.1_{-7}$ & $2.5_{-6}$ & $6.1_{-7}$ & $2.3_{-6}$ & $1.2_{-5}$ & $3.7_{-6}$ & 7.5 & 740 \\
\midrule
96 & 8 & $5.9_{-2}$ & $3.3_{-1}$ & $7.3_{-2}$ & $1.0_{-1}$ & $3.9_{-1}$ & $1.2_{-1}$ & 1.8 & 1467 \\
 & 12 & $9.6_{-3}$ & $6.3_{-2}$ & $1.4_{-2}$ & $4.6_{-2}$ & $1.6_{-1}$ & $4.8_{-2}$ & 4.7 & 1261 \\
 & 16 & $1.5_{-3}$ & $7.7_{-3}$ & $2.0_{-3}$ & $2.9_{-3}$ & $1.4_{-2}$ & $3.6_{-3}$ & 2.0 & 1128 \\
 & 24 & $3.6_{-5}$ & $3.0_{-4}$ & $7.1_{-5}$ & $1.5_{-4}$ & $1.0_{-3}$ & $2.7_{-4}$ & 4.2 & 839 \\
 & 32 & $9.0_{-7}$ & $7.3_{-6}$ & $1.9_{-6}$ & $4.2_{-6}$ & $3.0_{-5}$ & $7.2_{-6}$ & 4.7 & 918 \\
\bottomrule
\end{tabular}
\end{table}

\emph{Fluctuation} (Figure~\ref{fig:price}b).  The FOM itself drifts by
$2.5\times10^{-5}$ per unit time on average from the start to $T=15$, and
the orthogonal DLRA follows this drift at ranks $16$ to $32$.  The
interpolatory DLRA at rank~$16$ keeps changing by $3.2$--$4.0\times10^{-3}$
per unit time until $t=23$, two orders of magnitude faster, with a
$u$-error between $2.6$ and $3.0\times10^{-3}$.  At rank~$24$ it changes
about $3$ times as fast as the FOM drifts, and at rank~$32$ it follows the
FOM.  At rank~$12$ both DLRAs still move, the interpolatory one $10$ to
$30$ times faster.

Three runs from the rank-$16$ state at $t=15$ ($N=64$) look for the cause.
With the deterministic truncation in place of every randomized one the
fluctuation is unchanged, so it does not come from the randomization.
With the selected indices kept fixed, the interpolation through them
becomes ill-conditioned as the bases evolve, and the run diverges after
$63$ steps.  With a dead band, which keeps the previous indices until the
interpolation through them is twice as ill-conditioned as through a fresh
selection, the indices switch $9$ times less often, but the fluctuation
grows.  What reduces it is the rank, and it also depends on the step
(Section~\ref{sec:beyond}).  The right-hand side of the interpolatory DLRA
is discontinuous where a selection changes, and its Filippov solutions
(Section~\ref{sec:dlr-tucker}) need not have an equilibrium near the steady
flow; Proposition~\ref{prop:continuous} bounds how far they stray from the
FOM.

\emph{Amplification} (Figure~\ref{fig:price}c).  Along the $N=64$ runs at
ranks $16$ and $24$, at every tenth step, the convection~$\mathcal{G}$ of
each component was also formed on the whole grid and projected both ways.
The ratio
$\fnorm{\mathcal{G}-\PI[\mathcal{G}]}/\fnorm{\mathcal{G}-\PO[\mathcal{G}]}$
lies between $1.7$ and $9.9$, while the bound $\kappa_{\mathcal{Y}}$ of
Lemma~\ref{lem:PI} at the same steps is $211$--$517$: the observed
amplification is at most $4\%$ of its bound, without a trend in time, and
the error ratios of Table~\ref{tab:price} have its size, not that
of~$\kappa_{\mathcal{Y}}$.  The normal component itself,
$\fnorm{\mathcal{G}-\PO[\mathcal{G}]}/\fnorm{\mathcal{G}}$, is at most
$3.8\times10^{-2}$ at rank~$16$ and $2.4\times10^{-3}$ at rank~$24$.  It
decreases by more than an order of magnitude between these ranks, like the
error of the orthogonal DLRA, so both terms of the bound decrease with the
rank.

\FloatBarrier
\subsection{Ranks needed by the flow}\label{sec:ranks}

\begin{figure}[!htbp]
\centering
\includegraphics[width=\textwidth]{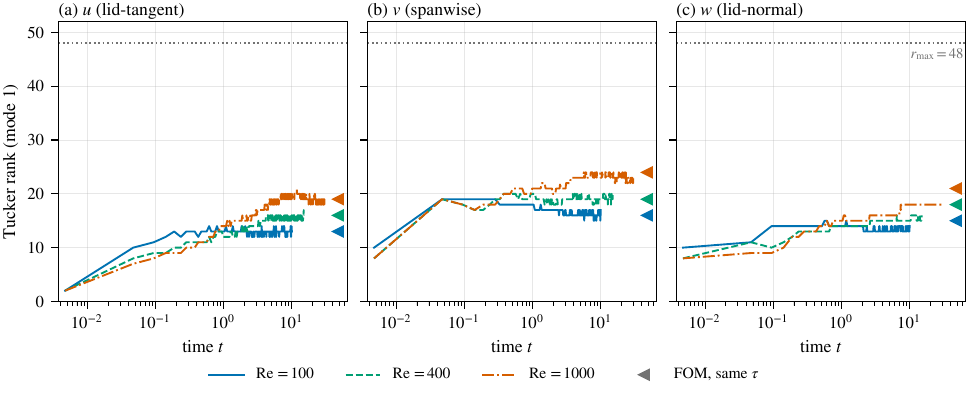}
\caption{Rank-adaptive DLRA at $N=64$, $\tau=10^{-4}$,
$r_{\max}=48$, from rest to $T=10$, $15$ and $30$ at $\mathrm{Re}=100$, $400$
and $1000$.  Leading (mode-1) Tucker rank of each velocity component over
time (logarithmic axis), sampled every ten steps.  Triangles at the right edge: the mode-1 rank of the FOM
at the final time, truncated at the same~$\tau$, in the colour of each
$\mathrm{Re}$.  The dotted line marks $r_{\max}=48$.}
\label{fig:adaptive-re}
\end{figure}

The runs so far fix the rank in advance.  The rank-adaptive variant of
Section~\ref{sec:adaptive} instead keeps in each direction and component
the fewest modes that meet the tolerance~$\tau$
(Figure~\ref{fig:adaptive-re}).  The final ranks stay within $4$ modes of
those of the FOM at the same time, truncated with the same
criterion~\eqref{eq:energy-criterion}, and no rank reaches the cap
$r_{\max}=48$, so the tolerance alone sets them.  All ranks grow with the
Reynolds number, at $\mathrm{Re}=1000$ to $(18,8,15)$ in $u$ and
$(23,14,19)$ in $v$, against $(19,12,19)$ and $(24,12,22)$ for the FOM
field.  The spanwise direction needs the fewest modes, since the main
recirculation is nearly two-dimensional away from the end walls, and the
spanwise component $v$ needs a higher mode-1 rank than the lid-tangent
component $u$.  Rank $16$ thus lies below the ranks the flow needs at this
tolerance and rank $24$ close to them, which matches the difference between
the two in Section~\ref{sec:higher-re}.

During the transient from rest the mode-1 rank of~$v$ is on average $1.5$
to $2.0$ times that of~$u$, more at higher Reynolds number, before it
relaxes to the ratio of the FOM field.  The final errors against the FOM
are $1.3\times10^{-3}$ at $\mathrm{Re}=100$ and $4.7\times10^{-3}$ at
$\mathrm{Re}=1000$, and three seeds at $\mathrm{Re}=400$ give final ranks
that agree to within one mode.  At $\mathrm{Re}=100$, each tightening
of~$\tau$ by a factor of $100$ raises the mode-1 rank of each component by
$7$ to $11$ and reduces the error by two orders of magnitude, to
$1.0\times10^{-7}$ at $\tau=10^{-8}$.

\clearpage  %
\section{Conclusions}\label{sec:conclusions}

We have shown how dynamical low-rank approximation can be applied to the
three-dimensional incompressible Navier--Stokes equations on staggered
grids, with every field a Tucker tensor and no full-grid array formed
during a time step.  What makes this possible is the structure of the
discretization.  Diffusion and the pressure Laplacian are sums of
one-dimensional operators, so their exponentials, the $\varphi$-functions
and the exponential-sum inverse of the Laplacian all act on the
one-dimensional factors, and one randomized truncation compresses all the
resulting sums.  The convection is the only term that must be sampled.

The two tangent projections play different roles.  The orthogonal DLRA
needs the convection on the whole grid and serves as the reference: its
error measures how well the evolution of the flow can be represented at a
given rank.  The interpolatory DLRA needs the convection only at $r^3$
points and on $r$ grid lines per direction, at a cost linear in the grid
size, and is the scheme to use in practice.  Its error bound is that of the
orthogonal DLRA, with the part of the convection that the rank cannot
represent amplified by a factor that depends only on the selected points
and lines.  The exponential time stepping integrates the diffusion exactly,
with error bounds that do not depend on its stiffness, and the compressed
pressure correction, applied twice, reduces the divergence to the level of
its final truncation.

The experiments establish five findings:
\begin{enumerate}
  \item \emph{Verification.}  Against a FOM with the same discretization,
    the DLRA converges as the rank grows and, as the step is refined, at
    second order in time, up to a low-rank error that depends on the step.
    For the Stokes problem it converges at second order also with steps far
    beyond the stability limit of explicit methods.
  \item \emph{Cost of a step.}  At fixed rank, the time and memory of a
    step grow about linearly with the number of cells per direction up to
    $N=4096$, against $N^{3.2}$ in time for the FOM.  A single step on
    $1.4\times10^{17}$ cells ($N=524288$) takes under $4$ minutes and
    $30$\,GiB on one core.
  \item \emph{Accuracy and cost up to $256^3$.}  For the cavity at
    $\mathrm{Re}=1000$, at the accuracy of the FOM, the cost per unit time
    of rank $24$ grows by a factor of $5.3$ from $N=64$ to $256$, and that
    of the FOM by a factor of $380$.  Rank $24$ breaks even between $N=64$
    and $96$, and at $N=256$ its time mean differs from the same-grid FOM by
    $0.07\%$ in the whole field, at $1/28$ of its cost.
  \item \emph{Beyond the FOM.}  On $512^3$ and $1024^3$ grids, where the FOM
    would need an estimated $0.6$ and $10$ days of one core per unit time,
    rank $24$ takes $9$ and $54$ minutes.  Its centreline error against the
    spectral reference falls to less than half and to a quarter of the
    FOM's on $256^3$, provided that the step keeps $|h\Lop|$ fixed, because
    with interpolated convection the low-rank error depends on the step.  The
    number of steps per unit time then grows as $N^2$, and the cost as
    $N^3\log N$, against $N^4\log N$ for the FOM.
  \item \emph{Interpolation.}  These savings come from the interpolation:
    with the orthogonal projection the DLRA is as accurate on the grids
    where we ran it, but no cheaper than the FOM.  The interpolation raises
    the error by up to a factor of $8$ against the orthogonal DLRA, which
    itself stays within a factor of $4$ of the truncated FOM at
    $\mathrm{Re}=1000$.  The observed amplification of the part of the
    convection that the rank cannot represent is of the same size, at most
    $4\%$ of the computable bound~$\kappa_{\mathcal{Y}}$.
\end{enumerate}

The results hold for laminar flow in a cubic cavity, under two conditions:
\begin{itemize}
  \item \emph{A tensor-product grid.}  The diffusion operator must be
    separable.  The implementation uses a uniform grid with walls of
    prescribed velocity, and other geometries and inflow, outflow or
    periodic boundaries need further operators.
  \item \emph{Small ranks.}  The advantage rests on ranks that stay small
    relative to the grid.  The required rank grows with the Reynolds
    number; with the rank selected by a tolerance, the DLRA recovers, to
    within $4$ modes, the ranks of the FOM field in each direction and
    component.  The cost grows steeply with the rank, because the core
    projections of the sum truncations scale as $r(r+\rho)^3$.  Beyond the
    cube's first instability near
    $\mathrm{Re}\approx1.9\times10^3$~\cite{FeldmanGelfgat2010,KuhlmannAlbensoeder2014},
    broader spectra will make the advantage smaller.
\end{itemize}

Further work should first add periodic, inflow and outflow boundaries.  A
periodic direction replaces the cosine and sine transforms by Fourier
transforms, and inflow and outflow change the one-dimensional operators and
add boundary sources, which the scheme applies exactly, so we expect the
structure of the method to carry over.  A non-uniform tensor-product grid
also keeps this structure, but its one-dimensional exponentials and the
Poisson solve lose the fast transforms.  Collocated and unstructured grids
ask for more: the first for another coupling of pressure and velocity, the
second for a low-rank format that is not tied to the indices of a
tensor-product grid.  Finally, every run of this paper used one core.  The
operations of a step act independently on the three directions, on the
velocity components and on the terms of a sum, and what remains is dense
linear algebra on matrices of size $N\times r$ and on cores of size about
$r^3$, so the Tucker algebra lends itself to shared-memory parallelism.
Measuring it is left to a parallel implementation.

\clearpage
\appendix
\numberwithin{equation}{section}
\numberwithin{table}{section}   %
\numberwithin{figure}{section}
\section{Parameter and stability checks}\label{app:checks}

Table~\ref{tab:checks} lists the checks behind the three numerical
parameters of the method and three of its less obvious choices.
Tightening a parameter does not improve the results, and no
choice makes the solver unstable.  All runs use the solver of the experiments.

\begin{table}[!htbp]
\centering
\footnotesize
\caption{Checks of the parameters and choices of the method.}
\label{tab:checks}
\begin{tabular}{@{}>{\raggedright}p{0.2\textwidth}>{\raggedright}p{0.29\textwidth}p{0.45\textwidth}@{}}
\toprule
Parameter or choice & Test & Result \\
\midrule
Quadrature of the $\phifun$-functions to $10^{-5}$
(Section~\ref{sec:quadrature}) &
tolerance $5\times10^{-8}$ at $\mathrm{Re}=100$, $N=32$, $r=8$--$24$ &
median velocity errors change by factors $0.78$--$1.37$, less than by a
change of the random start alone (up to $3.1$, and $15$ at $r=24$) \\
Exponential sum, $\delta=10^{-2}$ (Section~\ref{sec:poisson}) &
$\delta=10^{-3}$ and $10^{-4}$ at $\mathrm{Re}=1000$, $N=64$; these and
$L=20$ terms at $\mathrm{Re}=100$, $N=32$ &
at $\mathrm{Re}=1000$ the errors at rank $24$ change by at most
$1.1\times10^{-4}$, less than by a change of processor and compiler alone
(up to $1.6\times10^{-4}$), and at rank $16$ they stay within the band
the run fluctuates through ($u$ and $w$ lower, $v$ up to $17\%$ higher).
At $\mathrm{Re}=100$ they change by factors $0.56$--$1.13$.  The inexact
inverse accounts for
about $1\%$ of the divergence entering the second correction
(Figure~\ref{fig:verification}d) \\
Oversampling $\rho=20$ of the corrections (Section~\ref{sec:rounding}) &
randomized against deterministic truncation at every tenth truncation,
$N=64$, $\mathrm{Re}=1000$, $r=16$ and $24$, five time units &
$\phifun$-sums: $1.0001$ times the error of the deterministic truncation
in the median, $1.0005$ at the 95th percentile.  Corrections: $0.13$--$0.39\%$ of
the truncation error in the median, at most $1.1\%$.  With $\rho=10$:
$9$--$11\%$, for $6$--$13\%$ less time per step.  Sharing the test matrices
costs no accuracy and makes a step at $N=1024$, $r=16$, $1.5$ times
faster \\
Increment $\delta p$ not truncated before its gradient
(Section~\ref{sec:poisson}) &
$\delta p$ truncated first, in the same comparison &
$34$--$56\%$ of the truncation error in the median, up to $109\%$,
against $0.13$--$0.39\%$ \\
Interpolatory projection over a long run &
$N=32$, $r=8$, $\mathrm{Re}=100$, $1067$ steps, FOM alongside &
kinetic energy within $0.24\%$ of the FOM's.  The two factors of
$\kappa_{\mathcal{Y}}$ in~\eqref{eq:kappa} stay below $5.4$ and $37$
without drift, and $\kappa_{\mathcal{Y}}$, which sums such products over
the three directions, below $290$.  The factor of the
fibers grows with the grid, to $87$ at $N=64$ and $130$ at $N=96$ in the
runs of Table~\ref{tab:price} \\
Central convection at cell Reynolds numbers above $2$
(Section~\ref{sec:protocol}) &
FOM, $N=32$: random perturbation of $10^{-10}U_{\rm lid}$.  DLRA, $r=8$,
$N=64$, $\mathrm{Re}=1000$: start-up &
the perturbation peaks at $1.1\times10^{-7}$ in $v$ and decays to
$2.6\times10^{-10}$ in $v$ and $2$--$3\times10^{-11}$ in $u$ and $w$ by
$T=2$.  The DLRA keeps its kinetic energy within $1.0\%$ of the FOM's over
the first two time units \\
\bottomrule
\end{tabular}
\end{table}

\FloatBarrier
\section{Proof of Theorem~\ref{thm:perk}}\label{app:proof}

The proof compares each step with the orthogonal DLRA started from the
current iterate.  Let $t_n=nh$.  For the step from $t_n$ to $t_{n+1}$,
let $\mathcal{Y}(t)$ solve
\[
  \dot{\mathcal{Y}}=\PO[F(t,\mathcal{Y})],\qquad\mathcal{Y}(t_n)=\mathcal{Y}_n,
\]
and let $\psi(\tau)=\mathcal{Y}(t_n+\tau)$.  By
Assumption~\ref{ass:scheme}(ii), $\psi(\tau)$ lies in~$\Mr$ and in the
neighbourhood of Assumption~\ref{ass:field} for $0\le\tau\le h$.  The error
$E_{n+1}=\mathcal{Y}_{n+1}-\mathcal{A}(t_{n+1})$ splits as
\begin{equation}\label{eq:B-split}
  E_{n+1}=\bigl(\mathcal{Y}_{n+1}-\psi(h)\bigr)+\bigl(\psi(h)-\mathcal{A}(t_{n+1})\bigr).
\end{equation}
The second term is the error of the orthogonal DLRA over one step, which
Proposition~\ref{prop:continuous} bounds.  For the first term, the
argument of~$\Tr$ differs from~$\psi(h)$ by the interpolation error, the
quadrature error, the normal part of the vector field and the propagated
error.  Since $\psi(h)\in\Mr$, the truncation enlarges this difference by
at most the factor $1+\sqrt3$.  The result is a one-step bound for the error
(Lemma~\ref{lem:one-step}), and summing it over the steps proves the
theorem.

\subsection{Notation and two tools}

Throughout, $\|\cdot\|$ is the Frobenius norm and, for linear operators,
the norm it induces.  The step satisfies $0<h\le h_0$, for an arbitrary
fixed~$h_0>0$.  $C$ denotes a constant that depends only on
$\ell_F$, $\ell_\Lop$, $L_{\mathcal{G}}$, $h_0$ and~$T$, not
necessarily the same at each occurrence.  The exact solution satisfies
$\dot{\mathcal{A}}=\Lop\mathcal{A}+f(t)$ with
$f=\mathcal{G}(\mathcal{A})+\mathbf{s}$ as in the theorem, and over the
step from $t_n$ to $t_{n+1}$ we write
\[
  M_{p,n}=\sum_{j=1}^{p}\max_{t_n\le t\le t_{n+1}}\|f^{(j)}(t)\| .
\]

\paragraph{The two methods in one form.}
Let $c_1=0$, $c_2=\tfrac12$ and $t_{ni}=t_n+c_ih$.  The stage values are
$\mathcal{Y}_{n1}=\mathcal{Y}_n$ and, for PERK2,
$\mathcal{Y}_{n2}=\mathcal{Y}_{n+\frac12}$, with the errors
$E_{ni}=\mathcal{Y}_{ni}-\mathcal{A}(t_{ni})$ and the right-hand sides
\[
  \mathcal{R}_{ni}=\widetilde{\mathcal{P}}_{\mathcal{Y}_{ni}}[\mathcal{G}(\mathcal{Y}_{ni})]+\mathbf{s}(t_{ni}).
\]
Then \eqref{eq:perk1} and~\eqref{eq:perk2} read
\begin{equation}\label{eq:B-scheme}
  \mathcal{Y}_{n+1}=\Tr\Bigl(e^{h\Lop}\mathcal{Y}_n+h\sum_{i=1}^{p}b_i(h\Lop)\,\mathcal{R}_{ni}\Bigr)
\end{equation}
with the weights
\begin{itemize}
  \item PERK1, $p=1$: $b_1(z)=\phifun_1(z)$.
  \item PERK2, $p=2$: $b_1(z)=\phifun_1(z)-2\phifun_2(z)$ and
    $b_2(z)=2\phifun_2(z)$.  The stage value $\mathcal{Y}_{n2}$ is the
    PERK1 step of length~$c_2h$ from~$\mathcal{Y}_n$.
\end{itemize}
In both cases $\sum_ib_i(z)=\phifun_1(z)$, and for PERK2 also
$\sum_ic_ib_i(z)=\phifun_2(z)$.  These conditions make the quadrature of the
method exact for constant~$f$ and, for PERK2, for linear~$f$
(Lemma~\ref{lem:quadrature}).

\paragraph{The $\phifun$-functions.}
For $k\ge1$, the integral
\[
  \phifun_k(z)=\int_0^1e^{(1-\theta)z}\,\frac{\theta^{k-1}}{(k-1)!}\,\dd\theta
\]
agrees with~\eqref{eq:phi} for $k=1,2$, and gives
$\phifun_3(z)=(e^z-1-z-z^2/2)/z^3$.
The substitution $\theta=\tau/h$ gives, for a scalar and for~$\Lop$ alike,
\begin{equation}\label{eq:B-phi}
  \int_0^he^{(h-\tau)\Lop}\,\frac{\tau^{k-1}}{(k-1)!}\,\dd\tau=h^k\phifun_k(h\Lop),
  \qquad k\ge1 .
\end{equation}
The scalar functions $\phifun_k(x)$ are positive and increasing in~$x$.
In the bounds below, $\phifun_k$ without an argument stands for the number
$\phifun_k(h\ell_\Lop)$, and $\beta_p$ for $\beta_p(h\ell_\Lop)$, while
operators always carry their argument~$h\Lop$.  For
$h\le h_0$ these numbers are at most~$C$, and $\phifun_k\le1/k!$ when
$\ell_\Lop\le0$.

\begin{lemma}[Bounds of the $\phifun$-functions]\label{lem:phi-bound}
For $k\ge0$, with $\phifun_0(z)=e^z$,
$\|\phifun_k(h\Lop)\|\le\phifun_k(h\ell_\Lop)$.  For PERK2,
$\|b_1(h\Lop)\|\le\phifun_1+2\phifun_2$ and $\|b_2(h\Lop)\|\le2\phifun_2$.
\end{lemma}

\begin{proof}
The logarithmic norm gives $\|e^{t\Lop}\|\le e^{t\ell_\Lop}$ for $t\ge0$,
which is the case $k=0$.  Inserted in the integral form, it gives the case
$k\ge1$, as in~\cite[Lemma~3]{CarrelVandereycken2024}.  The bounds of
$b_1$ and~$b_2$ follow by the triangle inequality.
\end{proof}

\begin{lemma}[Truncation]\label{lem:trunc}
Let $\overline{\mathcal{M}}_{\mathbf r}$ be the set of tensors of
multilinear rank at most~$\mathbf r$, and let $\Tr$ be quasi-optimal with
constant~$C_{\Tr}$:
$\|\Tr(\mathcal{X})-\mathcal{X}\|\le C_{\Tr}\min_{\mathcal{Z}\in\overline{\mathcal{M}}_{\mathbf r}}\|\mathcal{Z}-\mathcal{X}\|$
for every~$\mathcal{X}$.  Then, for every
$\mathcal{B}\in\overline{\mathcal{M}}_{\mathbf r}$ and every~$\mathcal{D}$,
\[
  \|\Tr(\mathcal{B}+\mathcal{D})-\mathcal{B}\|\le(1+C_{\Tr})\|\mathcal{D}\| .
\]
The sequentially truncated HOSVD of a third-order tensor has
$C_{\Tr}=\sqrt3$~\cite{VannieuwenhovenVandebrilMeerbergen2012}.
\end{lemma}

\begin{proof}
By the triangle inequality, and by the quasi-optimality with
$\mathcal{Z}=\mathcal{B}$,
\[
  \|\Tr(\mathcal{B}+\mathcal{D})-\mathcal{B}\|
  \le\|\Tr(\mathcal{B}+\mathcal{D})-(\mathcal{B}+\mathcal{D})\|+\|\mathcal{D}\|
  \le C_{\Tr}\|\mathcal{D}\|+\|\mathcal{D}\| .
\]
\end{proof}

\subsection{The orthogonal flow over one step}

\begin{lemma}[Comparison flow]\label{lem:flow}
For $0\le\tau\le h$,
\begin{equation}\label{eq:B-flow-error}
  \|\psi(\tau)-\mathcal{A}(t_n+\tau)\|
  \le e^{\tau\ell_F}\|E_n\|+\tau\phifun_1(\tau\ell_F)\,\varepsilon_{\mathbf r} .
\end{equation}
Moreover,
\begin{equation}\label{eq:flow-expansion}
  \psi(h)=e^{h\Lop}\mathcal{Y}_n+\int_0^he^{(h-\tau)\Lop}f(t_n+\tau)\,\dd\tau
  +\mathcal{W}_n+\mathcal{N}_n,
\end{equation}
where the normal part~$\mathcal{W}_n$ and the nonlinear part~$\mathcal{N}_n$,
\[
\begin{aligned}
  \mathcal{W}_n&=-\int_0^he^{(h-\tau)\Lop}\,(I-\mathcal{P}_{\psi(\tau)})\bigl[F(t_n+\tau,\psi(\tau))\bigr]\,\dd\tau,\\
  \mathcal{N}_n&=\int_0^he^{(h-\tau)\Lop}\bigl(\mathcal{G}(\psi(\tau))-\mathcal{G}(\mathcal{A}(t_n+\tau))\bigr)\,\dd\tau,
\end{aligned}
\]
satisfy
\[
  \|\mathcal{W}_n\|\le h\phifun_1\,\varepsilon_{\mathbf r},
  \qquad
  \|\mathcal{N}_n\|\le h\phifun_1L_{\mathcal{G}}(1+Ch)\|E_n\|+Ch^2\varepsilon_{\mathbf r}.
\]
\end{lemma}

\begin{proof}
The bound~\eqref{eq:B-flow-error} is Proposition~\ref{prop:continuous} on
$[t_n,t_n+\tau]$ with the initial value~$\mathcal{Y}_n$, since
$\int_0^\tau e^{(\tau-\sigma)\ell_F}\,\dd\sigma=\tau\phifun_1(\tau\ell_F)$.

For the expansion, write the orthogonal DLRA as the full equation minus
the normal part of the vector field,
\[
  \dot\psi(\tau)=\Lop\psi(\tau)+\mathcal{G}(\psi(\tau))+\mathbf{s}(t_n+\tau)
  -(I-\mathcal{P}_{\psi(\tau)})\bigl[F(t_n+\tau,\psi(\tau))\bigr].
\]
The variation-of-constants formula gives $\psi(h)$ as
$e^{h\Lop}\mathcal{Y}_n$ plus the integral of $e^{(h-\tau)\Lop}$ applied to
the last three terms.  Adding and subtracting
$\mathcal{G}(\mathcal{A}(t_n+\tau))$ in this integral, and using
$f=\mathcal{G}(\mathcal{A})+\mathbf{s}$, gives~\eqref{eq:flow-expansion}.

For the bounds, Lemma~\ref{lem:phi-bound} with $k=0$ gives
$\|e^{(h-\tau)\Lop}\|\le e^{(h-\tau)\ell_\Lop}$, and by~\eqref{eq:B-phi}
\[
  \int_0^he^{(h-\tau)\ell_\Lop}\,\dd\tau=h\phifun_1,
  \qquad
  \int_0^he^{(h-\tau)\ell_\Lop}\,\tau\,\dd\tau=h^2\phifun_2 .
\]
Since $\psi(\tau)\in\Mr$ lies in the neighbourhood,
Assumption~\ref{ass:field}(iii) bounds the normal part
$(I-\mathcal{P}_{\psi(\tau)})[F]$ by~$\varepsilon_{\mathbf r}$, hence the
integrand of~$\mathcal{W}_n$ by $e^{(h-\tau)\ell_\Lop}\varepsilon_{\mathbf r}$,
which gives the first bound.
For~$\mathcal{N}_n$, the Lipschitz bound of
Assumption~\ref{ass:field}(i) and~\eqref{eq:B-flow-error}, with
$e^{\tau\ell_F}\le1+Ch$ and $\phifun_1(\tau\ell_F)\le C$, give
\[
  \|\mathcal{G}(\psi(\tau))-\mathcal{G}(\mathcal{A}(t_n+\tau))\|
  \le L_{\mathcal{G}}(1+Ch)\|E_n\|+C\tau\,\varepsilon_{\mathbf r},
\]
and integrating against $e^{(h-\tau)\ell_\Lop}$ gives the second bound.
\end{proof}

\subsection{Quadrature error}

\begin{lemma}[Quadrature]\label{lem:quadrature}
The quadrature error of the method over one step,
\[
  \mathcal{Q}_n=\int_0^he^{(h-\tau)\Lop}f(t_n+\tau)\,\dd\tau
  -h\sum_{i=1}^pb_i(h\Lop)\,f(t_{ni}),
\]
satisfies, with the maxima over $[t_n,t_{n+1}]$,
\[
  \|\mathcal{Q}_n\|\le h^2\phifun_2\max\|f'\|\quad\text{(PERK1)},
  \qquad
  \|\mathcal{Q}_n\|\le h^3\bigl(\phifun_3+\tfrac14\phifun_2\bigr)\max\|f''\|\quad\text{(PERK2)}.
\]
In both cases $\|\mathcal{Q}_n\|\le Ch^{p+1}M_{p,n}$.
\end{lemma}

\begin{proof}
Expand $f(t_n+\tau)=f(t_n)+R_1(\tau)$ for PERK1 and
$f(t_n+\tau)=f(t_n)+\tau f'(t_n)+R_2(\tau)$ for PERK2.  By Taylor's
theorem with integral remainder,
$\|R_1(\tau)\|\le\tau\max\|f'\|$ and
$\|R_2(\tau)\|\le\tfrac12\tau^2\max\|f''\|$.

The quadrature reproduces the integral of the polynomial part exactly.
By~\eqref{eq:B-phi}, this integral is
\[
  \int_0^he^{(h-\tau)\Lop}\bigl(f(t_n)+\tau f'(t_n)\bigr)\,\dd\tau
  =h\phifun_1(h\Lop)f(t_n)+h^2\phifun_2(h\Lop)f'(t_n).
\]
For PERK1, without the term in~$f'$, the quadrature
$h\,b_1(h\Lop)f(t_n)$ is the same.  For PERK2, the quadrature is
\[
  h\,b_1(h\Lop)f(t_n)+h\,b_2(h\Lop)f(t_n+c_2h)
  =h\phifun_1(h\Lop)f(t_n)+h^2\phifun_2(h\Lop)f'(t_n)+h\,b_2(h\Lop)\,R_2(c_2h),
\]
by the two conditions on the weights.  Only the remainders are left:
\[
  \mathcal{Q}_n=\int_0^he^{(h-\tau)\Lop}R_1(\tau)\,\dd\tau\quad\text{(PERK1)},
  \qquad
  \mathcal{Q}_n=\int_0^he^{(h-\tau)\Lop}R_2(\tau)\,\dd\tau-2h\phifun_2(h\Lop)\,R_2(\tfrac h2)\quad\text{(PERK2)}.
\]
Lemma~\ref{lem:phi-bound} and~\eqref{eq:B-phi} with the scalar
$\ell_\Lop$ bound the integrals by $h^2\phifun_2\max\|f'\|$ and
$h^3\phifun_3\max\|f''\|$, and the last term by
$2h\phifun_2\cdot\tfrac18h^2\max\|f''\|$.
\end{proof}

\subsection{One step}

\begin{lemma}[One step]\label{lem:one-step}
Let $(n+1)h\le T$ and $h\le h_0$.  Then
\begin{equation}\label{eq:one-step}
  \|E_{n+1}\|\le(1+hL^*)\|E_n\|+Ch\bigl(h^pM_{p,n}+\varepsilon_{\mathbf r}+\eta\bigr),
  \qquad
  L^*=\ell_F+(1+\sqrt3)\,\beta_pL_{\mathcal{G}}+Ch .
\end{equation}
\end{lemma}

\begin{proof}
\emph{Splitting.}  Solve~\eqref{eq:flow-expansion} for
$e^{h\Lop}\mathcal{Y}_n$ and insert it, together with the definition
of~$\mathcal{Q}_n$, in~\eqref{eq:B-scheme}.  The argument of~$\Tr$ becomes
$\psi(h)+\mathcal{D}_n$ with
\[
  \mathcal{D}_n=h\sum_{i=1}^pb_i(h\Lop)\bigl(\mathcal{R}_{ni}-f(t_{ni})\bigr)
  -\mathcal{Q}_n-\mathcal{W}_n-\mathcal{N}_n .
\]
In the splitting~\eqref{eq:B-split}, Lemma~\ref{lem:trunc} with
$\mathcal{B}=\psi(h)\in\Mr$ and $C_{\Tr}=\sqrt3$ bounds the first
term, and~\eqref{eq:B-flow-error} with $\tau=h$ bounds the second:
\begin{equation}\label{eq:rec}
  \|E_{n+1}\|\le(1+\sqrt3)\|\mathcal{D}_n\|+e^{h\ell_F}\|E_n\|
  +h\phifun_1(h\ell_F)\,\varepsilon_{\mathbf r}.
\end{equation}
It remains to bound~$\mathcal{D}_n$.

\emph{Stage defects.}  The source cancels in
$\mathcal{R}_{ni}-f(t_{ni})$:
\[
  \mathcal{R}_{ni}-f(t_{ni})
  =\bigl(\widetilde{\mathcal{P}}_{\mathcal{Y}_{ni}}[\mathcal{G}(\mathcal{Y}_{ni})]-\mathcal{G}(\mathcal{Y}_{ni})\bigr)
  +\bigl(\mathcal{G}(\mathcal{Y}_{ni})-\mathcal{G}(\mathcal{A}(t_{ni}))\bigr).
\]
The first term is at most~$\eta$ by its definition.  Since
$\mathcal{Y}_{ni}$ lies in the neighbourhood
(Assumption~\ref{ass:scheme}(i)), the Lipschitz bound applies to the
second, and
\begin{equation}\label{eq:B-stage}
  \|\mathcal{R}_{ni}-f(t_{ni})\|\le\eta+L_{\mathcal{G}}\|E_{ni}\| .
\end{equation}

\emph{PERK1.}  Here $E_{n1}=E_n$.  Bounding the stage term by
Lemma~\ref{lem:phi-bound} and~\eqref{eq:B-stage}, then $\mathcal{Q}_n$,
$\mathcal{W}_n$ and~$\mathcal{N}_n$ by Lemmas~\ref{lem:quadrature}
and~\ref{lem:flow},
\[
\begin{aligned}
  \|\mathcal{D}_n\|
  &\le h\phifun_1\bigl(\eta+L_{\mathcal{G}}\|E_n\|\bigr)+h^2\phifun_2M_{1,n}
   +h\phifun_1\varepsilon_{\mathbf r}
   +h\phifun_1L_{\mathcal{G}}(1+Ch)\|E_n\|+Ch^2\varepsilon_{\mathbf r}\\
  &\le h\bigl(2\phifun_1L_{\mathcal{G}}+Ch\bigr)\|E_n\|
   +Ch\bigl(hM_{1,n}+\varepsilon_{\mathbf r}+\eta\bigr).
\end{aligned}
\]
Inserted in~\eqref{eq:rec}, with $e^{h\ell_F}\le1+h\ell_F+Ch^2$, this
gives~\eqref{eq:one-step} with $\beta_1=2\phifun_1$.

\emph{PERK2.}  The stage value $\mathcal{Y}_{n2}$ is a PERK1 step of
length~$h/2$.  The PERK1 case uses only the flow~$\psi$, which
Assumption~\ref{ass:scheme}(ii) provides on $[0,h]$, so it applies with
$h/2$ in place of~$h$ and gives
$\|E_{n2}\|\le(1+Ch)\|E_n\|+Ch\bigl(hM_{1,n}+\varepsilon_{\mathbf r}+\eta\bigr)$.
With Lemma~\ref{lem:phi-bound} for $b_1$ and~$b_2$, and
with~\eqref{eq:B-stage}, the two stage terms of~$\mathcal{D}_n$ are at most
\[
\begin{aligned}
  \bigl\|h\,b_1(h\Lop)\bigl(\mathcal{R}_{n1}-f(t_{n1})\bigr)\bigr\|
  &\le h(\phifun_1+2\phifun_2)\bigl(\eta+L_{\mathcal{G}}\|E_n\|\bigr),\\
  \bigl\|h\,b_2(h\Lop)\bigl(\mathcal{R}_{n2}-f(t_{n2})\bigr)\bigr\|
  &\le 2h\phifun_2\bigl(\eta+L_{\mathcal{G}}\|E_{n2}\|\bigr)
   \le h\bigl(2\phifun_2L_{\mathcal{G}}+Ch\bigr)\|E_n\|
   +Ch\bigl(h^2M_{1,n}+\varepsilon_{\mathbf r}+\eta\bigr).
\end{aligned}
\]
Adding the bounds of $\mathcal{Q}_n$, $\mathcal{W}_n$ and~$\mathcal{N}_n$
gives
\[
  \|\mathcal{D}_n\|\le h\bigl(\beta_2L_{\mathcal{G}}+Ch\bigr)\|E_n\|
  +Ch\bigl(h^2M_{2,n}+\varepsilon_{\mathbf r}+\eta\bigr),
  \qquad
  \beta_2=2\phifun_1+4\phifun_2,
\]
where $\beta_2$ collects $\phifun_1+2\phifun_2$ from the first stage,
$2\phifun_2$ from the second and $\phifun_1$ from~$\mathcal{N}_n$.
Inserted in~\eqref{eq:rec}, this gives~\eqref{eq:one-step} as for PERK1.
\end{proof}

\subsection{Summing the steps}

\begin{proof}[Proof of Theorem~\ref{thm:perk}]
Let $L_+=\max(L^*,0)$, fix $n$ with $nh\le T$, and let
$M_p=\sum_{j=1}^p\max_{0\le t\le t_n}\|f^{(j)}(t)\|$, so that
$M_{p,k}\le M_p$ for $k<n$.  Since $\|E_k\|\ge0$ and $1+x\le e^x$ for
every real~$x$, Lemma~\ref{lem:one-step} gives
\[
  \|E_{k+1}\|\le e^{hL^*}\|E_k\|+Ch\bigl(h^pM_p+\varepsilon_{\mathbf r}+\eta\bigr),
  \qquad k<n,
\]
whatever the sign of $1+hL^*$, so the step needs no further restriction.
By induction over~$k$,
\[
  \|E_n\|\le e^{t_nL^*}\|E_0\|
  +Ch\bigl(h^pM_p+\varepsilon_{\mathbf r}+\eta\bigr)\sum_{k=0}^{n-1}e^{t_kL^*} .
\]
In the sum, $e^{t_kL^*}\le e^{t_kL_+}$, and since $e^{tL_+}$ is
non-decreasing, its left Riemann sum is at most its integral:
\[
  h\sum_{k=0}^{n-1}e^{t_kL_+}\le\int_0^{t_n}e^{tL_+}\,\dd t
  =\frac{e^{t_nL_+}-1}{L_+},
\]
read as $t_n$ when $L_+=0$.  This quotient increases with $t_n$ and
with~$L_+$, and $L_+\le C$ for every $h\le h_0$, so it is at most~$C$.
Hence
\[
  \|E_n\|\le e^{t_nL^*}\|E_0\|
  +C\bigl(h^pM_p+\varepsilon_{\mathbf r}+\eta\bigr),
\]
which is~\eqref{eq:perk-error} with $C_1=C_2=C$.

These constants depend only on $\ell_F$, $\ell_\Lop$, $L_{\mathcal{G}}$,
$h_0$ and~$T$.  The diffusion enters them only through~$\ell_F$ and
Lemma~\ref{lem:phi-bound}, so through one-sided bounds and not through
its norm.  It does not enter~$\varepsilon_{\mathbf r}$ either, since
$\Lop\mathcal{Y}$ is tangent by Assumption~\ref{ass:field}(ii).  The
singular values of the core unfoldings enter only through
Assumption~\ref{ass:scheme}: the iterates have rank exactly~$\mathbf r$,
and the flow~$\psi$ exists.  Finally, for $\ell_\Lop\le0$,
$\phifun_1\le1$ and $\phifun_2\le\tfrac12$, so $\beta_p\le2p$.
\end{proof}

\paragraph{Three velocity components.}
The predictor advances the three velocity components together, coupled
through the convection.  The proof applies unchanged to the triple
$\mathbf{Y}=(\mathcal{Y}_u,\mathcal{Y}_v,\mathcal{Y}_w)$ on the product of
the three manifolds, with the Frobenius norm of the triple.  The
projections and the truncation act on each component, and the truncation
of the triple is quasi-optimal with the same constant~$\sqrt3$, since the
squared errors of the components add.

\paragraph{Projected source.}
If the source is projected as well (Section~\ref{sec:perk}),
$\mathcal{R}_{ni}$ gains the term
$-(I-\mathcal{P}_{\mathcal{Y}_{ni}})[\mathbf{s}(t_{ni})]$.  Since
$\Lop\mathcal{Y}_{ni}$ is tangent, this term equals
$-(I-\mathcal{P}_{\mathcal{Y}_{ni}})[F(t_{ni},\mathcal{Y}_{ni})]
+(I-\mathcal{P}_{\mathcal{Y}_{ni}})[\mathcal{G}(\mathcal{Y}_{ni})]$.
Its norm is at most $\varepsilon_{\mathbf r}+\eta$, because
$\mathcal{P}_{\mathcal{Y}_{ni}}[\mathcal{G}]$ is the tangent vector closest
to~$\mathcal{G}$ and
$\widetilde{\mathcal{P}}_{\mathcal{Y}_{ni}}[\mathcal{G}]$ is a tangent
vector.  Then~\eqref{eq:B-stage} holds with $\eta$ replaced by
$\varepsilon_{\mathbf r}+2\eta$, and the theorem holds with a larger
constant~$C_2$.

\FloatBarrier
\clearpage
\section*{Nomenclature}

\medskip
{\footnotesize\noindent
\begin{minipage}[t]{0.485\textwidth}
\begin{tabular}[t]{@{}p{0.20\linewidth}>{\raggedright\arraybackslash}p{0.73\linewidth}@{}}
\multicolumn{2}{@{}l}{\emph{Latin symbols}}\\[2pt]
$\mathcal{A}$ & FOM solution, the reference of the error bounds \\
$\mathbf{b}_c$ & boundary forcing of component $c$ \\
$\core$ & core of a Tucker tensor \\
$\Div$, $\Grad$ & discrete divergence and gradient \\
$D_k$ & discrete 1D Laplacian along direction $k$ \\
$D_d^{f\to c}$, $D_d^{c\to f}$ & 1D differences along $d$ from faces to
  cells and back \\
$\mathbf{E}_j$, $e_j$ & truncation error of the $j$th correction, its norm
  $e_j=\norm{\mathbf{E}_j}_2$ \\
$F$ & right-hand side of the tensor ODE, Section~\ref{sec:dlr-tucker} \\
$\mathcal{G}$, $\mathcal{G}_c$ & minus the discrete convection, of component $c$ \\
$h$, $\dt$ & time step ($h$ in the method, $\dt$ in the experiments) \\
$|h\Lop|$ & $12\nu h/\dx^2$, the step times the largest eigenvalue of the
  diffusion \\
$L$, $t_i$, $w_i$ & number of terms, nodes and weights of the exponential
  sum \\
$L_{\mathcal{G}}$, $L^*$ & Lipschitz constant of $\mathcal{G}$, growth
  constant of Theorem~\ref{thm:perk} \\
$\ell_F$, $\ell_\Lop$ & one-sided Lipschitz constant of $F$, logarithmic
  norm of $\Lop$ \\
$\Lop$ & discrete diffusion operator \\
$\Mr$, $\TYM$ & manifold of multilinear rank $\mathbf{r}$, its tangent
  space at $\mathcal{Y}$ \\
$N$, $N_k$ & number of cells per direction, along direction $k$ \\
$n_k$ & size of a component's lattice along $k$, $N_k$ or $N_k-1$ \\
$p$, $\delta p$ & pressure and its increment \\
$\PO$, $\PI$ & orthogonal and interpolatory tangent projection \\
$\Pk_k$, $\Pk_{V_k}$ & interpolatory projectors of mode $k$,
  eq.~\eqref{eq:Pk} \\
$q$ & number of quadrature nodes \\
$r$, $\mathbf{r}$ & rank per direction, multilinear rank $(r_1,r_2,r_3)$ \\
$r_{\max}$ & largest rank of the rank-adaptive variant \\
$\mathrm{Re}$ & Reynolds number $U_{\rm lid}/\nu$ of the unit cavity \\
$\mathbf{s}$ & source of the momentum equations, $\mathbf{b}-\Grad p$ \\
$S_k$, $S_{V_k}$ & selected indices and fibers of direction $k$ \\
$T_p$ & period of the oscillating lid \\
$\Tr$, $\T_\tau$ & truncation to rank $\mathbf{r}$, truncation to the
  tolerance $\tau$ \\
$\mathbf{u}$ & velocity $(u,v,w)$, along the lid motion ($x$), across the
  span ($y$) and normal to the lid ($z$) \\
$U_k$, $V_k$ & factor of a Tucker tensor along direction $k$, basis of the
  row space of its mode-$k$ unfolding \\
\end{tabular}
\end{minipage}\hfill
\begin{minipage}[t]{0.485\textwidth}
\begin{tabular}[t]{@{}p{0.20\linewidth}>{\raggedright\arraybackslash}p{0.73\linewidth}@{}}
\multicolumn{2}{@{}l}{\vphantom{\emph{L}}}\\[2pt]
$U_{\rm lid}$ & speed of the lid \\
$\mathcal{Y}_c$, $\mathbf{Y}$ & velocity component $c$ as a tensor on its
  lattice, the three components together \\
$\mathbf{Y}^*$, $\mathbf{Y}^{(j)}$ & predicted velocity, velocity after the
  $j$th correction \\[6pt]
\multicolumn{2}{@{}l}{\emph{Greek symbols}}\\[2pt]
$\gamma$ & tolerance of the residual check of the truncation \\
$\Gamma_m$ & Gaussian test matrices of the randomized truncation \\
$\delta$ & relative error of the exponential-sum inverse \\
$\dx$, $\Delta x_k$ & grid spacing, along direction $k$ \\
$\varepsilon_{\mathbf r}$, $\varepsilon_{\mathcal{G}}$ & parts of the
  right-hand side and of the convection that the rank cannot represent \\
$\eta$ & defect of the projected convection, Theorem~\ref{thm:perk} \\
$\kappa_{\mathcal{Y}}$ & amplification bound of the interpolatory
  projection, eq.~\eqref{eq:kappa} \\
$\kappa$ & upper bound on $\kappa_{\mathcal{Y}}$ \\
$\lambda$, $\lambda_j$ & eigenvalues of $\Div\Div^\top$, minus the pressure
  Laplacian; $\lambda=\lambda^{(1)}+\lambda^{(2)}+\lambda^{(3)}$ by direction \\
$\nu$ & kinematic viscosity \\
$\rho$ & oversampling of the randomized truncation \\
$\tau$ & tolerance of the rank-adaptive variant \\
$\phifun_j$ & $\phifun$-functions of the exponential integrator,
  eq.~\eqref{eq:phi} \\
$\Theta$, $\theta$ & exponential-sum approximation of the inverse Laplacian,
and the scalar function $\theta(\lambda)\approx1/\lambda$ behind it \\[6pt]
\multicolumn{2}{@{}l}{\emph{Notation}}\\[2pt]
$\nmode{k}$ & mode-$k$ product, Section~\ref{sec:tucker-cfd} \\
$\mathcal{X}_{(k)}$ & mode-$k$ unfolding: the $n_k\times n_\ell n_m$ matrix
  whose columns are the fibers of $\mathcal{X}$ along direction $k$ \\
$\kron$ & Kronecker product \\
$\odot$ & Khatri--Rao (column-wise Kronecker) product \\
$\norm{\cdot}_2$, $\fnorm{\cdot}$ & Euclidean norm of a vector and the
  induced norm of a matrix; Frobenius norm of a matrix or tensor \\[6pt]
\multicolumn{2}{@{}l}{\emph{Abbreviations}}\\[2pt]
A\&K & reference data of Albensoeder and Kuhlmann \\
CFL & Courant--Friedrichs--Lewy \\
DEIM & discrete empirical interpolation method (QDEIM: with pivoted QR) \\
DLRA & dynamical low-rank approximation \\
DST & discrete sine transform \\
FOM & full-order model \\
HOSVD & higher-order singular value decomposition \\
MAC & marker-and-cell (staggered) grid \\
ODE & ordinary differential equation \\
PERK & projected exponential Runge--Kutta (PERK1, PERK2: of order $1$
  and $2$) \\
POD & proper orthogonal decomposition \\
\end{tabular}
\end{minipage}}
\clearpage
\section*{CRediT authorship contribution statement}

\textbf{Benjamin Carrel:} Conceptualization, Methodology, Software,
Validation, Formal analysis, Investigation, Resources, Data curation,
Writing --- original draft, Writing --- review \& editing, Visualization,
Supervision.

\textbf{Jan Kren:} Conceptualization, Methodology, Software,
Investigation, Validation, Formal analysis, Data curation, Visualization,
Writing --- original draft, Writing --- review \& editing.

\section*{Declaration of competing interests}

The authors declare that they have no known competing financial
interests or personal relationships that could have appeared to
influence the work reported in this paper.

\section*{Funding}

This research did not receive any specific grant from funding agencies in
the public, commercial, or not-for-profit sectors.

\section*{Data availability}

The solver, its unit tests and the benchmark programs are available under
the MIT license at \url{https://github.com/JanKren/DLRAforCFD}, branch
\texttt{release}.  The branch \texttt{paper-runs} holds what produced the
results: the campaign scripts, the text records of every run, and the
scripts that compute the figures and tables from the archived output. 

The simulation output underlying every figure and table (solution fields,
run logs, timing records and the build and test records of the campaigns,
for the manufactured solution and the lid-driven and oscillating-lid
cavities, $4373$ files and $13.8$\,GiB in total) will be deposited on Zenodo
under the Creative Commons Attribution 4.0 license, with a persistent
identifier, on acceptance of the manuscript.  Until then it is available
from the corresponding author on request.  The archive also contains the
source code used for the runs.

\section*{Acknowledgments}

The DLRA library described here was developed within the source tree of
the \textsc{PSI-BOIL} multiphase CFD framework~\cite{SatoNiceno2013}, although it does not
depend on it. The authors are grateful
to Bojan Ni\v{c}eno and Yohei Sato for developing \textsc{PSI-BOIL} and
for making it publicly available.  The interpolatory DLRA follows the
publicly available implementations
of~\cite{CarrelKressnerLamVandereycken2025}: the Python code for matrices at
\url{https://github.com/BenjaminCarrel/DLRA-DEIM} and the MATLAB code for
Tucker tensors by H.~Y.~Lam at
\url{https://github.com/hysanlam/DLRA_DEIM_tensor}.

\section*{Declaration of generative AI and AI-assisted technologies in the manuscript preparation process}

During the preparation of this work the authors used Claude (Anthropic) as
a coding assistant to develop and test parts of the solver and of the
analysis scripts, and to draft and edit parts of the manuscript text.
After using this tool, the authors reviewed and edited the code and the
text as needed, verified the code by unit tests and against the full-order
solver, and take full responsibility for the content of the published
article.

\bibliographystyle{unsrtnat}
\bibliography{dlr_cfd}

\end{document}